\documentclass[pdflatex,sn-mathphys-ay]{sn-jnl}

\usepackage{float}
\usepackage{amsmath,amssymb,amsfonts}
\usepackage{amsthm}
\usepackage{mathtools}
\usepackage{bbm}
\usepackage{bm}

\usepackage{graphicx}
\usepackage{booktabs}
\usepackage{multirow}

\usepackage{algorithm}
\usepackage{algorithmicx}
\usepackage{algpseudocode}

\usepackage{enumitem}

\DeclareMathOperator*{\argmin}{arg\,min}

\numberwithin{algorithm}{section}

\theoremstyle{thmstyleone}
\newtheorem{assumption}{Assumption}[section]
\newtheorem{theorem}{Theorem}[section]
\newtheorem{lemma}{Lemma}[section]
\newtheorem{corollary}{Corollary}[section]

\begin{document}

\title[Localized Doubly Robust Estimation under Network Interference]
{Localized Doubly Robust Estimation and Inference for Longitudinal Causal Effects under Network Interference}

\author[1]{\fnm{Li} \sur{Li}}

\author*[1]{\fnm{Wei} \sur{Liu}}
\email{liuwhit@hit.edu.cn}

\affil*[1]{
	\orgdiv{School of Mathematics},
	\orgname{Harbin Institute of Technology},
	\orgaddress{
		\city{Harbin},
		\postcode{150001},
		\state{Heilongjiang},
		\country{China}
	}
}

\abstract{%

	Longitudinal causal inference under network interference is complicated by potential outcomes that depend on the treatment histories of connected units and by cross-unit dependence in the observed data.
	We develop a framework for estimation and inference on target means defined under interventions that fix the treatment path of a focal unit and assign treatments to all other units according to a specified stochastic mechanism.
	Identification is first established through a full-history longitudinal network $\operatorname{g}$-formula.
	Under additional conditions, the target means have a localized
	representation in terms of local exposure histories and pre-assignment
	working histories.
	The corresponding augmented inverse-probability weighted (AIPW) estimator is doubly robust with respect to the complete outcome-recursion and exposure-mechanism sequences.
	Under conditions governing nuisance estimation and network dependence, large-sample theory establishes asymptotic normality and justifies graph-based sandwich variance estimators for inference on the target means and their direct and spillover contrasts.
	Simulation studies show that when either nuisance sequence is correctly
	specified, the AIPW estimator has small bias and coverage of the
	corresponding confidence intervals for direct and spillover effects is
	generally closer to the nominal level at larger network sizes.
	An analysis of adolescent friendship and smoking data illustrates the formulation and estimation of direct and spillover contrasts conditional on a fixed baseline friendship network.

}



\maketitle

\section{Introduction}

Many social, behavioral, and biomedical studies follow units connected by an observed network, recording covariates, treatments, and outcomes over time \citep{ChristakisFowler2007,ChristakisFowler2008,SteglichSnijdersPearson2010}.
Under network interference, a unit's potential outcome may depend on treatments assigned to other units, and in longitudinal settings this dependence involves treatment histories rather than single-time assignments \citep{HudgensHalloran2008,AronowSamii2017,Robins1986}.
The same longitudinal network setting also poses an inferential challenge, with observations on the same network potentially dependent across units \citep{OgburnSofryginDiazVanDerLaan2024,KojevnikovMarmerSong2021}.
Causal analysis in this setting therefore involves defining targets under interventions on treatment histories and allowing for dependence across units in inference.

Representing interference in longitudinal network studies requires
specifying which features of other units' treatment histories are
relevant to a given unit's outcome.
In the network-interference literature, exposure mappings formalize this
specification by mapping treatment assignments to exposure states that
index potential outcomes
\citep{AronowSamii2017,ForastiereAiroldiMealli2021,
	PapadogeorgouSongImbensMealli2025}.
By grouping treatment assignments into exposure states, an exposure
mapping also specifies which assignments are treated as equivalent for
a unit's potential outcome
\citep{Savje2024,WeinsteinNevo2026}.
In longitudinal settings, exposure is represented by a history of
exposure states over time rather than by a single-time exposure state
\citep{Robins1986,RobinsHernanBrumback2000,
	DiazWilliamsHoffmanSchenck2023}.

The $\operatorname{g}$-formula provides an identifying representation of
counterfactual means under interventions on treatment histories in terms
of the observed-data law
\citep{Robins1986,GillRobins2001,NaimiColeKennedy2017}.
This representation uses the observed conditional laws for covariates
and outcomes, with the observed treatment-assignment law replaced by the
intervention treatment distribution.
In practice, $\operatorname{g}$-computation estimates the covariate and
outcome components of this representation from the observed data
\citep{DanielDeStavolaCousens2011,
	KeilEdwardsRichardsonNaimiCole2014}.
Related work has extended $\operatorname{g}$-formula-based identification
and estimation to settings with network interference, providing a
full-history benchmark for longitudinal causal inference
\citep{VanDerLaan2014,SofryginVanDerLaan2017,
	TchetgenTchetgenFulcherShpitser2021}.
However, $\operatorname{g}$-computation remains susceptible to bias when
models for these components are misspecified, motivating doubly robust
alternatives.

Augmented inverse-probability weighted estimators combine
outcome regression with inverse-probability weighting based on the
treatment mechanism
\citep{RobinsRotnitzkyZhao1994,VanDerLaanRobins2003,
	BangRobins2005}.
Such estimators are doubly robust in that they remain consistent when
either the outcome-regression or treatment-mechanism model is correctly
specified, but not necessarily both
\citep{KangSchafer2007,
	FunkWestreichWiesenSturmerBrookhartDavidian2011}.
In longitudinal settings, outcome regressions and treatment mechanisms
are indexed by time and the evolving treatment and covariate history
\citep{RobinsHernanBrumback2000,VanDerLaanGruber2012,
	DiazWilliamsHoffmanSchenck2023}.
Under network interference, the treatment side extends beyond
unit-level treatment propensities to conditional exposure probabilities
that account for neighboring treatment assignments
\citep{ForastiereAiroldiMealli2021,
	OgburnSofryginDiazVanDerLaan2024,
	LiuZhangTchetgenTchetgen2025}.
The double-robustness property concerns the population mean of the
AIPW contribution under nuisance-model misspecification, whereas
inference based on fitted nuisance functions additionally requires
nuisance-replacement and covariance-stability conditions under
cross-unit dependence.

Inference for intervention effects using data from a single observed
network is complicated by dependence among unit-level estimating
contributions arising from network links and overlapping neighborhoods
\citep{SavjeAronowHudgens2021,Leung2022,
	OgburnSofryginDiazVanDerLaan2024}.
Dependency-graph limit theory yields normal approximations for sums of
such contributions \citep{Janson1988,BaldiRinott1989}, while variance
estimators robust to network dependence can be constructed by weighting
covariance terms according to graph distance
\citep{KojevnikovMarmerSong2021}.
Several methods for causal inference address this challenge in
single-time network settings using graphical or structural models that
encode interference and cross-unit dependence
\citep{TchetgenTchetgenFulcherShpitser2021,
	OgburnSofryginDiazVanDerLaan2024,
	LiuZhangTchetgenTchetgen2025}.
Recent longitudinal methods provide inference under network dependence
using inverse-probability weighting or doubly robust
difference-in-differences estimation
\citep{WangJetsupphasuk2025,JetsupphasukLiHudgens2025}.
For the focal mixed-intervention targets considered here, longitudinal
inference requires variance estimation that accounts for covariance
among target-specific AIPW contributions when the local exposure
histories and pre-assignment working histories associated with different
units share components.
Existing work, however, does not directly integrate localized
representations of these targets with doubly robust longitudinal
estimation and graph-based inference under network dependence.

In this article, we develop a framework for focal mixed-intervention
targets under longitudinal network interference that links their
localized representation to doubly robust estimation and graph-based
inference under network dependence.
The targets are defined under interventions that set the treatment
history of a focal unit while assigning the treatment histories of all
other units according to a specified stochastic mechanism.
Direct effects contrast focal treatment paths while holding the
stochastic treatment mechanism for the other units fixed, whereas
spillover effects contrast stochastic treatment mechanisms while
holding the focal path fixed.
Identification is first established through a full-history longitudinal
network $\operatorname{g}$-formula, and a localized representation is
then obtained under additional conditions stated in terms of local
exposure histories and pre-assignment working histories.
This representation yields localized $\operatorname{g}$-computation and
AIPW estimators, with the augmentation term combining time-indexed
outcome-regression and exposure-mechanism components.
The AIPW estimator is doubly robust, and large-sample theory establishes
asymptotic normality and justifies graph-based sandwich variance
estimators for inference on the target means and their direct and
spillover contrasts under high-level nuisance-replacement,
covariance-stability, and network-dependence conditions.
Simulation studies evaluate finite-sample bias and coverage under
alternative nuisance-model specifications, and an analysis of
adolescent friendship and smoking data illustrates the proposed
framework.

The remainder of the article is organized as follows.
Section~2 defines the fixed-network targets and gives the full-history
identification benchmark.
Section~3 develops localized identification, and Section~4 presents
localized $\operatorname{g}$-computation and AIPW estimation.
Section~5 develops large-sample theory for inference under network
dependence.
Sections~6 and~7 report the simulation study and empirical illustration,
respectively.
Section~8 discusses the scope and limitations.

\section{Causal estimands and identification}

\label{sec:estimands-full-history}

The fixed-network causal targets are defined as averages of
focal-unit mixed-intervention means, with direct and spillover effects
formed as fixed linear contrasts of these target means.
Their full-history identification is established through a network
$\operatorname{g}$-formula.

\subsection{Data structure and focal mixed-intervention estimands}
\label{subsec:data-targets}

The unit set is $\mathcal V_N=\{1,\ldots,N\}$, and the observed
undirected graph is $G_N=(\mathcal V_N,\mathcal E_N)$, where
$\mathcal E_N\subseteq\{\{i,j\}:1\le i<j\le N\}$. Units $i$ and $j$
are adjacent when $\{i,j\}\in\mathcal E_N$, and the neighbor set of
unit $i$ is
$$
\mathcal N_i
=
\{j\in\mathcal V_N:j\ne i,\ \{i,j\}\in\mathcal E_N\}.
$$
The shortest-path distance between any $i,j\in\mathcal V_N$ is denoted
by $d_N(i,j)$, with $d_N(i,j)=\infty$ when the two units are
disconnected. Throughout, $G_N$ is treated as a fully observed
baseline network that remains fixed over the study period, and its
formation process is not modeled.

We observe the longitudinal process at discrete times
$t=0,1,\ldots,T$.
For each unit $i\in\mathcal V_N$, the variables
$L_{t,i}\in\mathcal L_t$, $A_{t,i}\in\mathcal A_t$, and
$Y_{t,i}\in\mathcal Y_t$ denote the covariate, treatment, and outcome
at time $t$, respectively.
Throughout, each treatment space $\mathcal A_t$ is finite, whereas
covariates and outcomes may be discrete or continuous.
At the network level, the variables are collected in 
$L_t=(L_{t,1},\ldots,L_{t,N})$,
$A_t=(A_{t,1},\ldots,A_{t,N})$, and
$Y_t=(Y_{t,1},\ldots,Y_{t,N})$. For a node set
$B\subseteq\mathcal V_N$, the corresponding subvectors are
$L_{t,B}=(L_{t,j}:j\in B)$,
$A_{t,B}=(A_{t,j}:j\in B)$, and
$Y_{t,B}=(Y_{t,j}:j\in B)$. The within-wave ordering is
$$
L_t \longrightarrow A_t \longrightarrow Y_t.
$$
Accordingly, $L_t$ is observed before treatment assignment at time
$t$, whereas $Y_t$ is observed after the current treatment. 
The histories through time $t$ are
$\bar L_t=(L_0,\ldots,L_t)$,
$\bar A_t=(A_0,\ldots,A_t)$, and
$\bar Y_t=(Y_0,\ldots,Y_t)$, with restrictions
$\bar L_{t,B}$, $\bar A_{t,B}$, and $\bar Y_{t,B}$ defined by applying
the same convention to the subvectors indexed by $B$. 
At $t=0$, all histories indexed by $-1$, including their restrictions
to node subsets, are interpreted as empty.

The complete observed data are 
$O^{(N)}=(G_N,\{(L_t,A_t,Y_t):t=0,\ldots,T\})$, with the superscript
$(N)$ indexing the network size. 
Unless stated otherwise, all probability laws, intervention
distributions, and causal estimands below are understood conditional
on the fixed network $G_N$, with dependence on $G_N$ suppressed
throughout, including in the potential-outcome notation. 
The corresponding observed-data law is denoted by $P_0$.
Unit-level longitudinal observations are not assumed independent under
$P_0$.
Their cross-unit dependence is addressed by the large-sample theory
developed in Section~5.

A complete network treatment history is represented by
$\bar{\bm a}_T=(\bm a_0,\ldots,\bm a_T)$. 
At time $t$,
$\bm a_t=(a_{t,1},\ldots,a_{t,N})$ is the network treatment vector, and
$\bar{\bm a}_t=(\bm a_0,\ldots,\bm a_t)$ collects these vectors through
time $t$.
Under the treatment history $\bar{\bm a}_t$,
$Y_{t,i}^{\bar{\bm a}_t}$ denotes the potential outcome of unit $i$ at
time $t$, whereas $L_{t,i}^{\bar{\bm a}_{t-1}}$ denotes the potential
covariate value under $\bar{\bm a}_{t-1}$.
The network-level potential variables collect these unit-level
quantities as
$
L_t^{\bar{\bm a}_{t-1}}
=
(L_{t,1}^{\bar{\bm a}_{t-1}},\ldots,
L_{t,N}^{\bar{\bm a}_{t-1}})
$
and
$
Y_t^{\bar{\bm a}_{t}}
=
(Y_{t,1}^{\bar{\bm a}_{t}},\ldots,
Y_{t,N}^{\bar{\bm a}_{t}}).
$
For a focal unit $i\in\mathcal V_N$, a mixed intervention fixes the
focal treatment path $\bar a=(a_0,\ldots,a_T)$ by setting
$A_{t,i}=a_t$ for $t=0,\ldots,T$. For any nonfocal configuration
$a_{t,-i}=(a_{t,j}:j\in\mathcal V_N\setminus\{i\})$, the completed
network treatment vector is
\begin{equation}
	\label{eq:focal-completed-treatment-vector}
	\left[\bm a_t^{\,i}(a_{t,-i})\right]_j
	=
	\begin{cases}
		a_t, & j=i,\\
		a_{t,j}, & j \ne i,
	\end{cases}
	\qquad j\in \mathcal V_N .
\end{equation}
For $\bar a_{t,-i}=(a_{0,-i},\ldots,a_{t,-i})$, the associated
completed treatment history is
\begin{equation}
	\label{eq:focal-completed-treatment-history}
	\bar{\bm a}_t^{\,i}(\bar a_{t,-i})
	=
	\left(
	\bm a_0^{\,i}(a_{0,-i}),\ldots,
	\bm a_t^{\,i}(a_{t,-i})
	\right).
\end{equation}

The stochastic mechanism
$g^\alpha=(g_0^\alpha,\ldots,g_T^\alpha)$ sequentially generates the
nonfocal treatment vectors. 
At time $t$, $g_t^\alpha$ specifies the conditional distribution of
the nonfocal vector
$A_{t,-i}=A_{t,\mathcal V_N\setminus\{i\}}$ given the pre-assignment
history
$(\bar L_t,\bar A_{t-1},\bar Y_{t-1})$ generated under the
intervention, with $\alpha$ indexing the mechanism and any dependence
on $i$ suppressed.
This pre-assignment
conditioning makes the intervention nonanticipating, so the mechanism
does not depend on current outcomes or future variables:
$$
A_{t,-i}
\sim
g_t^\alpha(\cdot\mid \bar L_t,\bar A_{t-1},\bar Y_{t-1}),
\qquad
A_{t,i}=a_t.
$$

The fixed focal path $\bar a$ and the nonfocal stochastic mechanism
$g^\alpha$ induce the counterfactual distribution
$P^{\,i,\bar a,\alpha}$. Under this distribution,
$\bar{\bm A}_T^{\,i,\bar a,\alpha}$ denotes the random complete network
treatment history, and the corresponding terminal potential outcome is
$$
Y_{T,i}^{\bar a,\alpha}
=
Y_{T,i}^{\bar{\bm A}_T^{\,i,\bar a,\alpha}}.
$$
The focal-unit terminal mixed-intervention mean is defined by
\begin{equation}
	\label{eq:focal-mixed-mean}
	\psi_{T,i}^{(N)}(\bar a;\alpha)
	=
	\mathbb E_{P^{\,i,\bar a,\alpha}}
	\left[
	Y_{T,i}^{\bar a,\alpha}
	\right].
\end{equation}
The fixed-network target is the average of the focal-unit-specific mixed-intervention means in \eqref{eq:focal-mixed-mean}, 
\begin{equation}
	\label{eq:network-mixed-mean}
	\Psi_T^{(N)}(\bar a;\alpha)
	=
	\frac{1}{N}
	\sum_{i=1}^{N}
	\psi_{T,i}^{(N)}(\bar a;\alpha).
\end{equation}
Thus, $\Psi_T^{(N)}(\bar a;\alpha)$ averages focal-unit-specific means
under their respective mixed interventions rather than unit-level
means under a single intervention applied to the entire network.

Direct and spillover effects are fixed linear contrasts of the target
means in \eqref{eq:network-mixed-mean}
\citep{HudgensHalloran2008,AronowSamii2017,Leung2020}.
Under a common nonfocal stochastic mechanism $g^\alpha$, the
network-averaged direct effect comparing focal treatment paths
$\bar a$ and $\bar a'$ is
\begin{equation}
	\label{eq:direct-effect}
	\operatorname{DE}_T^{(N)}(\bar a,\bar a';\alpha)
	=
	\Psi_T^{(N)}(\bar a;\alpha)
	-
	\Psi_T^{(N)}(\bar a';\alpha).
\end{equation}
Holding the focal path $\bar a$ fixed, the network-averaged
spillover effect comparing the nonfocal stochastic mechanisms
$g^\alpha$ and $g^{\alpha'}$ is
\begin{equation}
	\label{eq:spillover-effect}
	\operatorname{IE}_T^{(N)}(\bar a;\alpha,\alpha')
	=
	\Psi_T^{(N)}(\bar a;\alpha)
	-
	\Psi_T^{(N)}(\bar a;\alpha').
\end{equation}

The same construction applies to a nonempty target subset
$\mathcal I_N\subseteq\mathcal V_N$ whose membership is determined by
a pre-specified rule based only on $G_N$, such as the set of non-isolated
units or units in a specified degree range. 
Subsets whose membership depends on baseline information beyond $G_N$
are random under this conditioning convention and are not considered
here. For notational simplicity, the subscript $\mathcal I$ in target,
estimator, and covariance notation refers to the
network-size-specific subset $\mathcal I_N$.
The subset-averaged target is
\begin{equation}\label{eq:subset-mixed-mean}
	\Psi_{T,\mathcal I}^{(N)}(\bar a;\alpha)
	=
	\frac{1}{|\mathcal I_N|}
	\sum_{i\in\mathcal I_N}
	\psi_{T,i}^{(N)}(\bar a;\alpha).
\end{equation}
Subset direct and spillover effects are defined by replacing
$\Psi_T^{(N)}$ with $\Psi_{T,\mathcal I}^{(N)}$ in
\eqref{eq:direct-effect} and \eqref{eq:spillover-effect}. 
The main theory takes $\mathcal I_N=\mathcal V_N$. For a subset defined by such a rule, the same averaging convention is used and the regularity conditions are imposed on $\mathcal I_N$.

\subsection{Identification assumptions}
\label{subsec:full-history-identification}

This subsection gives a full-history longitudinal network
$\operatorname{g}$-formula for $\psi_{T,i}^{(N)}(\bar a;\alpha)$ under
the following consistency, exchangeability, and positivity conditions
\citep{Robins1986,HernanRobins2020}.

\begin{assumption}[Sequential consistency]\label{ass:consistency}
	For each time point $t=0,\ldots,T$, unit
	$i\in\mathcal V_N$, and any complete network treatment history
	$\bar{\bm a}_T$, sequential consistency requires
	$$
	\bar A_t=\bar{\bm a}_t
	\ \Longrightarrow\
	Y_{t,i}=Y_{t,i}^{\bar{\bm a}_t},
	\qquad
	\bar A_{t-1}=\bar{\bm a}_{t-1}
	\ \Longrightarrow\
	L_{t,i}=L_{t,i}^{\bar{\bm a}_{t-1}} .
	$$
	At $t=0$, histories indexed by $-1$ are interpreted as
	empty. 
	For stochastic mixed interventions, the same consistency condition is
	applied pathwise to each realized complete treatment history generated
	by the intervention.
\end{assumption}

\begin{assumption}[Full-history sequential exchangeability]
	\label{ass:full-history-sequential-ignorability}
	For each time point $t=0,\ldots,T$ and any complete network treatment
	history $\bar{\bm a}_T$,
	$$
	A_t
	\perp\!\!\!\perp
	\Bigl(
	L_{t+1}^{\bar{\bm a}_t},\ldots,L_T^{\bar{\bm a}_{T-1}},
	Y_t^{\bar{\bm a}_t},\ldots,Y_T^{\bar{\bm a}_T}
	\Bigr)
	\,\Bigm|\,
	\bar L_t,\bar A_{t-1},\bar Y_{t-1}.
	$$
	At $t=T$, the future pre-treatment covariate sequence is empty. The condition concerns the complete treatment vector $A_t$ and allows
	conditional dependence among unit-level treatments within the same time
	point.
\end{assumption}

\begin{assumption}[Full-history positivity]\label{ass:full-history-positivity}
	For a focal unit $i\in\mathcal V_N$ and target mixed intervention
	$(\bar a,\alpha)$, positivity is required at each $t=0,\ldots,T$ on
	pre-assignment histories
	$(\bar l_t,\bar{\bm a}_{t-1}^{\,i}(\bar a_{t-1,-i}),\bar y_{t-1})$
	supported by the target intervention.
	
	At such a history, $g_t^\alpha$ and $p_{A,t}$ denote the conditional
	probability mass functions of the nonfocal treatment vector under the
	target mechanism and of the complete network treatment vector $A_t$
	under the observed treatment mechanism, respectively.
	Let $\mu_{t,-i}^A$ denote the counting measure on
	$\prod_{j\in\mathcal V_N\setminus\{i\}}\mathcal A_t$.
	For every nonfocal treatment configuration $a_{t,-i}$,
	$$
	g_t^\alpha
	\left(
	a_{t,-i}
	\mid
	\bar l_t,
	\bar{\bm a}_{t-1}^{\,i}(\bar a_{t-1,-i}),
	\bar y_{t-1}
	\right)
	>0
	\ \Longrightarrow
	p_{A,t}
	\left(
	\bm a_t^{\,i}(a_{t,-i})
	\mid
	\bar l_t,
	\bar{\bm a}_{t-1}^{\,i}(\bar a_{t-1,-i}),
	\bar y_{t-1}
	\right)
	>0 .
	$$
	Thus, at each such history, the conditional support of the completed
	treatment vector under the target intervention is contained in its
	conditional support under the observed treatment mechanism.
\end{assumption}

Assume further that the regular conditional kernels below exist on
target-supported histories, admit the stated mass functions or
densities, and that
$$
\mathbb E_{P^{\,i,\bar a,\alpha}}
\left[
\left|
Y_{T,i}^{\bar a,\alpha}
\right|
\right]
<
\infty.
$$
For each $t=0,\ldots,T$, let $\mu_t^L$ and $\mu_t^Y$ be fixed
$\sigma$-finite dominating measures on the state spaces of the
network-level vectors $L_t$ and $Y_t$, respectively.
Assume that, on target-supported histories, the observed covariate and outcome transition kernels admit conditional
densities $p_{L,t}(l_t\mid\bar l_{t-1},\bar{\bm a}_{t-1},\bar y_{t-1})$
and $p_{Y,t}(y_t\mid\bar l_t,\bar{\bm a}_t,\bar y_{t-1})$
with respect to $\mu_t^L$ and $\mu_t^Y$, respectively. For discrete state spaces, these densities are probability mass
functions with respect to counting measure.
Let $\bar a_{-i}=(a_{0,-i},\ldots,a_{T,-i})$ and define the product
dominating measure
$$
\mu_i
=
\bigotimes_{t=0}^{T}
\left(
\mu_t^L
\otimes
\mu_{t,-i}^A
\otimes
\mu_t^Y
\right).
$$
Under these conditions, the target is identified by
\begin{equation}
	\label{eq:full-history-network-gformula}
	\begin{aligned}
		\psi_{T,i}^{(N)}(\bar a;\alpha)
		=
		\int y_{T,i}
		\prod_{t=0}^{T}
		\Bigg[
		&
		p_{L,t}
		\left(
		l_t
		\mid
		\bar l_{t-1},
		\bar{\bm a}_{t-1}^{\,i}(\bar a_{t-1,-i}),
		\bar y_{t-1}
		\right)
		\\
		&\times
		g_t^\alpha
		\left(
		a_{t,-i}
		\mid
		\bar l_t,
		\bar{\bm a}_{t-1}^{\,i}(\bar a_{t-1,-i}),
		\bar y_{t-1}
		\right)
		\\
		&\times
		p_{Y,t}
		\left(
		y_t
		\mid
		\bar l_t,
		\bar{\bm a}_{t}^{\,i}(\bar a_{t,-i}),
		\bar y_{t-1}
		\right)
		\Bigg]\,
		\mu_i(d\bar l,d\bar a_{-i},d\bar y).
	\end{aligned}
\end{equation}
The completed histories in \eqref{eq:full-history-network-gformula}
encode the fixed focal path and the nonfocal treatment configurations,
and the factors in the product follow the within-wave order
$p_{L,t}$, $g_t^\alpha$, and $p_{Y,t}$.
Averaging the focal-unit target means in
\eqref{eq:full-history-network-gformula} over the relevant focal units
identifies the network-averaged and subset-averaged target means, while
the contrasts in \eqref{eq:direct-effect} and
\eqref{eq:spillover-effect} identify the corresponding direct and
spillover effects.
A proof of \eqref{eq:full-history-network-gformula} is given in
Appendix~A.1 of the supplementary material.

\section{Localized representation of the causal targets}
\label{sec:localized-identification}

The full-history representation in
\eqref{eq:full-history-network-gformula} involves complete
network covariate, treatment, and outcome histories, whose dimensions
increase with both the network size and the length of follow-up.
It therefore serves as an identification benchmark rather than as a
localized representation of the targets.
Obtaining a localized representation requires additional identification
conditions and does not follow from an algebraic reduction of the
full-history formula, while the causal estimands remain unchanged.
This section develops this representation using local exposure
histories, pre-assignment working histories, and conditions linking the
observed and target conditional distributions of local exposure states.

\subsection{Exposure mappings and pre-assignment working histories}
\label{subsec:local-exposure-working-histories}

For $r\geq 0$, the closed $r$-neighborhood of unit $i$ is
$$
\mathcal N_i^{(r)}
=
\{j\in\mathcal V_N:d_N(i,j)\leq r\}.
$$
It contains $i$ and is therefore distinct from the immediate neighbor
set $\mathcal N_i$ in Section~\ref{subsec:data-targets}. All local
radii are pre-specified finite constants that do not increase with
$N$.

The state space of $A_{t,B}$ is
$\mathcal A_{t,B}=\prod_{j\in B}\mathcal A_t$ for any
$B\subseteq\mathcal V_N$.
For an exposure radius $k\geq 0$, let
$s_{t,i}:\mathcal A_{t,\mathcal N_i^{(k)}}\to\mathcal S_{t,i}$
be a measurable exposure mapping into a finite state space, and define
\begin{equation}
	\label{eq:local-exposure-state}
	S_{t,i}
	=
	s_{t,i}
	\left(
	A_{t,\mathcal N_i^{(k)}}
	\right),
	\qquad
	S_{t,i}\in\mathcal S_{t,i}.
\end{equation}
The state may retain the focal treatment and summarize neighboring
treatments, for example by the number or proportion of treated
neighbors or by a weighted sum of their treatment values.
This follows the exposure-mapping approach to interference
\citep{AronowSamii2017,ForastiereAiroldiMealli2021,Savje2024}.
The observed exposure history is
$\bar S_{t,i}=(S_{0,i},\ldots,S_{t,i})$.

A complete network treatment history
$\bar{\bm a}_T=(\bm a_0,\ldots,\bm a_T)$ induces
\begin{equation}
	\label{eq:induced-local-exposure-history}
	\bar S_{T,i}(\bar{\bm a}_T)
	=
	\left(
	s_{0,i}
	\left(
	\bm a_{0,\mathcal N_i^{(k)}}
	\right),
	\ldots,
	s_{T,i}
	\left(
	\bm a_{T,\mathcal N_i^{(k)}}
	\right)
	\right).
\end{equation}
Here, $\bm a_{t,\mathcal N_i^{(k)}}$ denotes the subvector of
$\bm a_t$ indexed by the closed $k$-neighborhood of unit $i$. 
The next condition requires this induced exposure history to retain the
treatment information relevant to the terminal potential outcome.
The attainable local exposure-history space is
$$
\overline{\mathcal S}_{T,i}^{\mathrm{att}}
=
\left\{
\bar S_{T,i}(\bar{\bm a}_T):
\bar{\bm a}_T
\text{ is a complete network treatment history}
\right\},
$$
equipped with the trace sigma-field inherited from
$\prod_{t=0}^{T}\mathcal S_{t,i}$.

\begin{assumption}[Longitudinal local exposure sufficiency]
	\label{ass:longitudinal-exposure-sufficiency}
	All terminal potential outcomes are defined on a common underlying
	probability space $(\Omega,\mathcal F,\mathbb P)$.
	Equip the complete treatment-history space
	$\prod_{t=0}^{T}\mathcal A_{t,\mathcal V_N}$ with its product
	sigma-field. For each unit $i\in\mathcal V_N$, the map
	$$
	(\omega,\bar{\bm a}_T)
	\longmapsto
	Y_{T,i}^{\bar{\bm a}_T}(\omega)
	$$
	is jointly measurable.
	In addition, there exists an event
	$\Omega_i^\star\in\mathcal F$ with
	$\mathbb P(\Omega_i^\star)=1$ such that, simultaneously for every
	pair of complete network treatment histories
	$\bar{\bm a}_T$ and $\bar{\bm a}'_T$,
	$$
	\bar S_{T,i}(\bar{\bm a}_T)
	=
	\bar S_{T,i}(\bar{\bm a}'_T)
	\quad\Longrightarrow\quad
	Y_{T,i}^{\bar{\bm a}_T}(\omega)
	=
	Y_{T,i}^{\bar{\bm a}'_T}(\omega),
	\qquad
	\omega\in\Omega_i^\star.
	$$
	The exposure-indexed map defined by this relation on
	$\Omega_i^\star
	\times
	\overline{\mathcal S}_{T,i}^{\mathrm{att}}$
	is assumed to admit a jointly measurable extension to
	$\Omega
	\times
	\overline{\mathcal S}_{T,i}^{\mathrm{att}}$.
\end{assumption}

Assumption~\ref{ass:longitudinal-exposure-sufficiency} allows the
terminal potential outcome under a complete treatment history
$\bar{\bm a}_T$ to be re-indexed by the induced exposure history
$\bar S_{T,i}(\bar{\bm a}_T)$.
Lemma~A.1 of the supplementary material establishes a jointly
measurable exposure-indexed version and shows that the re-indexing
remains valid when the complete treatment history is random.
Under the focal
mixed intervention $(\bar a,\alpha)$, define
$$
\bar S_{T,i}^{\,\bar a,\alpha}
=
\bar S_{T,i}
\left(
\bar{\bm A}_T^{\,i,\bar a,\alpha}
\right).
$$
Then
$$
Y_{T,i}^{\bar a,\alpha}
=
Y_{T,i}^{\bar S_{T,i}^{\,\bar a,\alpha}}
\quad\text{a.s.}
$$
This assumption does not by itself yield a localized representation of
the target in terms of the observed law.

For a working-history radius $r_H\geq 0$, the raw pre-assignment
local history is
\begin{equation}
	\label{eq:preassignment-local-history}
	H_{t,i}^{(r_H)}
	=
	\left(
	\bar L_{t,\mathcal N_i^{(r_H)}},
	\bar A_{t-1,\mathcal N_i^{(r_H)}},
	\bar Y_{t-1,\mathcal N_i^{(r_H)}}
	\right),
	\qquad
	t=0,\ldots,T.
\end{equation}
A
pre-specified measurable summary map $\rho_{t,i}$ yields the working
history
\begin{equation}
	\label{eq:working-history}
	H_{t,i}
	=
	\rho_{t,i}
	\left(
	H_{t,i}^{(r_H)}
	\right).
\end{equation}
The radius $r_H$ governs the neighborhood entering the working history
and need not equal the exposure radius $k$. The map $\rho_{t,i}$ may be
the identity or a lower-dimensional summary. By construction,
$H_{t,i}$ contains only pre-assignment information and excludes
$S_{t,i}$, current neighborhood treatments
$A_{t,\mathcal N_i^{(k)}}$, current outcomes, and future variables.
The choice of $\rho_{t,i}$ is substantive because omitting information
relevant to exposure assignment or subsequent outcome evolution may
invalidate the local identification conditions imposed below.

\subsection{Chain-graph localization of the observed treatment mechanism}
\label{subsec:local-markov-reduction}

A longitudinal chain graph under the
Lauritzen--Wermuth--Frydenberg Markov interpretation is used to
represent finite-radius conditional dependence in the observed process
under $P_0$
\citep{LauritzenWermuth1989,Frydenberg1990,Lauritzen1996}.
The graph is not given a causal interpretation.
Its blocks follow the ordering
$$
L_0\prec A_0\prec Y_0
\prec\cdots\prec
L_T\prec A_T\prec Y_T.
$$
Undirected edges represent possible contemporaneous dependence within
a block, whereas directed edges represent possible dependence across
blocks in a direction consistent with the temporal and within-wave
ordering.
Within each treatment block, $A_{t,i}$ and $A_{t,j}$ are joined by an
undirected edge if and only if $\{i,j\}\in\mathcal E_N$.
The argument
below uses only the treatment-block reduction.

At times $t=1,\ldots,T$, the parent set of $A_{t,i}$ in the
longitudinal chain graph is
$$
\operatorname{pa}_{t,i}^{A}
=
\left\{
L_{t,j},L_{t-1,j},A_{t-1,j},Y_{t-1,j}
:
j\in\mathcal N_i^{(1)}
\right\},
$$
whereas at baseline it is
$$
\operatorname{pa}_{0,i}^{A}
=
\left\{
L_{0,j}:j\in\mathcal N_i^{(1)}
\right\}.
$$
Combining the current treatments of the immediate neighbors with the
parent sets over the closed $1$-neighborhood defines the local
treatment-block conditioning set
$$
M_{t,i}^{A,\mathrm{loc}}
=
\left\{
A_{t,j}:j\in\mathcal N_i
\right\}
\cup
\bigcup_{u\in\mathcal N_i^{(1)}}
\operatorname{pa}_{t,u}^{A}.
$$

\begin{assumption}[Treatment-block local Markov property]
	\label{ass:chain-graph-local-markov}
	For every $t=0,\ldots,T$ and $i\in\mathcal V_N$, the nodewise full
	conditional treatment law satisfies
	$$
	P_0
	\left(
	A_{t,i}\in da
	\mid
	\bar L_t,\bar A_{t-1},\bar Y_{t-1},A_{t,-i}
	\right)
	=
	P_0
	\left(
	A_{t,i}\in da
	\mid
	M_{t,i}^{A,\mathrm{loc}}
	\right).
	$$
	Moreover, at each $t=0,\ldots,T$ and for $P_0$-almost every
	pre-assignment history, the conditional law of $A_t$ admits a strictly
	positive probability mass function on $\mathcal A_{t,\mathcal V_N}$.
\end{assumption}
The strict positivity requirement is used in
Lemma~\ref{lem:neighborhood-treatment-localization} to pass from the
nodewise full conditionals to the neighborhood treatment-block law.
It is
separate from the causal positivity condition in
Assumption~\ref{ass:full-history-positivity}.

Define the external vertex boundary of the closed
$k$-neighborhood by
$$
\partial^+\mathcal N_i^{(k)}
=
\left\{
j\in\mathcal V_N\setminus\mathcal N_i^{(k)}
:
\exists u\in\mathcal N_i^{(k)}
\text{ such that }
\{u,j\}\in\mathcal E_N
\right\}.
$$
The associated treatment-block conditioning set is
\begin{equation}
	\label{eq:augmented-treatment-conditioning-set}
	\mathcal C_{t,i}^{A,k}
	=
	\left\{
	A_{t,j}:j\in\partial^+\mathcal N_i^{(k)}
	\right\}
	\cup
	\bigcup_{u\in
		\mathcal N_i^{(k)}
		\cup
		\partial^+\mathcal N_i^{(k)}}
	\operatorname{pa}_{t,u}^{A}.
\end{equation}
This conditioning set need not be minimal for a given graph.

\begin{lemma}[Localization of neighborhood treatment and exposure distributions]
	\label{lem:neighborhood-treatment-localization}
	If Assumption~\ref{ass:chain-graph-local-markov} holds, then for
	every $t=0,\ldots,T$, $i\in\mathcal V_N$, and exposure radius $k\geq 0$,
	$$
	\begin{aligned}
		&
		P_0
		\left(
		A_{t,\mathcal N_i^{(k)}}
		\in da_{\mathcal N_i^{(k)}}
		\mid
		\bar L_t,\bar A_{t-1},\bar Y_{t-1},
		A_{t,\mathcal V_N\setminus\mathcal N_i^{(k)}}
		\right)
		=
		P_0
		\left(
		A_{t,\mathcal N_i^{(k)}}
		\in da_{\mathcal N_i^{(k)}}
		\mid
		\mathcal C_{t,i}^{A,k}
		\right).
	\end{aligned}
	$$
	Applying the measurable map $s_{t,i}$ to the neighborhood treatment
	vector yields the corresponding reduction for the conditional
	distribution of $S_{t,i}$:
	$$
	\begin{aligned}
		&
		P_0
		\left(
		S_{t,i}\in ds
		\mid
		\bar L_t,\bar A_{t-1},\bar Y_{t-1},
		A_{t,\mathcal V_N\setminus\mathcal N_i^{(k)}}
		\right)
		=
		P_0
		\left(
		S_{t,i}\in ds
		\mid
		\mathcal C_{t,i}^{A,k}
		\right).
	\end{aligned}
	$$
\end{lemma}
A proof is given in Appendix~A.3 of the supplementary material.
The lemma reduces the observed conditional laws under $P_0$ to
conditioning on $\mathcal C_{t,i}^{A,k}$.
This reduction does not replace
$\mathcal C_{t,i}^{A,k}$ with the pre-assignment working history
$H_{t,i}$, since $\mathcal C_{t,i}^{A,k}$ may contain current boundary
treatments whereas $H_{t,i}$ is pre-assignment. Factorizations through
$H_{t,i}$ are imposed separately in the next subsection under
Assumption~\ref{ass:local-exposure-distribution-compatibility}.

\subsection{Observed and target local exposure distributions}
\label{subsec:local-exposure-laws-weighted-representation}

This subsection imposes conditions under which the observed and target
conditional distributions of $S_{t,i}$ factor sequentially through the
pre-assignment working history $H_{t,i}$ and uses these conditional
distributions to construct local exposure weights.
For $h$ in the state space of $H_{t,i}$, the observed conditional
distribution of the local exposure state is represented by
\begin{equation}
	\label{eq:observed-local-exposure-distribution}
	\pi_{0,t,i}(s\mid h)
	=
	P_0
	\left(
	S_{t,i}=s
	\mid
	H_{t,i}=h
	\right),
	\qquad
	s\in\mathcal S_{t,i},
\end{equation}
whereas the target conditional distribution of the local exposure
state under the focal mixed intervention $(\bar a,\alpha)$ is
represented by
\begin{equation}
	\label{eq:target-local-exposure-distribution}
	q_{t,i}^{\bar a,\alpha}(s\mid h)
	=
	P^{\,i,\bar a,\alpha}
	\left(
	S_{t,i}=s
	\mid
	H_{t,i}=h
	\right),
	\qquad
	s\in\mathcal S_{t,i}.
\end{equation}

The observed mechanism $\pi_{0,t,i}$ is a nuisance function of the
observed-data law $P_0$.
In contrast, $q_{t,i}^{\bar a,\alpha}$ is induced by the specified
focal mixed intervention and exposure mapping and is not part of the
observed treatment mechanism.
The collection of observed local exposure mechanisms
is denoted by
$\pi_0=\{\pi_{0,t,i}:t=0,\ldots,T,\ i\in\mathcal V_N\}$. 
The observed and target conditional distributions at each $(t,i)$ are
indexed by the same working-history state space.

At time $t$, define the pre-assignment sigma-field generated by the
working histories and past local exposure states as
$$
\mathcal G_{t,i}
=
\sigma
\left(
H_{0,i},S_{0,i},
\ldots,
H_{t-1,i},S_{t-1,i},
H_{t,i}
\right),
\qquad
\mathcal G_{0,i}
=
\sigma(H_{0,i}).
$$
Equations~\eqref{eq:observed-local-exposure-distribution} and
\eqref{eq:target-local-exposure-distribution} define the observed and
target conditional distributions of $S_{t,i}$ given $H_{t,i}$.
The following compatibility condition imposes a sequential
factorization of the local exposure history through $H_{t,i}$.

\begin{assumption}[Local exposure support and sequential compatibility]
	\label{ass:local-exposure-distribution-compatibility}
	For a focal unit $i\in\mathcal V_N$ and target mixed intervention
	$(\bar a,\alpha)$, the following conditions hold at each
	$t=0,\ldots,T$.
	\begin{enumerate}
		
		\item[(i)] \textit{Local support.}
		The distribution of $H_{t,i}$ under
		$P^{\,i,\bar a,\alpha}$ is absolutely continuous with respect to its
		distribution under $P_0$. Moreover, for almost every $h$ with respect
		to the target distribution of $H_{t,i}$ and every
		$s\in\mathcal S_{t,i}$,
		$$
		q_{t,i}^{\bar a,\alpha}(s\mid h)>0
		\quad\Longrightarrow\quad
		\pi_{0,t,i}(s\mid h)>0.
		$$

		\item[(ii)] \textit{Observed sequential compatibility.}
		For every $s\in\mathcal S_{t,i}$,
		under $P_0$,
		$$
		P_0
		\left(
		S_{t,i}=s
		\mid
		\mathcal G_{t,i}
		\right)
		=
		\pi_{0,t,i}
		\left(
		s\mid H_{t,i}
		\right)
		\quad\text{a.s.}
		$$
		
		\item[(iii)] \textit{Target sequential compatibility.}
		For every $s\in\mathcal S_{t,i}$,
		$$
		P^{\,i,\bar a,\alpha}
		\left(
		S_{t,i}=s
		\mid
		\mathcal G_{t,i}
		\right)
		=
		q_{t,i}^{\bar a,\alpha}
		\left(
		s\mid H_{t,i}
		\right)
		\quad\text{a.s.}
		$$
	\end{enumerate}

\end{assumption}

Under Assumption~\ref{ass:local-exposure-distribution-compatibility}, the
cumulative target-to-observed local exposure weight is
\begin{equation}
	\label{eq:true-cumulative-local-exposure-weight}
	\bar W_{t,i}^{\bar a,\alpha}(\pi_0)
	=
	\prod_{u=0}^{t}
	\frac{
		q_{u,i}^{\bar a,\alpha}
		\left(
		S_{u,i}\mid H_{u,i}
		\right)
	}{
		\pi_{0,u,i}
		\left(
		S_{u,i}\mid H_{u,i}
		\right)
	},
	\qquad
	t=0,\ldots,T,
\end{equation}
with the empty-product convention 	
$
\bar W_{-1,i}^{\bar a,\alpha}(\pi_0)=1
$.
The weight compares the target and observed conditional distributions
of the local exposure states through time $t$.
A change of measure for terminal local
information requires an additional condition.
Define the terminal local sigma-field by
$$
\mathcal F_{T,i}^{\mathrm{loc}}
=
\sigma
\left(
H_{0,i},S_{0,i},
\ldots,
H_{T,i},S_{T,i},
Y_{T,i}
\right).
$$
The observed local path under $P_0$ and its intervention-generated
counterpart under $P^{\,i,\bar a,\alpha}$ are viewed on the same
measurable coordinate space. 
In particular, the terminal outcome
coordinate is $Y_{T,i}$ under $P_0$ and
$Y_{T,i}^{\bar S_{T,i}^{\,\bar a,\alpha}}$ under
$P^{\,i,\bar a,\alpha}$.

\begin{assumption}[Terminal local change-of-measure identity]
	\label{ass:terminal-local-measure-bridge}
	
	For a focal unit $i\in\mathcal V_N$ and a target mixed intervention
	$(\bar a,\alpha)$, the following identity holds for every bounded
	$\mathcal F_{T,i}^{\mathrm{loc}}$-measurable function $f$ on the
	common local path space:
	$$
	\mathbb E_{P^{\,i,\bar a,\alpha}}
	\left[
	f
	\right]
	=
	\mathbb E_{P_0}
	\left[
	\bar W_{T,i}^{\bar a,\alpha}(\pi_0)f
	\right].
	$$
\end{assumption}

Assumption~\ref{ass:terminal-local-measure-bridge} states that
$\bar W_{T,i}^{\bar a,\alpha}(\pi_0)$ is a version of the
Radon--Nikodym derivative of
$\left.P^{\,i,\bar a,\alpha}\right|_{\mathcal F_{T,i}^{\mathrm{loc}}}$
with respect to
$\left.P_0\right|_{\mathcal F_{T,i}^{\mathrm{loc}}}$.
This identity is not implied by longitudinal local exposure
sufficiency, chain-graph localization, the full-history
$\operatorname{g}$-formula, or the preceding local support and
sequential compatibility conditions.
It may fail if the chosen exposure mapping or working-history
representation omits information needed to reproduce the target local
path distribution. Failure of this identity precludes the corresponding
change of measure for the entire local path but does not rule out
identification of the target mean under weaker conditions.
Appendix~A.4 of the supplementary material gives sufficient conditions
for this identity based on a sequential factorization of the observed
and target local path distributions.

\begin{corollary}[Localized weighted representation]
	\label{cor:localized-weighted-representation}
	
	For the focal-unit mixed-intervention means and fixed-network target
	defined in Section~\ref{sec:estimands-full-history}, suppose that, for
	every $i\in\mathcal V_N$,
	Assumptions~\ref{ass:longitudinal-exposure-sufficiency},
	\ref{ass:local-exposure-distribution-compatibility}, and
	\ref{ass:terminal-local-measure-bridge} hold and
	$Y_{T,i}^{\bar a,\alpha}$ is integrable under
	$P^{\,i,\bar a,\alpha}$. 
	Then, for every $i\in\mathcal V_N$,
	\begin{equation}
		\label{eq:localized-weighted-focal-mean}
		\psi_{T,i}^{(N)}(\bar a;\alpha)
		=
		\mathbb E_{P_0}
		\left[
		\bar W_{T,i}^{\bar a,\alpha}(\pi_0)
		Y_{T,i}
		\right].
	\end{equation}
	Consequently,
	\begin{equation}
		\label{eq:localized-weighted-network-mean}
		\Psi_T^{(N)}(\bar a;\alpha)
		=
		\frac{1}{N}
		\sum_{i=1}^{N}
		\mathbb E_{P_0}
		\left[
		\bar W_{T,i}^{\bar a,\alpha}(\pi_0)
		Y_{T,i}
		\right].
	\end{equation}
\end{corollary}

A proof is given in Appendix~A.5 of the supplementary material.
The result is an identification statement under the preceding local
exposure and change-of-measure conditions.

\section{Localized
	\texorpdfstring{$\operatorname{g}$}{g}-computation and AIPW estimation}
\label{sec:localized-estimation}

Corollary~\ref{cor:localized-weighted-representation} gives a
localized weighted representation of the mixed-intervention target
means.
This section turns that representation into estimation
procedures. 
We first define the backward recursion of outcome regressions used for
localized $\operatorname{g}$-computation and then combine the resulting
time-indexed residuals with local exposure weights to construct the
localized AIPW estimator.

\subsection{Localized
	\texorpdfstring{$\operatorname{g}$}{g}-computation}
\label{subsec:outcome-recursion-gcomp}

Fix a target mixed intervention $(\bar a,\alpha)$. 
The recursion below uses the corresponding target conditional
distribution $q_{t,i}^{\bar a,\alpha}$, with the dependence of the
recursive quantities on $(\bar a,\alpha)$ suppressed in the notation.
For each $i\in\mathcal V_N$, set
$R_{T+1,i}^{m_0}=Y_{T,i}$.
The true recursion is defined backward for $t=T,T-1,\ldots,0$ by
\begin{equation}
	\label{eq:true-outcome-regression-target}
	\begin{aligned}
		m_{0,t,i}(h,s)
		&=
		\mathbb E_{P_0}
		\left[
		R_{t+1,i}^{m_0}
		\mid
		H_{t,i}=h,\ S_{t,i}=s
		\right],\\
		Q_{t,i}^{m_0}(h)
		&=
		\sum_{s\in\mathcal S_{t,i}}
		m_{0,t,i}(h,s)
		q_{t,i}^{\bar a,\alpha}(s\mid h),\\
		R_{t,i}^{m_0}
		&=
		Q_{t,i}^{m_0}(H_{t,i}).
	\end{aligned}
\end{equation}
Here $m_{0,t,i}$ is the observed-law conditional mean of the next
recursive pseudo-outcome, and $Q_{t,i}^{m_0}$ averages this mean with
respect to the target conditional distribution
$q_{t,i}^{\bar a,\alpha}$.

The recursive identification of the mixed-intervention target relies
on the following conditional-mean reduction from
$(\mathcal G_{t,i},S_{t,i})$ to $(H_{t,i},S_{t,i})$.
\begin{assumption}[Local recursive mean reduction]
	\label{ass:recursive-mean-reduction}
	For each $i\in\mathcal V_N$ and $t=0,\ldots,T$, whenever the
	relevant conditional expectations exist,
	$$
	\mathbb E_{P_0}
	\left[
	R_{t+1,i}^{m_0}
	\mid
	\mathcal G_{t,i},S_{t,i}
	\right]
	=
	m_{0,t,i}(H_{t,i},S_{t,i})
	\quad\text{a.s.}
	$$
\end{assumption}
Assumption~\ref{ass:recursive-mean-reduction} is a population
conditional-mean restriction, not a working model for estimation or a
full conditional-law reduction.
It is separate from
Assumptions~\ref{ass:longitudinal-exposure-sufficiency},
\ref{ass:local-exposure-distribution-compatibility}, and
\ref{ass:terminal-local-measure-bridge} in
Section~\ref{sec:localized-identification}.
It also does not require
$\mathbb E_{P_0}
[R_{t+1,i}^{m_0}\mid
\mathcal G_{t,i},A_{t,\mathcal N_i^{(k)}}]$
to depend on $A_{t,\mathcal N_i^{(k)}}$ only through $S_{t,i}$.

Combining Assumption~\ref{ass:recursive-mean-reduction} with the
identification conditions invoked in
Corollary~\ref{cor:localized-weighted-representation} yields the
following representation of the causal targets whenever the relevant
expectations are finite:
\begin{equation}
	\label{eq:recursive-gcomp-identification}
	\begin{aligned}
		\mathbb E_{P_0}
		\left[
		R_{0,i}^{m_0}
		\right]
		&=
		\psi_{T,i}^{(N)}(\bar a;\alpha),
		\qquad i\in\mathcal V_N,\\
		\frac{1}{N}
		\sum_{i\in\mathcal V_N}
		\mathbb E_{P_0}
		\left[
		R_{0,i}^{m_0}
		\right]
		&=
		\Psi_T^{(N)}(\bar a;\alpha).
	\end{aligned}
\end{equation}
Equation~\eqref{eq:recursive-gcomp-identification} is a
population-level identification result, not a statement about the
consistency of fitted regressions or the resulting estimator.
A proof is given in Appendix~A.6 of the supplementary material.

An arbitrary candidate collection of outcome regressions
$m=\{m_{t,i}:t=0,\ldots,T,\ i\in\mathcal V_N\}$ need not coincide
with the observed-law conditional means in $m_0$.
It induces the
backward recursion
\begin{equation}
	\label{eq:candidate-outcome-recursion}
	\begin{aligned}
		R_{T+1,i}^{m}
		&=
		Y_{T,i},\\
		Q_{t,i}^{m}(h)
		&=
		\sum_{s\in\mathcal S_{t,i}}
		m_{t,i}(h,s)
		q_{t,i}^{\bar a,\alpha}(s\mid h),\\
		R_{t,i}^{m}
		&=
		Q_{t,i}^{m}(H_{t,i}),
		\qquad
		t=T,T-1,\ldots,0.
	\end{aligned}
\end{equation}
The candidate and true recursions use the same target conditional
distribution $q_{t,i}^{\bar a,\alpha}$ at each $(t,i)$.
Setting $m=m_0$ recovers the true recursive
quantities in \eqref{eq:true-outcome-regression-target}.

The fitted collection
$\widehat m=\{\widehat m_{t,i}:t=0,\ldots,T,\ i\in\mathcal V_N\}$ is
constructed backward, starting from $\widehat R_{T+1,i}=Y_{T,i}$. At
time $t$, $\widehat m_{t,i}$ estimates the conditional mean of
$\widehat R_{t+1,i}$ given $(H_{t,i},S_{t,i})$. 
In the single-network setting, the regressions may be fitted through a
pooled specification that shares parameters across nodes.
Given a working model $m_t(h,s;\beta_t)$ and loss $\ell_t^{m}$, a pooled
estimator may, for example, satisfy
$$
\widehat\beta_t
\in
\argmin_{\beta_t}
\sum_{i\in\mathcal V_N}
\ell_t^{m}
\left\{
\widehat R_{t+1,i},
m_t(H_{t,i},S_{t,i};\beta_t)
\right\},
$$
with $\widehat m_{t,i}(h,s)=m_t(h,s;\widehat\beta_t)$. This pooling is
a fitting choice and does not impose stochastic independence across
nodes. The fitted recursive quantities are
$\widehat Q_{t,i}(h)=Q_{t,i}^{\widehat m}(h)$ and
$\widehat R_{t,i}=R_{t,i}^{\widehat m}$.

For any candidate collection $m$ for which the relevant expectations
exist, the localized $\operatorname{g}$-computation population
functional is
\begin{equation}
	\label{eq:localized-gcomp-functional}
	\Psi_{T,\operatorname{g}}^{(N)}(\bar a;\alpha;m)
	=
	\frac{1}{N}
	\sum_{i\in\mathcal V_N}
	\mathbb E_{P_0}
	\left[
	R_{0,i}^{m}
	\right].
\end{equation}
At $m=m_0$, Equation~\eqref{eq:recursive-gcomp-identification} gives
$$
\Psi_{T,\operatorname{g}}^{(N)}(\bar a;\alpha;m_0)
=
\Psi_T^{(N)}(\bar a;\alpha).
$$
The fitted recursion yields the localized $\operatorname{g}$-computation estimator
\begin{equation}
	\label{eq:localized-gcomp-estimator}
	\widehat\Psi_{T,\operatorname{g}}^{(N)}(\bar a;\alpha)
	=
	\frac{1}{N}
	\sum_{i\in\mathcal V_N}
	\widehat R_{0,i}.
\end{equation}
This estimator is not doubly
robust and generally requires consistent estimation of the outcome-side
recursion $m_0$.

Each contrast is formed from fitted localized
$\operatorname{g}$-computation estimates of the corresponding target
means. The resulting direct and spillover estimators are
\begin{equation}
	\label{eq:localized-gcomp-effect-contrasts}
	\begin{aligned}
		\widehat{\operatorname{DE}}_{T,\operatorname{g}}^{(N)}(\bar a,\bar a';\alpha)
		&=
		\widehat\Psi_{T,\operatorname{g}}^{(N)}(\bar a;\alpha)
		-
		\widehat\Psi_{T,\operatorname{g}}^{(N)}(\bar a';\alpha),\\
		\widehat{\operatorname{IE}}_{T,\operatorname{g}}^{(N)}(\bar a;\alpha,\alpha')
		&=
		\widehat\Psi_{T,\operatorname{g}}^{(N)}(\bar a;\alpha)
		-
		\widehat\Psi_{T,\operatorname{g}}^{(N)}(\bar a;\alpha').
	\end{aligned}
\end{equation}

\subsection{Local exposure weights and recursive residuals}

\label{subsec:local-weighting-augmentation}

To construct the residual augmentation, let
$\pi=\{\pi_{t,i}:t=0,\ldots,T,\ i\in\mathcal V_N\}$ denote a candidate
observed local exposure mechanism.
The target conditional distribution
$q_{t,i}^{\bar a,\alpha}$ remains fixed by the intervention, whereas
$\pi$ may differ from the true observed mechanism $\pi_0$.
For every $t=0,\ldots,T$, $i\in\mathcal V_N$,
target-supported value $h$ of $H_{t,i}$, and
$s\in\mathcal S_{t,i}$, require
$$
q_{t,i}^{\bar a,\alpha}(s\mid h)>0
\quad\Longrightarrow\quad
\pi_{t,i}(s\mid h)>0.
$$
This candidate-support condition ensures that target-to-candidate
ratios are well defined on the target local exposure support.
The resulting weights provide the inverse-probability correction for
the reduced local exposure process
\citep{LiuHudgensBeckerDreps2016}.

For a generic candidate mechanism $\pi$, define the cumulative
target-to-candidate local exposure weight by
\begin{equation}
	\label{eq:candidate-cumulative-local-exposure-weight}
	\bar W_{t,i}^{\bar a,\alpha}(\pi)
	=
	\prod_{u=0}^{t}
	\frac{
		q_{u,i}^{\bar a,\alpha}(S_{u,i}\mid H_{u,i})
	}{
		\pi_{u,i}(S_{u,i}\mid H_{u,i})
	},
	\qquad
	t=0,\ldots,T.
\end{equation}
Setting $\pi=\pi_0$ recovers the true cumulative weight in
\eqref{eq:true-cumulative-local-exposure-weight}.
Given the recursion induced by a candidate collection of outcome
regressions $m$ in \eqref{eq:candidate-outcome-recursion}, define
\begin{equation}
	\label{eq:time-specific-recursive-residual}
	\Delta_{t,i}^{m}
	=
	R_{t+1,i}^{m}
	-
	m_{t,i}(H_{t,i},S_{t,i}),
	\qquad
	t=0,\ldots,T.
\end{equation}
The weighted residual augmentation is
\begin{equation}
	\label{eq:weighted-residual-augmentation}
	\mathcal R_{T,i}^{(N)}(\bar a;\alpha;m,\pi)
	=
	\sum_{t=0}^{T}
	\bar W_{t,i}^{\bar a,\alpha}(\pi)
	\Delta_{t,i}^{m}.
\end{equation}

Two elementary identities explain the role of
\eqref{eq:weighted-residual-augmentation} in the localized AIPW
construction. If the outcome recursion is correct, so that $m=m_0$,
Assumption~\ref{ass:recursive-mean-reduction} gives
$$
\mathbb E_{P_0}
\left[
\Delta_{t,i}^{m_0}
\mid
\mathcal G_{t,i},S_{t,i}
\right]
=
0.
$$
For any candidate $\pi$ satisfying the candidate-support condition and
the required integrability conditions,
$\bar W_{t,i}^{\bar a,\alpha}(\pi)$ is measurable with respect to
$\sigma(\mathcal G_{t,i},S_{t,i})$. Hence
$$
\mathbb E_{P_0}
\left[
\bar W_{t,i}^{\bar a,\alpha}(\pi)
\Delta_{t,i}^{m_0}
\right]
=
0,
\qquad
t=0,\ldots,T.
$$

Under the conditions of
Corollary~\ref{cor:localized-weighted-representation},
correct specification of the exposure mechanism ($\pi=\pi_0$)
gives, for any candidate $m$ for which the displayed expectations
are finite,
$$
\mathbb E_{P_0}
\left[
\bar W_{t,i}^{\bar a,\alpha}(\pi_0)
m_{t,i}(H_{t,i},S_{t,i})
\right]
=
\mathbb E_{P_0}
\left[
\bar W_{t-1,i}^{\bar a,\alpha}(\pi_0)
R_{t,i}^{m}
\right],
\qquad
t=0,\ldots,T,
$$
with $\bar W_{-1,i}^{\bar a,\alpha}(\pi_0)=1$. 
This identity does not use
Assumption~\ref{ass:recursive-mean-reduction}.
Summing the weighted residual terms over time yields the telescoping
cancellation underlying the exposure-mechanism-correctness branch,
with the terminal weighted mean identified by
Corollary~\ref{cor:localized-weighted-representation}.

Let $\widehat\pi_{t,i}(s\mid h)$ estimate the conditional law of
$S_{t,i}$ given $H_{t,i}=h$, and write
$\widehat\pi=\{\widehat\pi_{t,i}:t=0,\ldots,T,\ i\in\mathcal V_N\}$.
In the single-network setting, the exposure mechanisms may be fitted
through a pooled specification that shares parameters across nodes.
For example,
given features $f_{A,t}(H_{t,i})$, a working family
$\pi_t(\cdot\mid f_{A,t}(h);\gamma_t)$, and a loss
$\ell_t^{\pi}$, a pooled estimator may satisfy
$$
\widehat\gamma_t
\in
\argmin_{\gamma_t}
\sum_{i\in\mathcal V_N}
\ell_t^{\pi}
\left\{
S_{t,i},
\pi_t(\cdot\mid f_{A,t}(H_{t,i});\gamma_t)
\right\},
$$
with
$\widehat\pi_{t,i}(s\mid h)=
\pi_t(s\mid f_{A,t}(h);\widehat\gamma_t)$.
When a component-wise specification is used,
it must define a valid joint conditional law on $\mathcal S_{t,i}$.
Estimated cumulative weights are obtained from
\eqref{eq:candidate-cumulative-local-exposure-weight} by setting
$\pi=\widehat\pi$.

For finite local exposure spaces and a fixed threshold
$\varepsilon>0$, small fitted probabilities may be lower-truncated
and renormalized:
$$
\widehat\pi_{t,i}^{\,\varepsilon}(s\mid h)
=
\frac{
	\max\{
	\widehat\pi_{t,i}(s\mid h),\varepsilon
	\}
}{
	\displaystyle
	\sum_{s'\in\mathcal S_{t,i}}
	\max\{
	\widehat\pi_{t,i}(s'\mid h),\varepsilon
	\}
},
\qquad
s\in\mathcal S_{t,i}.
$$
The corresponding estimated weights are obtained by substituting
$\widehat\pi^{\,\varepsilon}$ for $\widehat\pi$ in
\eqref{eq:candidate-cumulative-local-exposure-weight}.
This modification is a finite-sample stabilization device rather than
an identification condition and may introduce bias when the truncation
is active.

\subsection{The localized AIPW estimator}
\label{subsec:aipw-estimator}

This subsection combines the outcome-recursion component with the
weighted residual augmentation defined above. 
For a fixed target $(\bar a,\alpha)$, let
$\eta=(m,\pi)$ denote a candidate nuisance collection. The unit-level localized AIPW contribution is
\begin{equation}
	\label{eq:localized-aipw-contribution}
	\begin{aligned}
		\varphi_{T,i}^{(N)}(\bar a;\alpha;\eta)
		&=
		R_{0,i}^{m}
		+
		\mathcal R_{T,i}^{(N)}(\bar a;\alpha;m,\pi)\\
		&=
		R_{0,i}^{m}
		+
		\sum_{t=0}^{T}
		\bar W_{t,i}^{\bar a,\alpha}(\pi)
		\Delta_{t,i}^{m}.
	\end{aligned}
\end{equation}
The first term is the localized $\operatorname{g}$-computation
component, and the second is the weighted residual augmentation in
\eqref{eq:weighted-residual-augmentation}, with residuals defined in
\eqref{eq:time-specific-recursive-residual}. 
This is the augmented inverse-probability-weighted form specialized to
the longitudinal local exposure process on a fixed network
\citep{RobinsRotnitzkyZhao1994,BangRobins2005}.
When no ambiguity arises, we write
$\varphi_{T,i}^{(N)}(\eta)$, with the target dependence of the
recursion and weights understood.

Let $\widehat\eta=(\widehat m,\widehat\pi)$ denote the fitted nuisance
collection. The corresponding fixed-network target-mean estimator is
\begin{equation}
	\label{eq:localized-aipw-estimator}
	\widehat\Psi_{T,\mathrm{AIPW}}^{(N)}(\bar a;\alpha)
	=
	\frac{1}{N}
	\sum_{i\in\mathcal V_N}
	\varphi_{T,i}^{(N)}(\bar a;\alpha;\widehat\eta).
\end{equation}
When fitted probabilities are truncated and renormalized as described in
Section~\ref{subsec:local-weighting-augmentation},
$\widehat\eta^{\,\varepsilon}
=(\widehat m,\widehat\pi^{\,\varepsilon})$ replaces
$\widehat\eta$ in
\eqref{eq:localized-aipw-estimator}.
The estimator averages unit-level contributions over the fixed network,
and these contributions need not be independent under $P_0$.

The fitted outcome recursion and cumulative weights are
target-specific, whereas $\widehat\pi$ may be reused across targets
when the same exposure mappings, pre-assignment working histories,
model specification, and fitting procedure are used.
The AIPW estimators of the direct and spillover effects are the
corresponding linear contrasts of the target-mean estimates:
\begin{equation}
	\label{eq:aipw-direct-effect-estimator}
	\widehat{\operatorname{DE}}_{T,\mathrm{AIPW}}^{(N)}(\bar a,\bar a';\alpha)
	=
	\widehat\Psi_{T,\mathrm{AIPW}}^{(N)}(\bar a;\alpha)
	-
	\widehat\Psi_{T,\mathrm{AIPW}}^{(N)}(\bar a';\alpha),
\end{equation}
and
\begin{equation}
	\label{eq:aipw-spillover-effect-estimator}
	\widehat{\operatorname{IE}}_{T,\mathrm{AIPW}}^{(N)}(\bar a;\alpha,\alpha')
	=
	\widehat\Psi_{T,\mathrm{AIPW}}^{(N)}(\bar a;\alpha)
	-
	\widehat\Psi_{T,\mathrm{AIPW}}^{(N)}(\bar a;\alpha').
\end{equation}

The resulting procedure for a fixed target is summarized in
Algorithm~\ref{alg:localized-aipw-estimation}.
\begin{algorithm}[H]
	\caption{Localized AIPW estimation for a fixed target mixed intervention}
	\label{alg:localized-aipw-estimation}
	\small
	\begin{algorithmic}[1]
		
		\Require Observed data $O^{(N)}$, constructed
		$(H_{t,i},S_{t,i})$ for $i\in\mathcal V_N$ and
		$t=0,\ldots,T$, fixed target $(\bar a,\alpha)$,
		known or otherwise evaluable target kernels
		$q_{t,i}^{\bar a,\alpha}$, and, if fitted probabilities are
		truncated and renormalized, a fixed threshold $\varepsilon>0$

		\State Fit the observed local exposure mechanism
		$\widehat\pi$.
		
		\State Set
		$\widehat\pi^{\mathrm{use}}\gets
		\widehat\pi^{\,\varepsilon}$ if fitted probabilities are truncated
		and renormalized, and set
		$\widehat\pi^{\mathrm{use}}\gets\widehat\pi$ otherwise.
		
		\State Initialize
		$\widehat R_{T+1,i}\gets Y_{T,i}$ for every
		$i\in\mathcal V_N$.
		\For{$t=T,T-1,\ldots,0$}
		
		\State Fit the specified time-$t$ outcome regressions
		$\widehat m_{t,i}$ of $\widehat R_{t+1,i}$ on
		$(H_{t,i},S_{t,i})$ for all $i\in\mathcal V_N$.

		\State For every $i\in\mathcal V_N$, compute
		$\widehat Q_{t,i}$ using
		$q_{t,i}^{\bar a,\alpha}$ and set
		$\widehat R_{t,i}\gets
		\widehat Q_{t,i}(H_{t,i})$.
		\EndFor
		\State For every $i\in\mathcal V_N$ and
		$t=0,\ldots,T$, compute
		$\bar W_{t,i}^{\bar a,\alpha}
		(\widehat\pi^{\mathrm{use}})$ and
		$\Delta_{t,i}^{\widehat m}$.
		
		\State Compute the unit-level contributions in
		\eqref{eq:localized-aipw-contribution} and their average in
		\eqref{eq:localized-aipw-estimator}.

		\State \textbf{Optional:} Compute the localized
		$\operatorname{g}$-computation estimator in
		\eqref{eq:localized-gcomp-estimator}.
		
		\State For additional targets, repeat the target-specific
		backward recursion and weight computation, reusing
		$\widehat\pi^{\mathrm{use}}$ when the exposure mappings,
		pre-assignment working histories, model specification, fitting
		procedure, and, if applicable, truncation threshold remain unchanged,
		and form the contrasts in
		\eqref{eq:aipw-direct-effect-estimator} and
		\eqref{eq:aipw-spillover-effect-estimator}.
		
	\end{algorithmic}
\end{algorithm}

\begin{theorem}[Double robustness of the localized AIPW contribution]
	\label{thm:aipw-double-robustness}
	Fix a target mixed intervention $(\bar a,\alpha)$ and suppose that
	the conditions of
	Corollary~\ref{cor:localized-weighted-representation} hold. 
	Let $\eta=(m,\pi)$ be a nonrandom candidate nuisance collection
	satisfying the candidate-support condition in
	Section~\ref{subsec:local-weighting-augmentation}.
	Assume that the candidate nuisance functions and the resulting
	recursive quantities are measurable and that all random variables
	whose expectations or conditional expectations are used below are
	integrable.
	Suppose that at least one of the following conditions
	holds on the relevant support for every $t=0,\ldots,T$ and
	$i\in\mathcal V_N$:
	\begin{enumerate}[label=(\roman*)]
		\item $m=m_0$ and
		Assumption~\ref{ass:recursive-mean-reduction} holds;
		\item $\pi=\pi_0$.
	\end{enumerate}
	Then
	$$
	\mathbb E_{P_0}
	\left[
	\varphi_{T,i}^{(N)}(\bar a;\alpha;\eta)
	\right]
	=
	\psi_{T,i}^{(N)}(\bar a;\alpha),
	\qquad
	i\in\mathcal V_N.
	$$
	Consequently,
	$$
	\mathbb E_{P_0}
	\left[
	\frac{1}{N}
	\sum_{i\in\mathcal V_N}
	\varphi_{T,i}^{(N)}(\bar a;\alpha;\eta)
	\right]
	=
	\Psi_T^{(N)}(\bar a;\alpha).
	$$
\end{theorem}

Theorem~\ref{thm:aipw-double-robustness} is a population-level double
robustness statement for the localized contribution. 
Either the outcome-recursion branch or the observed
exposure-mechanism branch must be correct over the full longitudinal
sequence.
The double robustness result is established under the identification
conditions of
Corollary~\ref{cor:localized-weighted-representation}.
The exposure-mechanism-correct branch requires $\pi=\pi_0$, so
truncating and renormalizing probabilities at a fixed $\varepsilon$
generally does not preserve this equality.
The next section establishes consistency of the fitted estimator under
nuisance-replacement and dependence conditions.
A proof is given in Appendix~A.7 of the supplementary material.

\section{Large-sample inference under network dependence}
\label{sec:large-sample-inference}

This section studies large-sample behavior of the localized AIPW
estimator for a fixed target mixed intervention $(\bar a,\alpha)$. For
notational simplicity, write
$$
\widehat\Psi_T^{(N)}
\equiv
\widehat\Psi_{T,\mathrm{AIPW}}^{(N)}(\bar a;\alpha),
$$
where $\widehat\Psi_T^{(N)}$ denotes the unstabilized estimator based
on $\widehat\eta$.
We consider a sequence of nonrandom networks
$\{G_N:N\ge1\}$ with $N\to\infty$, while $T$, $k$, and $r_H$ remain
fixed. 
Expectations and variances at each $N$ are taken under the conditional
law given $G_N$, while probability limits and distributional statements
refer to the resulting sequence of conditional laws.
The unit-level localized AIPW contributions are network-dependent and
need not be identically distributed
\citep{KojevnikovMarmerSong2021}.
Their cross-unit dependence is represented through dependency
neighborhoods \citep{Janson1988,BaldiRinott1989}, while a separate
nuisance-replacement condition controls the first-order effect of
shared nuisance fitting.

\subsection{Asymptotic theory for the AIPW estimator}
\label{subsec:oracle-feasible-asymptotics}

For each $N$, let
$\eta_N^\star=(m_N^\star,\pi_N^\star)$ denote a deterministic
nuisance collection for the $N$-node network. The sequence
$\{\eta_N^\star:N\ge1\}$ serves as the reference sequence for the
fitted nuisance collection $\widehat\eta$, whose dependence on $N$ is
suppressed in the notation.

The true outcome-recursion and observed local exposure-mechanism
collections on the $N$-node network are denoted by $m_{0,N}$ and
$\pi_{0,N}$, respectively.
Define the outcome-recursion and exposure-mechanism correctness
classes by
$$
\begin{aligned}
	\mathcal M_{m,N}
	&=
	\left\{
	\eta_N=(m_N,\pi_N):
	m_N=m_{0,N}
	\text{ on the relevant support}
	\right\},\\
	\mathcal M_{\pi,N}
	&=
	\left\{
	\eta_N=(m_N,\pi_N):
	\pi_N=\pi_{0,N}
	\text{ on the relevant support}
	\right\}.
\end{aligned}
$$
The equalities are componentwise over $t=0,\ldots,T$ and
$i\in\mathcal V_N$ on the corresponding relevant supports.

\begin{assumption}[Union model]
	\label{ass:union-model}
	For each $N$, at least one of the following conditions holds:
	\begin{enumerate}[label=(\roman*)]
		\item
		$\eta_N^\star\in\mathcal M_{m,N}$ and
		Assumption~\ref{ass:recursive-mean-reduction} holds;
		\item
		$\eta_N^\star\in\mathcal M_{\pi,N}$.
	\end{enumerate}
\end{assumption}

Assumption~\ref{ass:union-model} states the two correctness branches
of Theorem~\ref{thm:aipw-double-robustness} for the deterministic
nuisance reference sequence.
For each $N$, at least one of the two correctness branches holds over
the full longitudinal sequence, and the outcome-recursion branch
additionally requires
Assumption~\ref{ass:recursive-mean-reduction}.
When no ambiguity arises, we suppress the network-size index and write
$m_0=m_{0,N}$, $\pi_0=\pi_{0,N}$,
$m^\star=m_N^\star$, $\pi^\star=\pi_N^\star$, and
$\eta^\star=\eta_N^\star=(m^\star,\pi^\star)$.

The estimation error decomposes into nuisance replacement, centered
oracle variation, and the reference-mean discrepancy:
\begin{equation}
	\label{eq:feasible-oracle-bias-decomposition}
	\begin{aligned}
		\widehat\Psi_T^{(N)}
		-
		\Psi_T^{(N)}(\bar a;\alpha)
		={}&
		\frac{1}{N}
		\sum_{i\in\mathcal V_N}
		\left[
		\varphi_{T,i}^{(N)}(\widehat\eta)
		-
		\varphi_{T,i}^{(N)}(\eta^\star)
		\right]
		\\
		&+
		\frac{1}{N}
		\sum_{i\in\mathcal V_N}
		\left[
		\varphi_{T,i}^{(N)}(\eta^\star)
		-
		\mathbb E_{P_0}
		\left\{
		\varphi_{T,i}^{(N)}(\eta^\star)
		\right\}
		\right]
		\\
		&+
		\frac{1}{N}
		\sum_{i\in\mathcal V_N}
		\left[
		\mathbb E_{P_0}
		\left\{
		\varphi_{T,i}^{(N)}(\eta^\star)
		\right\}
		-
		\psi_{T,i}^{(N)}(\bar a;\alpha)
		\right].
	\end{aligned}
\end{equation}
Define the unit-specific oracle mean and centered contribution by
\begin{equation}
	\label{eq:oracle-centered-contribution}
	\begin{aligned}
		\bar\varphi_{T,i}^{(N)}(\eta^\star)
		&=
		\mathbb E_{P_0}
		\left[
		\varphi_{T,i}^{(N)}(\eta^\star)
		\right],
		\\
		\xi_i^{(N)}
		&=
		\varphi_{T,i}^{(N)}(\eta^\star)
		-
		\bar\varphi_{T,i}^{(N)}(\eta^\star).
	\end{aligned}
\end{equation}
Unit-specific centering allows the oracle means to vary across units.
Under Assumption~\ref{ass:union-model} and the identification,
support, measurability, and integrability conditions of
Theorem~\ref{thm:aipw-double-robustness}, that theorem applies with
$\eta=\eta^\star$ and gives
$$
\bar\varphi_{T,i}^{(N)}(\eta^\star)
=
\psi_{T,i}^{(N)}(\bar a;\alpha),
\qquad
i\in\mathcal V_N.
$$
Hence the final term in
\eqref{eq:feasible-oracle-bias-decomposition} is identically zero, and
\begin{equation}
	\label{eq:oracle-centered-decomposition}
	\widehat\Psi_T^{(N)}
	-
	\Psi_T^{(N)}(\bar a;\alpha)
	=
	\frac{1}{N}
	\sum_{i\in\mathcal V_N}
	\xi_i^{(N)}
	+
	\frac{1}{N}
	\sum_{i\in\mathcal V_N}
	\left[
	\varphi_{T,i}^{(N)}(\widehat\eta)
	-
	\varphi_{T,i}^{(N)}(\eta^\star)
	\right].
\end{equation}

To characterize the first term in
\eqref{eq:oracle-centered-decomposition}, let
$B_N^\varphi(i)\subseteq\mathcal V_N$ denote a set of unit indices
such that $\varphi_{T,i}^{(N)}(\eta^\star)$ is measurable with respect
to
$$
\sigma
\left\{
L_{t,j},A_{t,j},Y_{t,j}:
j\in B_N^\varphi(i),\ t=0,\ldots,T
\right\}.
$$
Under finite-radius localization,
\(B_N^\varphi(i)\) may be taken as a closed finite-radius
neighborhood or a conservative enlargement containing all units whose
observed variables enter the oracle contribution.
Let $\{D_N(i):i\in\mathcal V_N\}$ be a symmetric family of effective
dependency neighborhoods satisfying
$$
\{i\}
\cup
\left\{
j:
B_N^\varphi(i)\cap B_N^\varphi(j)\ne\varnothing
\right\}
\subseteq
D_N(i).
$$
The inclusion treats overlap between these sets of unit indices as a
possible source of dependence, while
Assumption~\ref{ass:local-dependence-moment}(i) imposes independence
outside the effective neighborhoods.
Let
\begin{equation}
	\label{eq:max-dependency-neighborhood-size}
	D_N^{\max}
	=
	\max_{i\in\mathcal V_N}
	|D_N(i)|,
\end{equation}
and, for $B\subseteq\mathcal V_N$, write
$$
D_N(B) =
\bigcup_{j\in B}D_N(j).
$$
\begin{assumption}[Oracle local dependence and contribution moment bound]
	\label{ass:local-dependence-moment} 
	The following conditions hold.
	\begin{enumerate}[label=(\roman*)]
		\item For every $N\geq1$ and any
		$I,J\subseteq\mathcal V_N$, if
		$I\cap D_N(J)=\varnothing$, then
		$$
		\sigma\left(\xi_i^{(N)}:i\in I\right)
		\perp\!\!\!\perp
		\sigma\left(\xi_j^{(N)}:j\in J\right).
		$$
		
		\item There exist $p>4$ and $C_\xi<\infty$ such that
		$$
		\sup_{N\geq1}
		\max_{i\in\mathcal V_N}
		\mathbb E_{P_0}
		\left[
		\left|\xi_i^{(N)}\right|^p
		\right]
		\le C_\xi.
		$$
	\end{enumerate}
\end{assumption}
Define the oracle variance scale by
\begin{equation}
	\label{eq:oracle-variance-scale}
	\sigma_N^2
	=
	\operatorname{Var}_{P_0}
	\left(
	N^{-1/2}
	\sum_{i\in\mathcal V_N}
	\xi_i^{(N)}
	\right).
\end{equation}
Under Assumption~\ref{ass:local-dependence-moment}(i),
$$
\sigma_N^2 = 
\frac{1}{N}
\sum_{i\in\mathcal V_N}
\sum_{j\in D_N(i)}
\operatorname{Cov}_{P_0}
\left(
\xi_i^{(N)},\xi_j^{(N)}
\right).
$$

\begin{assumption}[Oracle variance scale and central limit condition]
	\label{ass:dependency-clt}
	Let $\sigma_N=(\sigma_N^2)^{1/2}$. 
	As $N\to\infty$,
	\begin{enumerate}[label=(\roman*)]
		\item there exist constants
		$0<c_\sigma<C_\sigma<\infty$ such that
		$$
		c_\sigma
		\le
		\sigma_N^2
		\le
		C_\sigma
		$$
		for all sufficiently large $N$;
		\item
		$$
		\frac{
			N^{-1/2}
			\sum_{i\in\mathcal V_N}
			\xi_i^{(N)}
		}{
			\sigma_N
		}
		\rightsquigarrow
		\mathcal N(0,1).
		$$
	\end{enumerate}
\end{assumption}
Assumption~\ref{ass:dependency-clt} specifies a nondegenerate
root-$N$ variance scale and directly imposes asymptotic normality of
the standardized oracle sum.
A sufficient condition for
Assumption~\ref{ass:dependency-clt}(ii), stated in terms of the
effective dependency neighborhoods, the moment bound in
Assumption~\ref{ass:local-dependence-moment}(ii), and the oracle
variance scale, is given in Proposition~B.1 of the supplementary material.
In particular, under the moment and variance conditions stated above,
Proposition~B.1 shows that the central limit condition holds when
$D_N^{\max}=O(N^{\delta_D})$ for some
$0\leq\delta_D<(p-2)/(2(p-1))$.

\begin{theorem}[Oracle consistency and asymptotic normality]
	\label{thm:oracle-consistency-clt}
	Suppose that the conditions of
	Corollary~\ref{cor:localized-weighted-representation} and
	Assumptions~\ref{ass:union-model} and
	\ref{ass:dependency-clt} hold.
	Assume further that $\eta^\star$
	satisfies the candidate-support condition in
	Section~\ref{subsec:local-weighting-augmentation}, that its kernels
	and recursive quantities are measurable, and that the required
	conditional expectations and oracle contribution terms are well
	defined and integrable. Then
	$$
	\frac{1}{N}
	\sum_{i\in\mathcal V_N}
	\varphi_{T,i}^{(N)}(\bar a;\alpha;\eta^\star)
	-
	\Psi_T^{(N)}(\bar a;\alpha)
	=
	\frac{1}{N}
	\sum_{i\in\mathcal V_N}
	\xi_i^{(N)}
	\xrightarrow{p}
	0.
	$$
	Moreover, 
	$$
	\frac{
		\sqrt N
		\left[
		N^{-1}
		\sum_{i\in\mathcal V_N}
		\varphi_{T,i}^{(N)}(\bar a;\alpha;\eta^\star)
		-
		\Psi_T^{(N)}(\bar a;\alpha)
		\right]
	}{
		\sigma_N
	}
	\rightsquigarrow
	\mathcal N(0,1).
	$$
\end{theorem}

\begin{assumption}[Nuisance convergence and oracle equivalence]
	\label{ass:oracle-equivalence}
	Let $\|\cdot\|_{\mathcal H_N}$ be an $N$-indexed norm on the space of
	nuisance collections. The following conditions hold:
	\begin{enumerate}[label=(\roman*)]
		\item
		$$
		\|\widehat\eta-\eta_N^\star\|_{\mathcal H_N}
		=
		o_p(1);
		$$
		\item
		$$
		\frac{1}{N}
		\sum_{i\in\mathcal V_N}
		\left[
		\varphi_{T,i}^{(N)}(\bar a;\alpha;\widehat\eta)
		-
		\varphi_{T,i}^{(N)}(\bar a;\alpha;\eta^\star)
		\right]
		=
		o_p(N^{-1/2}).
		$$
	\end{enumerate}
\end{assumption}
Condition (i) requires $\widehat\eta$ to converge to
$\eta_N^\star$ in the $N$-indexed norm, but does not by itself
imply the $o_p(N^{-1/2})$ contribution-replacement rate in
condition (ii).
Condition (ii) requires the aggregate change induced by replacing
$\eta^\star$ with $\widehat\eta$ to be $o_p(N^{-1/2})$, thereby
controlling the first-order effect of shared nuisance fitting across units.
Appendix~B.3 of the supplementary material gives abstract sufficient
conditions for condition (ii).

\begin{theorem}[Asymptotic linearity, consistency, and normality of the feasible AIPW estimator]
	\label{thm:plugin-consistency-clt}
	Under the conditions of
	Theorem~\ref{thm:oracle-consistency-clt} and
	Assumption~\ref{ass:oracle-equivalence},
	$$
	\widehat\Psi_T^{(N)}
	-
	\Psi_T^{(N)}(\bar a;\alpha)
	=
	\frac{1}{N}
	\sum_{i\in\mathcal V_N}
	\xi_i^{(N)}
	+
	o_p(N^{-1/2}).
	$$
	Consequently,
	$$
	\widehat\Psi_T^{(N)}
	-
	\Psi_T^{(N)}(\bar a;\alpha)
	\xrightarrow{p}
	0.
	$$
	Moreover,
	$$
	\frac{
		\sqrt N
		\left\{
		\widehat\Psi_T^{(N)}
		-
		\Psi_T^{(N)}(\bar a;\alpha)
		\right\}
	}{
		\sigma_N
	}
	\rightsquigarrow
	\mathcal N(0,1).
	$$
\end{theorem}

Theorem~\ref{thm:plugin-consistency-clt} transfers the oracle linear
expansion and Gaussian limit to the fitted AIPW estimator only under
Assumption~\ref{ass:oracle-equivalence}.
This requirement is not implied by the population-level
double-robustness result. Fitted-estimator inference is therefore
conditional on this high-level assumption, whose applicability depends
on the nuisance-fitting procedure and the cross-unit dependence
structure.

\subsection{Sandwich variance estimation under network dependence}
\label{subsec:graph-sandwich}

Scalar Wald inference for $\Psi_T^{(N)}(\bar a;\alpha)$ requires
estimating the root-$N$ oracle variance scale $\sigma_N^2$ in
\eqref{eq:oracle-variance-scale}.
We use the symmetric effective dependency neighborhoods $D_N(i)$ from
Section~\ref{subsec:oracle-feasible-asymptotics} to specify which pairs
of unit-level contributions enter the variance estimator.
The quadratic-form stability condition below controls the effect of
shared nuisance fitting on variance estimation.

Write
$
\widehat\varphi_i
=
\varphi_{T,i}^{(N)}(\bar a;\alpha;\widehat\eta),
i\in\mathcal V_N .
$
The fitted target-mean estimator and the sample-centered fitted
contributions are
$$
\widehat\Psi_T^{(N)}
=
\frac{1}{N}
\sum_{i\in\mathcal V_N}
\widehat\varphi_i,
\qquad
\widehat\xi_i
= \widehat\varphi_i
-
\widehat\Psi_T^{(N)} .
$$
Sample centering avoids estimating the unit-specific oracle means
$\bar\varphi_{T,i}^{(N)}(\eta^\star)$.
Thus, $\widehat\xi_i$ is not the oracle-centered contribution
$\xi_i^{(N)}$. The quadratic-form stability condition below requires
the fitted quadratic form based on $\widehat\xi_i$ to match its oracle
counterpart asymptotically.
The graph-based sandwich estimator of $\sigma_N^2$ is
\begin{equation}
	\label{eq:graph-sandwich-variance}
	\widehat\sigma_N^2
	=
	\frac{1}{N}
	\sum_{i\in\mathcal V_N}
	\sum_{j\in D_N(i)}
	\widehat\xi_i\widehat\xi_j .
\end{equation}

\begin{assumption}[Stability of the graph-based sandwich estimator]
	\label{ass:graph-sandwich-stability}
	The following conditions hold.
	\begin{enumerate}[label=(\roman*)]
		\item \textit{Covariance support.}
		The variance-estimation neighborhoods cover the oracle covariance
		support: for all $i,j\in\mathcal V_N$,
		$$
		\operatorname{Cov}_{P_0}
		\left(
		\xi_i^{(N)},\xi_j^{(N)}
		\right)
		\neq0
		\quad\Longrightarrow\quad
		j\in D_N(i).
		$$
		
		\item \textit{Oracle quadratic-form stability.}
		The oracle graph quadratic form satisfies
		$$
		\frac{1}{N}
		\sum_{i\in\mathcal V_N}
		\sum_{j\in D_N(i)}
		\left[
		\xi_i^{(N)}\xi_j^{(N)}
		-
		\mathbb E_{P_0}
		\left\{
		\xi_i^{(N)}\xi_j^{(N)}
		\right\}
		\right]
		=
		o_p(1).
		$$
		
		\item \textit{Fitted quadratic-form equivalence.}
		The graph quadratic form based on the fitted, sample-centered
		contributions is asymptotically equivalent to its oracle counterpart:
		$$
		\frac{1}{N}
		\sum_{i\in\mathcal V_N}
		\sum_{j\in D_N(i)}
		\left[
		\widehat\xi_i\widehat\xi_j
		-
		\xi_i^{(N)}\xi_j^{(N)}
		\right]
		=
		o_p(1).
		$$
	\end{enumerate}
\end{assumption}

Condition (ii) is a law of large numbers for the oracle graph quadratic
form over covariance-covering neighborhoods. 
Condition (iii) requires asymptotic equivalence between the fitted and
oracle quadratic forms. It accounts for both nuisance replacement and
the difference between global sample centering and unit-specific oracle
centering.
This requirement is distinct from
Assumption~\ref{ass:oracle-equivalence}(ii), which controls the
network-average nuisance-replacement error on the $N^{-1/2}$ scale.
Appendix~B.2 of the supplementary material gives a sufficient
condition for condition (ii), whereas Appendix~B.3 of
the supplementary material concerns
Assumption~\ref{ass:oracle-equivalence}(ii).

\begin{theorem}[Consistency of the graph-based sandwich variance estimator and studentized asymptotic normality]
	\label{thm:graph-sandwich}
	Under Assumption~\ref{ass:graph-sandwich-stability},
	$$
	\widehat\sigma_N^2-\sigma_N^2
	\xrightarrow{p}
	0.
	$$
	If the conditions of
	Theorem~\ref{thm:plugin-consistency-clt} also hold, then
	$$
	\frac{\widehat\sigma_N^2}{\sigma_N^2}
	\xrightarrow{p}
	1,
	\qquad
	P_0
	\left(
	\widehat\sigma_N^2>0
	\right)
	\longrightarrow
	1.
	$$
	On the event $\widehat\sigma_N^2>0$, let
	$\widehat\sigma_N=(\widehat\sigma_N^2)^{1/2}$. Then
	$$
	\frac{
		\sqrt N
		\left\{
		\widehat\Psi_T^{(N)}
		-
		\Psi_T^{(N)}(\bar a;\alpha)
		\right\}
	}{
		\widehat\sigma_N
	}
	\rightsquigarrow
	\mathcal N(0,1).
	$$
\end{theorem}

Theorem~\ref{thm:graph-sandwich} justifies scalar Wald
inference for the fixed target mean under $(\bar a,\alpha)$. On the
event $\widehat\sigma_N^2>0$, the estimated standard error is
$$
\widehat{\operatorname{se}}
\left\{
\widehat\Psi_T^{(N)}
\right\}
=
\left(
\frac{\widehat\sigma_N^2}{N}
\right)^{1/2}.
$$
Given $\tau\in(0,1)$, the corresponding asymptotic
$1-\tau$ Wald confidence interval is
\begin{equation}
	\label{eq:scalar-wald-ci}
	\widehat\Psi_T^{(N)}
	\pm
	z_{1-\tau/2}
	\widehat{\operatorname{se}}
	\left\{
	\widehat\Psi_T^{(N)}
	\right\},
\end{equation}
where $z_{1-\tau/2}$ is the $1-\tau/2$ standard-normal quantile.

\subsection{Inference for direct and spillover effects}
\label{subsec:effect-contrast-inference}

Section~\ref{subsec:graph-sandwich} gives scalar Wald inference for a
single target mean. 
Direct and spillover effects are fixed linear contrasts of the target
means in \eqref{eq:direct-effect} and \eqref{eq:spillover-effect}, so
inference for these effects requires the joint covariance matrix of
the corresponding target-mean estimators.

The three mixed interventions associated with the target means in
\eqref{eq:direct-effect} and \eqref{eq:spillover-effect} are indexed as
$$
(\bar a_1,\alpha_1)=(\bar a,\alpha),
\qquad
(\bar a_2,\alpha_2)=(\bar a',\alpha),
\qquad
(\bar a_3,\alpha_3)=(\bar a,\alpha').
$$
Stack the corresponding target means and localized AIPW estimators as
\begin{equation}
	\label{eq:joint-target-estimator-vectors}
	\begin{aligned}
		\boldsymbol\Psi_T^{(N)}
		&=
		\left(
		\Psi_T^{(N)}(\bar a;\alpha),
		\Psi_T^{(N)}(\bar a';\alpha),
		\Psi_T^{(N)}(\bar a;\alpha')
		\right)^\top,\\
		\widehat{\boldsymbol\Psi}_T^{(N)}
		&=
		\left(
		\widehat\Psi_{T,\mathrm{AIPW}}^{(N)}(\bar a;\alpha),
		\widehat\Psi_{T,\mathrm{AIPW}}^{(N)}(\bar a';\alpha),
		\widehat\Psi_{T,\mathrm{AIPW}}^{(N)}(\bar a;\alpha')
		\right)^\top.
	\end{aligned}
\end{equation}
Define
\begin{equation}
	\label{eq:joint-effect-contrast}
	C
	=
	\begin{pmatrix}
		1 & -1 & 0\\
		1 & 0 & -1
	\end{pmatrix},
	\qquad
	\boldsymbol\Theta_T^{(N)}
	=
	C\boldsymbol\Psi_T^{(N)},
	\qquad
	\widehat{\boldsymbol\Theta}_T^{(N)}
	=
	C\widehat{\boldsymbol\Psi}_T^{(N)}.
\end{equation}
The two rows of $C$ correspond to the direct and spillover effects in
\eqref{eq:direct-effect} and \eqref{eq:spillover-effect},
respectively.

Write
$q_{\ell,t,i}=q_{t,i}^{\bar a_\ell,\alpha_\ell}$
for $\ell=1,2,3$.
The outcome recursions $m_{0,\ell}$, $m_\ell^\star$, and
$\widehat m_\ell$ are target-specific, whereas $\pi_0$, $\pi^\star$,
and $\widehat\pi$ may be shared across the three targets when the
exposure mappings, pre-assignment working histories, and
exposure-mechanism fitting procedure are common.
In that case,
$$
\eta_\ell^\star=(m_\ell^\star,\pi^\star),
\qquad
\widehat\eta_\ell=(\widehat m_\ell,\widehat\pi).
$$
The target conditional distribution $q_{\ell,t,i}$ is induced by the
corresponding mixed intervention and is not a nuisance component.
For each $i\in\mathcal V_N$ and $\ell=1,2,3$, define
$$
\widehat\varphi_{i\ell}
=
\varphi_{T,i}^{(N)}
(\bar a_\ell;\alpha_\ell;\widehat\eta_\ell),
\qquad
\widehat{\boldsymbol\varphi}_i
=
(\widehat\varphi_{i1},\widehat\varphi_{i2},
\widehat\varphi_{i3})^\top.
$$
The estimator vector in
\eqref{eq:joint-target-estimator-vectors} then satisfies
$$
\widehat{\boldsymbol\Psi}_T^{(N)}
=
\frac{1}{N}
\sum_{i\in\mathcal V_N}
\widehat{\boldsymbol\varphi}_i.
$$
The sample-centered fitted contribution vector is
\begin{equation}
	\label{eq:joint-centered-residual}
	\widehat{\boldsymbol\xi}_i
	=
	\widehat{\boldsymbol\varphi}_i
	-
	\widehat{\boldsymbol\Psi}_T^{(N)}.
\end{equation}
At each $N$, the union-model branch may differ across the three
targets, but for each target one branch must hold for every
$t=0,\ldots,T$ and $i\in\mathcal V_N$.

At each $(i,\ell)\in\mathcal V_N\times\{1,2,3\}$, let
$B_{N,\ell}^\varphi(i)\subseteq\mathcal V_N$ denote an observational
support, in the sense of
Section~\ref{subsec:oracle-feasible-asymptotics}, for
$\varphi_{T,i}^{(N)}
(\bar a_\ell;\alpha_\ell;\eta_\ell^\star)$.
Define the combined observational support by
$$
B_N^{\mathrm{vec}}(i)
=
\bigcup_{\ell=1}^3
B_{N,\ell}^\varphi(i).
$$
Let
$\{D_N^{\mathrm{vec}}(i):i\in\mathcal V_N\}$
be a symmetric family of effective dependency neighborhoods for the
vector contributions satisfying
$$
\{i\}
\cup
\left\{
j\in\mathcal V_N:
B_N^{\mathrm{vec}}(i)
\cap
B_N^{\mathrm{vec}}(j)
\ne\varnothing
\right\}
\subseteq
D_N^{\mathrm{vec}}(i).
$$
The inclusion treats within-target and cross-target overlaps of
observational supports as possible sources of dependence among the
oracle vector contributions.
When the three target-specific supports coincide and the same
conservative enlargement is used, the scalar neighborhoods $D_N(i)$
defined in Section~\ref{subsec:oracle-feasible-asymptotics} can also
be used by setting
$D_N^{\mathrm{vec}}(i)=D_N(i)$ for every
$i\in\mathcal V_N$.

Define the target-specific oracle contributions, their means, and the
corresponding centered contributions by
$$
\begin{aligned}
	\varphi_{i\ell}^\star
	&=
	\varphi_{T,i}^{(N)}
	(\bar a_\ell;\alpha_\ell;\eta_\ell^\star),
	&
	\bar\varphi_{i\ell}^\star
	&=
	\mathbb E_{P_0}(\varphi_{i\ell}^\star),
	\\
	\xi_{i\ell}^{(N)}
	&=
	\varphi_{i\ell}^\star-\bar\varphi_{i\ell}^\star,
	&
	\boldsymbol\xi_i^{(N)}
	&=
	(\xi_{i1}^{(N)},\xi_{i2}^{(N)},\xi_{i3}^{(N)})^\top.
\end{aligned}
$$
Under the target-specific union-model conditions and the identification,
support, measurability, and integrability conditions of
Theorem~\ref{thm:aipw-double-robustness},
$\bar\varphi_{i\ell}^\star
=
\psi_{T,i}^{(N)}(\bar a_\ell;\alpha_\ell)$.
Write
$$
\boldsymbol Z_N
=
N^{-1/2}
\sum_{i\in\mathcal V_N}
\boldsymbol\xi_i^{(N)}.
$$
The root-$N$ covariance scale for the target-mean vector and the
corresponding oracle and fitted graph-based covariance estimators are
\begin{equation}
	\label{eq:joint-target-covariance}
	\begin{aligned}
		\Sigma_{\Psi,N}
		&=
		\operatorname{Var}_{P_0}(\boldsymbol Z_N),
		\\
		\widetilde\Sigma_{\Psi,N}
		&=
		\frac1N
		\sum_{i\in\mathcal V_N}
		\sum_{j\in D_N^{\mathrm{vec}}(i)}
		\boldsymbol\xi_i^{(N)}
		\boldsymbol\xi_j^{(N)\top},
		\\
		\widehat\Sigma_{\Psi,N}
		&=
		\frac1N
		\sum_{i\in\mathcal V_N}
		\sum_{j\in D_N^{\mathrm{vec}}(i)}
		\widehat{\boldsymbol\xi}_i
		\widehat{\boldsymbol\xi}_j^\top.
	\end{aligned}
\end{equation}
Symmetry of the dependency neighborhoods ensures that both graph-based
covariance estimators are symmetric, although neither is guaranteed to
be positive semidefinite in finite samples.

\begin{assumption}[Fixed-dimensional Gaussian approximation and covariance stability]
	\label{ass:joint-limit-covariance-stability}
	As $N\to\infty$, with $d_{\mathrm{BL}}$ denoting the
	bounded-Lipschitz distance, the following conditions hold.
	\begin{enumerate}[label=(\roman*)]
		\item \textit{Asymptotic linearity and Gaussian approximation.}
		$$
		\sqrt N
		\left(
		\widehat{\boldsymbol\Psi}_T^{(N)}
		-
		\boldsymbol\Psi_T^{(N)}
		\right)
		=
		\boldsymbol Z_N+o_p(1),
		\qquad
		d_{\mathrm{BL}}
		\left\{
		\mathcal L(\boldsymbol Z_N),
		\mathcal N_3(0,\Sigma_{\Psi,N})
		\right\}
		\longrightarrow0.
		$$
		
		\item \textit{Oracle covariance consistency.}
		$$
		\left\|
		\widetilde\Sigma_{\Psi,N}
		-
		\Sigma_{\Psi,N}
		\right\|_{\mathrm{op}}
		=
		o_p(1).		
		$$
		
		\item \textit{Equivalence of the fitted and oracle covariance estimators.}
		$$
		\left\|
		\widehat\Sigma_{\Psi,N}
		-
		\widetilde\Sigma_{\Psi,N}
		\right\|_{\mathrm{op}}
		=
		o_p(1).
		$$
	\end{enumerate}

\end{assumption}

Assumption~\ref{ass:joint-limit-covariance-stability} separates
fixed-dimensional asymptotic linearity and Gaussian approximation from
the two covariance-estimation conditions.
By the triangle inequality,
$$
\left\|
\widehat\Sigma_{\Psi,N}
-
\Sigma_{\Psi,N}
\right\|_{\mathrm{op}}
=
o_p(1).
$$
The covariance scale $\Sigma_{\Psi,N}$ may vary with $N$ and need not
converge to a fixed limit.
Sufficient conditions for the asymptotic linearity and Gaussian
approximation in part (i) are given in Proposition~B.2 of
the supplementary material.
A vector extension of the graph quadratic-form argument that verifies
the oracle covariance condition in part (ii) is given in
Corollary~B.1 of the supplementary material.

The contrast representation gives
$$
\sqrt N
\left(
\widehat{\boldsymbol\Theta}_T^{(N)}
-
\boldsymbol\Theta_T^{(N)}
\right)
=
C
\sqrt N
\left(
\widehat{\boldsymbol\Psi}_T^{(N)}
-
\boldsymbol\Psi_T^{(N)}
\right).
$$
The root-$N$ covariance scale for the effect vector, the corresponding
graph-based covariance estimator, and the resulting variance estimator
for $\widehat{\boldsymbol\Theta}_T^{(N)}$ are
\begin{equation}
	\label{eq:joint-effect-covariance}
	\Sigma_{\Theta,N}
	=
	C\Sigma_{\Psi,N}C^\top,
	\qquad
	\widehat\Sigma_{\Theta,N}
	=
	C\widehat\Sigma_{\Psi,N}C^\top,
	\qquad
	\widehat{\operatorname{Var}}
	\left\{
	\widehat{\boldsymbol\Theta}_T^{(N)}
	\right\}
	=
	\frac{1}{N}
	\widehat\Sigma_{\Theta,N}.
\end{equation}

\begin{corollary}[Marginal inference for direct and spillover effects]
	\label{cor:joint-effect-inference}
	Under
	Assumption~\ref{ass:joint-limit-covariance-stability},
	$$
	d_{\mathrm{BL}}
	\left\{
	\mathcal L
	\left[
	\sqrt N
	\left(
	\widehat{\boldsymbol\Theta}_T^{(N)}
	-
	\boldsymbol\Theta_T^{(N)}
	\right)
	\right],
	\mathcal N_2(0,\Sigma_{\Theta,N})
	\right\}
	\longrightarrow0,
	$$
	and
	$$
	\left\|
	\widehat\Sigma_{\Theta,N}
	-
	\Sigma_{\Theta,N}
	\right\|_{\mathrm{op}}
	=
	o_p(1).
	$$
	Suppose that, for each $\iota=1,2$, there exists a constant
	$c_{\Theta,\iota}>0$ such that
	$$
	(\Sigma_{\Theta,N})_{\iota\iota}
	\geq c_{\Theta,\iota}
	$$
	for all sufficiently large \(N\). Then
	$$
	P_0
	\left\{
	(\widehat\Sigma_{\Theta,N})_{\iota\iota}>0
	\right\}
	\longrightarrow1.
	$$
	On the event
	\((\widehat\Sigma_{\Theta,N})_{\iota\iota}>0\),
	$$
	\frac{
		\sqrt N
		\left(
		\widehat\Theta_{T,\iota}^{(N)}
		-
		\Theta_{T,\iota}^{(N)}
		\right)
	}{
		\left\{
		(\widehat\Sigma_{\Theta,N})_{\iota\iota}
		\right\}^{1/2}
	}
	\rightsquigarrow
	\mathcal N(0,1).
	$$
\end{corollary}

Given $\tau\in(0,1)$ and $\iota\in\{1,2\}$, the asymptotic
$1-\tau$ marginal Wald confidence interval is defined on the event
$(\widehat\Sigma_{\Theta,N})_{\iota\iota}>0$ by
\begin{equation}
	\label{eq:joint-marginal-wald-ci}
	\widehat\Theta_{T,\iota}^{(N)}
	\ \pm
	z_{1-\tau/2}
	\left\{
	\frac{
		(\widehat\Sigma_{\Theta,N})_{\iota\iota}
	}{N}
	\right\}^{1/2}.
\end{equation}
Here, $\iota=1$ indexes the direct effect and $\iota=2$ indexes the
spillover effect.
The intervals in \eqref{eq:joint-marginal-wald-ci} are marginal
confidence intervals for the individual components and do not
guarantee simultaneous $1-\tau$ coverage of both effects.
The diagonal entries of
$\widehat\Sigma_{\Theta,N}
=
C\widehat\Sigma_{\Psi,N}C^\top$
include the covariance terms between the target-mean estimators forming
each effect estimator, and these terms are required when computing the
marginal standard errors.

\section{Simulation study}
\label{sec:simulation}

The simulation study assesses the finite-sample behavior of the
localized estimators under fixed-network longitudinal interference.
The main analyses compare oracle and fitted versions of the localized
AIPW estimator, evaluate standard errors obtained from the graph-based
sandwich estimator, and assess performance under the four
nuisance-specification scenarios.
Sensitivity analyses then vary the exposure summary and locality
specification and examine different lower bounds for the fitted
observed-state probabilities entering the AIPW denominators under
limited positivity.
The localized
$\operatorname{g}$-computation estimator is reported as an
outcome-regression benchmark, and both point estimation and
componentwise marginal inference are evaluated for the direct and
spillover effects.

\subsection{Simulation design}
\label{subsec:simulation-design}

The baseline design uses a fixed ring network, yielding a sparse,
bounded-degree graph without endpoint effects.
For
$N\in\{60,120,240\}$, let
$G_N=(\mathcal V_N,\mathcal E_N)$ be the ring graph on
$\mathcal V_N=\{1,\ldots,N\}$, with indices understood modulo $N$ and
$$
\mathcal N_i=\{i-1,i+1\},
\qquad
|\mathcal N_i|=2.
$$
The longitudinal process has $T=2$ and is observed at
$t=0,1,2$. At each time, $L_{t,i}$ is continuous, $A_{t,i}$ is
binary, and $Y_{t,i}$ is continuous. For initialization, set
$A_{-1,i}=Y_{-1,i}=0$ for every $i\in\mathcal V_N$.

Baseline network dependence is introduced through latent node shocks.
Let $\zeta_i\overset{\mathrm{iid}}{\sim} \mathcal N(0,1)$ and
$\bar\zeta_i=|\mathcal N_i|^{-1}
\sum_{j\in\mathcal N_i}\zeta_j$. The baseline covariate satisfies
$$
L_{0,i}
=
\ell_0+\ell_1\zeta_i+\ell_2\bar\zeta_i
+e_{0,i}^L.
$$
At each $t=0,1,2$, treatments are generated independently across
units conditional on the complete pre-assignment history, with
$$
A_{t,i}
\mid
\bar L_t,\bar A_{t-1},\bar Y_{t-1}
\sim
\operatorname{Bernoulli}(p_{t,i}),
\qquad
i\in\mathcal V_N,
$$
with
$$
\operatorname{logit}(p_{t,i})
=
\gamma_{0t}
+\gamma_LL_{t,i}
+\gamma_AA_{t-1,i}
+\gamma_YY_{t-1,i}.
$$
The local exposure state records the focal treatment and the number
of treated neighbors:
$$
U_{t,i}
=
\sum_{j\in\mathcal N_i}A_{t,j},
\qquad
S_{t,i}=(A_{t,i},U_{t,i}),
\qquad
U_{t,i}\in\{0,1,2\}.
$$
At each $t=0,1,2$, the outcome model is
$$
Y_{t,i}
=
\beta_{0t}
+\beta_LL_{t,i}
+\beta_AA_{t,i}
+\beta_UU_{t,i}
+\beta_{AU}A_{t,i}U_{t,i}
+\beta_YY_{t-1,i}
+e_{t,i}^Y,
$$
and, for $t<T$, covariates evolve according to
$$
L_{t+1,i}
=
\delta_0
+\delta_LL_{t,i}
+\delta_AA_{t,i}
+\delta_UU_{t,i}
+\delta_YY_{t,i}
+e_{t+1,i}^L.
$$
The error terms are mutually independent and are independent of
$\{\zeta_i\}_{i=1}^N$, with
$$
e_{0,i}^L
\sim
\mathcal N(0,\sigma_{L0}^2),
\qquad
e_{t,i}^Y
\sim
\mathcal N(0,\sigma_Y^2),
\quad
t=0,1,2,
$$
$$
e_{t,i}^L
\sim
\mathcal N(0,\sigma_L^2),
\quad
t=1,2,
\qquad
i\in\mathcal V_N.
$$
Under both the observed and target treatment mechanisms, treatment
draws are generated using randomization independent of the outcome
and subsequent covariate innovations.
Table~\ref{tab:simulation-dgp-parameters} collects the parameter
values for the baseline data-generating process (DGP).
This DGP creates baseline network dependence, local interference
through treated-neighbor exposure, and longitudinal feedback among
covariates, treatments, and outcomes.

\begin{table}[!htbp]
	\centering
	\caption{Parameter settings for the baseline DGP}
	\label{tab:simulation-dgp-parameters}
	\small
	\begin{tabular}{lll}
		\toprule
		Model component & Parameters & Values \\
		\midrule
		Baseline covariate model
		&
		$\ell_0,\ell_1,\ell_2,\sigma_{L0}$
		&
		$0,\ 0.7,\ 0.2,\ 1$
		\\
		Treatment model
		&
		$\gamma_{00},\gamma_{01},\gamma_{02},
		\gamma_L,\gamma_A,\gamma_Y$
		&
		$0,\ 0,\ 0,\ 0.20,\ 0.10,\ 0.05$
		\\
		Outcome model
		&
		$\beta_{00},\beta_{01},\beta_{02},
		\beta_L,\beta_A,\beta_U$
		&
		$0,\ 0.1,\ 0.2,\ 0.7,\ 0.8,\ 0.6$
		\\
		&
		$\beta_{AU},\beta_Y,\sigma_Y$
		&
		$0.5,\ 0.4,\ 1$
		\\
		Covariate evolution model
		&
		$\delta_0,\delta_L,\delta_A,\delta_U,\delta_Y,\sigma_L$
		&
		$0,\ 0.6,\ 0.3,\ 0.25,\ 0.3,\ 1$
		\\
		\bottomrule
	\end{tabular}
\end{table}

The working history used in the simulation consists of the current
covariates and lagged treatments and outcomes from the closed
one-neighborhood,
$$
H_{t,i}^{\mathrm{sim}}
=
\left(
(L_{t,j},A_{t-1,j},Y_{t-1,j})
:
j\in\{i\}\cup\mathcal N_i
\right).
$$
At $t=0$, the lagged treatment and outcome components are set to zero.
The outcome-side regressions use $L_{t,i}$ and $Y_{t-1,i}$ from
$H_{t,i}^{\mathrm{sim}}$ along with the current exposure state $(a,u)$.
The fitted conditional distribution of $S_{t,i}$ is induced by the
fitted Bernoulli treatment probabilities for $i$ and its two
neighbors.

Under a target mixed intervention $(\bar a,\alpha)$, the focal
treatment path is fixed at $\bar a$, whereas the nonfocal treatments
are assigned independently across units and times according to
$\operatorname{Bernoulli}(\alpha)$. 
The primary target mean is
$\Psi_T^{(N)}((1,1,1);0.55)$.
The direct and spillover effects are
$$
\begin{aligned}
	&
	\Psi_T^{(N)}((1,1,1);0.55)
	-
	\Psi_T^{(N)}((0,0,0);0.55),\\
	&
	\Psi_T^{(N)}((1,1,1);0.55)
	-
	\Psi_T^{(N)}((1,1,1);0.30),
\end{aligned}
$$
respectively. At each network size and target, the corresponding
$N$-indexed fixed-network target value is approximated independently
using $M_{\mathrm{truth}}=20{,}000$ target-intervention simulations.
The outer Monte Carlo experiment uses
$M_{\mathrm{MC}}=1{,}000$ observed-data replicates.

The fitted outcome recursion is initialized with
$\widehat R_{T+1,i}=Y_{T,i}$ and computed backward separately for
each target.
Under $g^\alpha$, the two neighboring treatments at each time are
independent $\operatorname{Bernoulli}(\alpha)$ variables, so
$U_{t,i}\sim\operatorname{Binomial}(2,\alpha)$ and the target
averaging step is
$$
\widehat Q_{t,i}(H_{t,i}^{\mathrm{sim}})
=
\sum_{u=0}^{2}
\binom{2}{u}
\alpha^u(1-\alpha)^{2-u}
\widehat m_t(H_{t,i}^{\mathrm{sim}};a_t,u),
\qquad
\widehat R_{t,i}
=
\widehat Q_{t,i}(H_{t,i}^{\mathrm{sim}}).
$$
The localized AIPW estimator then averages the unit-level
contributions obtained by adding the fitted weighted residual
augmentation to $\widehat R_{0,i}$, as specified in
Section~\ref{subsec:aipw-estimator}.
The oracle $\operatorname{g}$-computation and AIPW estimators use the
DGP-implied outcome recursion $m_0$, and the oracle AIPW estimator
also uses the DGP-implied observed local exposure mechanism $\pi_0$.
Under the baseline DGP, the recursive and weighted representations
of the target means hold without the terminal local change-of-measure
identity.
Appendix~C.1 of the supplementary material establishes these representations
and the corresponding population-level double robustness result.

The outcome-side working model is fitted separately at each time by
ordinary least squares pooled across units.
Under the linear DGP and the target averaging scheme above, the
correctly specified outcome-side working model is
$$
m_t^{\mathrm{cor}}(H_{t,i}^{\mathrm{sim}};a,u)
=
\beta_{0t}^{m,\mathrm{cor}}
+\beta_{Lt}^{m,\mathrm{cor}}L_{t,i}
+\beta_{Yt}^{m,\mathrm{cor}}Y_{t-1,i}
+\beta_{At}^{m,\mathrm{cor}}a
+\beta_{Ut}^{m,\mathrm{cor}}u
+\beta_{AU,t}^{m,\mathrm{cor}}au,
$$
whereas the misspecified model is
$$
m_t^{\mathrm{mis}}(H_{t,i}^{\mathrm{sim}};a,u)
=
\beta_{0t}^{m,\mathrm{mis}}
+\beta_{Lt}^{m,\mathrm{mis}}L_{t,i}
+\beta_{Yt}^{m,\mathrm{mis}}Y_{t-1,i}.
$$
The term involving $Y_{-1,i}$ is identically zero and is omitted when
fitting the time-$0$ outcome regressions.
The misspecified outcome model omits the terms in $a$, $u$, and $au$ and is therefore constant across the current exposure states $(a,u)$.
Consequently, the localized $\operatorname{g}$-computation estimates
are identical across the target interventions entering the direct and
spillover contrasts, so both estimated contrasts are identically zero.

The treatment-side nuisance model is fitted by pooled logistic
regression with time indicators. The correct specification is
$$
\operatorname{logit}
p_t^{\mathrm{cor}}(H_{t,i}^{\mathrm{sim}})
=
\vartheta_0^{\mathrm{cor}}
+\vartheta_1^{\mathrm{cor}}\mathbbm{1}\{t=1\}
+\vartheta_2^{\mathrm{cor}}\mathbbm{1}\{t=2\}
+\vartheta_L^{\mathrm{cor}}L_{t,i}
+\vartheta_A^{\mathrm{cor}}A_{t-1,i}
+\vartheta_Y^{\mathrm{cor}}Y_{t-1,i},
$$
and the misspecified specification is
$$
\operatorname{logit}
p_t^{\mathrm{mis}}(H_{t,i}^{\mathrm{sim}})
=
\vartheta_0^{\mathrm{mis}}
+\vartheta_1^{\mathrm{mis}}\mathbbm{1}\{t=1\}
+\vartheta_2^{\mathrm{mis}}\mathbbm{1}\{t=2\}
+\vartheta_L^{\mathrm{mis}}L_{t,i}.
$$
Under either treatment-side specification, let
$\widehat p_{t,j}$ denote the fitted probability that $A_{t,j}=1$.
The fitted conditional distribution of $S_{t,i}=(a,u)$ is induced by
the conditionally independent Bernoulli probabilities for $i$ and its
two neighbors:
$$
\widehat\pi_{t,i}
\left(
a,u
\mid
H_{t,i}^{\mathrm{sim}}
\right)
=
\widehat p_{t,i}^{\,a}
(1-\widehat p_{t,i})^{1-a}
\sum_{\substack{J\subseteq\mathcal N_i\\ |J|=u}}
\prod_{j\in J}\widehat p_{t,j}
\prod_{j\in\mathcal N_i\setminus J}
(1-\widehat p_{t,j}).
$$
Table~\ref{tab:simulation-nuisance-scenarios} combines the two
outcome-side specifications with the two treatment-side
specifications into four nuisance-specification scenarios.
The outcome- and treatment-side specifications assigned to a scenario
are used at every $t=0,1,2$. Thus, the correct outcome-side specification in E2 and the correct
treatment-side specification in E3 apply over the full longitudinal
sequence rather than at isolated time points.

\begin{table}[!htbp]
	\centering
	\caption{Specification scenarios for nuisance working models}
	\label{tab:simulation-nuisance-scenarios}
	\small
	\begin{tabular}{@{}llll@{}}
		\toprule
		Scenario & Outcome side & Treatment side & Correct longitudinal branch \\
		\midrule
		E1 & Correctly specified & Correctly specified
		& Both branches \\
		E2 & Correctly specified & Misspecified
		& Outcome-recursion branch \\
		E3 & Misspecified & Correctly specified
		& Exposure-mechanism branch \\
		E4 & Misspecified & Misspecified
		& Neither branch \\
		\bottomrule
	\end{tabular}
\end{table}

All nuisance models are fitted on the full observed network, without
node-level sample splitting or cross-fitting. 
For the reported finite-sample variance calculations, the graph-based
sandwich estimator uses a distance-two working covariance neighborhood
motivated by overlap of the observational supports
$B_N^\varphi(i)=\{i\}\cup\mathcal N_i$.
On the ring, this working neighborhood contains the five units within
graph distance two of $i$.
The same working covariance neighborhood is used for variance
estimation of the direct and spillover effects, whose
standard errors are the square roots of the corresponding diagonal
elements of $C\widehat\Sigma_{\Psi,N}C^\top/N$. Standard errors and
intervals for the localized $\operatorname{g}$-computation benchmark
are interpreted as descriptive finite-sample summaries. For each
estimator and estimand, we report bias, empirical standard deviation
(SD), average estimated standard error (SE), root mean squared error
(RMSE), and empirical coverage probability (CP) for nominal $95\%$
marginal intervals.

\subsection{Main simulation results}
\label{subsec:simulation-main-results}

\subsubsection{Target mean}
\label{subsec:oracle_asymptotic_validation}

The oracle analysis focuses on the target mean
$\Psi_T^{(N)}((1,1,1);0.55)$ and uses the nuisance functions implied by
the DGP and defined in Section~\ref{subsec:simulation-design}. This
isolates sampling variation from nuisance-estimation error.
Table~\ref{tab:oracle-gcomp-aipw-mean} reports the oracle performance
of the localized $\operatorname{g}$-computation and AIPW estimators
for this target mean.

\begin{table}[!htbp]
	\centering
	\caption{Oracle estimator performance for
		$\Psi_T^{(N)}((1,1,1);0.55)$ under the ring design}
	\label{tab:oracle-gcomp-aipw-mean}
	\small
	\begin{tabular}{lccccccc}
		\toprule
		Estimator & $N$ & Truth & Bias &  SD
		&  SE & RMSE & CP \\
		\midrule
		$\operatorname{g}$-computation& 60  & 5.388 & -0.001 & 0.148 & 0.138 & 0.148 & 0.910 \\
		AIPW       & 60  & 5.388 & -0.002 & 0.461 & 0.416 & 0.460 & 0.902 \\
		\addlinespace
		$\operatorname{g}$-computation& 120 & 5.387 & -0.001 & 0.102 & 0.102 & 0.102 & 0.934 \\
		AIPW       & 120 & 5.387 & -0.015 & 0.325 & 0.314 & 0.325 & 0.944 \\
		\addlinespace
		$\operatorname{g}$-computation& 240 & 5.387 &  0.001 & 0.074 & 0.073 & 0.074 & 0.936 \\
		AIPW       & 240 & 5.387 &  0.003 & 0.230 & 0.230 & 0.230 & 0.950 \\
		\bottomrule
	\end{tabular}
\end{table}

Both oracle estimators have bias close to zero across the three
network sizes. 
The localized $\operatorname{g}$-computation estimator has smaller
empirical standard deviations, while the oracle AIPW estimator, whose
contribution also includes the weighted residual augmentation, is more
variable in this design.
For AIPW, the graph-based standard errors become closer to the
corresponding empirical standard deviations as $N$ increases.
AIPW coverage increases from $0.902$ at $N=60$ to $0.950$ at
$N=240$, and its average estimated standard error agrees with the
empirical standard deviation to the reported precision at $N=240$.
The oracle analysis provides a reference for interpreting estimator
bias and standard-error behavior under the fitted
nuisance-specification scenarios.

The analysis with fitted nuisance models evaluates the target mean
under the four scenarios in
Table~\ref{tab:simulation-nuisance-scenarios}.
Table~\ref{tab:feasible-gcomp-aipw-mean} reports the corresponding
performance summaries.
The same observed dataset is used across E1--E4 within each Monte
Carlo replicate, so differences across scenarios reflect the working
nuisance models rather than different simulated datasets.

\begin{table}[!htbp]
	\centering
	\caption{Performance of the localized estimators for
		$\Psi_T^{(N)}((1,1,1);0.55)$ with fitted nuisance models under the
		ring design}
	\label{tab:feasible-gcomp-aipw-mean}
	\scriptsize
	\setlength{\tabcolsep}{2.5pt}
	\begin{tabular}{@{}ccccccccccccc@{}}
		\toprule
		& & & \multicolumn{5}{c}{$\operatorname{g}$-computation} & \multicolumn{5}{c}{AIPW} \\
		\cmidrule(lr){4-8}\cmidrule(lr){9-13}
		Scenario & $N$ & Truth
		& Bias & SD & SE & RMSE & CP
		& Bias & SD & SE & RMSE & CP \\
		\midrule
		E1 & 60  & 5.388 &  0.001 & 0.363 & 0.319 & 0.363 & 0.897 &  0.004 & 0.519 & 0.435 & 0.518 & 0.894 \\
		E1 & 120 & 5.387 &  0.006 & 0.245 & 0.231 & 0.244 & 0.934 &  0.014 & 0.357 & 0.325 & 0.357 & 0.926 \\
		E1 & 240 & 5.387 &  0.000 & 0.171 & 0.166 & 0.171 & 0.938 &  0.007 & 0.241 & 0.235 & 0.241 & 0.945 \\
		\addlinespace
		E2 & 60  & 5.388 &  0.001 & 0.363 & 0.319 & 0.363 & 0.897 &  0.005 & 0.527 & 0.450 & 0.527 & 0.893 \\
		E2 & 120 & 5.387 &  0.006 & 0.245 & 0.231 & 0.244 & 0.934 &  0.012 & 0.360 & 0.334 & 0.360 & 0.931 \\
		E2 & 240 & 5.387 &  0.000 & 0.171 & 0.166 & 0.171 & 0.938 &  0.007 & 0.244 & 0.244 & 0.244 & 0.948 \\
		\addlinespace
		E3 & 60  & 5.388 & -1.344 & 0.477 & 0.441 & 1.426 & 0.168 & -0.048 & 0.663 & 0.703 & 0.664 & 0.956 \\
		E3 & 120 & 5.387 & -1.325 & 0.333 & 0.322 & 1.366 & 0.022 & -0.019 & 0.440 & 0.503 & 0.440 & 0.968 \\
		E3 & 240 & 5.387 & -1.334 & 0.241 & 0.232 & 1.356 & 0.000 &  0.004 & 0.294 & 0.359 & 0.294 & 0.978 \\
		\addlinespace
		E4 & 60  & 5.388 & -1.344 & 0.477 & 0.441 & 1.426 & 0.168 &  0.004 & 0.711 & 0.732 & 0.711 & 0.955 \\
		E4 & 120 & 5.387 & -1.325 & 0.333 & 0.322 & 1.366 & 0.022 &  0.039 & 0.455 & 0.523 & 0.456 & 0.970 \\
		E4 & 240 & 5.387 & -1.334 & 0.241 & 0.232 & 1.356 & 0.000 &  0.063 & 0.311 & 0.377 & 0.317 & 0.977 \\
		\bottomrule
	\end{tabular}
\end{table}

E1 and E2 correspond to settings in which the complete
outcome-recursion branch is correctly specified.
In these settings,
localized $\operatorname{g}$-computation has bias close to zero and
smaller empirical standard deviation than AIPW across the three
network sizes. 
Under E3, the complete treatment-side working-model sequence is
correctly specified and induces the design-matched local exposure
mechanism before the truncation and renormalization safeguards in
Section~\ref{subsec:local-weighting-augmentation} are applied.
Localized $\operatorname{g}$-computation then
retains the bias induced by outcome-model misspecification, with bias
near $-1.33$. 
Localized AIPW has small bias in the same setting, with its absolute
bias decreasing from $0.048$ at $N=60$ to $0.004$ at $N=240$.
The E3 intervals for AIPW are conservative in this
finite-sample setting. E4 is the setting in which both nuisance sequences are misspecified.
Although AIPW exhibits relatively small bias under this particular
DGP, neither branch of the double-robustness condition holds in E4,
so the observed small bias is a DGP-specific numerical pattern rather than evidence of robustness.

\subsubsection{Direct and spillover effects}
\label{subsec:simulation-effect-contrasts}

The fitted nuisance-model analysis is extended from the mean target to
the direct and spillover effects defined in the simulation design,
with the corresponding E1--E4 results reported in
Tables~\ref{tab:feasible-gcomp-aipw-direct} and
\ref{tab:feasible-gcomp-aipw-spillover}.
In E1 and E2, where the complete outcome-recursion branch is correctly specified, localized $\operatorname{g}$-computation has bias close to
zero and smaller empirical standard deviation than AIPW for both
effects. AIPW also has small bias in these settings. Although its marginal
Wald intervals show noticeable finite-sample undercoverage at $N=60$,
coverage is close to the nominal level for both effects in E1--E3 by
$N=240$.

In E3 and E4, where the complete outcome-recursion branch is misspecified,
the localized $\operatorname{g}$-computation effect estimates are
identically zero because the misspecified outcome model excludes
current own treatment and treated-neighbor exposure. 
This degeneracy accounts for the zero empirical standard deviations
and estimated standard errors. Since the estimates are zero and the
true effects are positive, the biases equal the negative true effects.
The pattern is a
consequence of the deliberately strong outcome-model misspecification
rather than a general property of localized
$\operatorname{g}$-computation. Under E3, localized AIPW retains the treatment-side correction, with the absolute
direct-effect bias decreasing from $0.113$ to $0.008$ and the absolute
spillover-effect bias decreasing from $0.126$ to $0.026$ as $N$
increases. E4 is the setting in which both nuisance sequences are misspecified,
and the numerically small AIPW biases in some rows are interpreted as
finite-sample patterns rather than evidence of robustness.

\begin{table}[!htbp]
	\centering
	\caption{Direct-effect performance with fitted nuisance models under the ring design}
	\label{tab:feasible-gcomp-aipw-direct}
	\scriptsize
	\setlength{\tabcolsep}{2.5pt}
	\begin{tabular}{@{}ccccccccccccc@{}}
		\toprule
		& & & \multicolumn{5}{c}{$\operatorname{g}$-computation} & \multicolumn{5}{c}{AIPW} \\
		\cmidrule(lr){4-8}\cmidrule(lr){9-13}
		Scenario & $N$ & Truth
		& Bias & SD & SE & RMSE & CP
		& Bias & SD & SE & RMSE & CP \\
		\midrule
		E1 & 60  & 3.309 &  0.014 & 0.493 & 0.431 & 0.493 & 0.898 &  0.050 & 0.882 & 0.671 & 0.883 & 0.873 \\
		E1 & 120 & 3.310 &  0.012 & 0.337 & 0.316 & 0.337 & 0.924 &  0.028 & 0.562 & 0.507 & 0.562 & 0.929 \\
		E1 & 240 & 3.309 & -0.002 & 0.229 & 0.228 & 0.229 & 0.942 &  0.013 & 0.375 & 0.358 & 0.375 & 0.942 \\
		\addlinespace
		E2 & 60  & 3.309 &  0.014 & 0.493 & 0.431 & 0.493 & 0.898 &  0.042 & 0.879 & 0.696 & 0.880 & 0.875 \\
		E2 & 120 & 3.310 &  0.012 & 0.337 & 0.316 & 0.337 & 0.924 &  0.030 & 0.564 & 0.532 & 0.564 & 0.935 \\
		E2 & 240 & 3.309 & -0.002 & 0.229 & 0.228 & 0.229 & 0.942 &  0.011 & 0.391 & 0.381 & 0.391 & 0.942 \\
		\addlinespace
		E3 & 60  & 3.309 & -3.309 & 0.000 & 0.000 & 3.309 & 0.000 & -0.113 & 1.326 & 1.047 & 1.330 & 0.891 \\
		E3 & 120 & 3.310 & -3.310 & 0.000 & 0.000 & 3.310 & 0.000 & -0.033 & 0.752 & 0.751 & 0.753 & 0.939 \\
		E3 & 240 & 3.309 & -3.309 & 0.000 & 0.000 & 3.309 & 0.000 & -0.008 & 0.506 & 0.519 & 0.506 & 0.950 \\
		\addlinespace
		E4 & 60  & 3.309 & -3.309 & 0.000 & 0.000 & 3.309 & 0.000 &  0.029 & 1.333 & 1.087 & 1.333 & 0.882 \\
		E4 & 120 & 3.310 & -3.310 & 0.000 & 0.000 & 3.310 & 0.000 &  0.154 & 0.873 & 0.810 & 0.886 & 0.942 \\
		E4 & 240 & 3.309 & -3.309 & 0.000 & 0.000 & 3.309 & 0.000 &  0.184 & 0.580 & 0.563 & 0.609 & 0.948 \\
		\bottomrule
	\end{tabular}
\end{table}

\begin{table}[!htbp]
	\centering
	\caption{Spillover-effect performance with fitted nuisance models under the ring design}
	\label{tab:feasible-gcomp-aipw-spillover}
	\scriptsize
	\setlength{\tabcolsep}{2.5pt}
	\begin{tabular}{@{}ccccccccccccc@{}}
		\toprule
		& & & \multicolumn{5}{c}{$\operatorname{g}$-computation} & \multicolumn{5}{c}{AIPW} \\
		\cmidrule(lr){4-8}\cmidrule(lr){9-13}
		Scenario & $N$ & Truth
		& Bias & SD & SE & RMSE & CP
		& Bias & SD & SE & RMSE & CP \\
		\midrule
		E1 & 60  & 1.354 & -0.001 & 0.226 & 0.207 & 0.226 & 0.913 & -0.030 & 0.694 & 0.460 & 0.694 & 0.889 \\
		E1 & 120 & 1.350 & -0.001 & 0.154 & 0.149 & 0.154 & 0.929 & -0.001 & 0.482 & 0.365 & 0.481 & 0.933 \\
		E1 & 240 & 1.352 & -0.001 & 0.109 & 0.107 & 0.109 & 0.945 & -0.004 & 0.334 & 0.277 & 0.334 & 0.943 \\
		\addlinespace
		E2 & 60  & 1.354 & -0.001 & 0.226 & 0.207 & 0.226 & 0.913 & -0.020 & 0.840 & 0.525 & 0.840 & 0.889 \\
		E2 & 120 & 1.350 & -0.001 & 0.154 & 0.149 & 0.154 & 0.929 &  0.002 & 0.519 & 0.393 & 0.519 & 0.937 \\
		E2 & 240 & 1.352 & -0.001 & 0.109 & 0.107 & 0.109 & 0.945 & -0.007 & 0.415 & 0.315 & 0.415 & 0.942 \\
		\addlinespace
		E3 & 60  & 1.354 & -1.354 & 0.000 & 0.000 & 1.354 & 0.000 & -0.126 & 0.910 & 0.689 & 0.918 & 0.868 \\
		E3 & 120 & 1.350 & -1.350 & 0.000 & 0.000 & 1.350 & 0.000 & -0.047 & 0.602 & 0.520 & 0.603 & 0.918 \\
		E3 & 240 & 1.352 & -1.352 & 0.000 & 0.000 & 1.352 & 0.000 & -0.026 & 0.410 & 0.378 & 0.410 & 0.934 \\
		\addlinespace
		E4 & 60  & 1.354 & -1.354 & 0.000 & 0.000 & 1.354 & 0.000 & -0.020 & 1.151 & 0.785 & 1.151 & 0.870 \\
		E4 & 120 & 1.350 & -1.350 & 0.000 & 0.000 & 1.350 & 0.000 &  0.033 & 0.693 & 0.567 & 0.694 & 0.930 \\
		E4 & 240 & 1.352 & -1.352 & 0.000 & 0.000 & 1.352 & 0.000 &  0.066 & 0.499 & 0.430 & 0.503 & 0.948 \\
		\bottomrule
	\end{tabular}
\end{table}

\subsection{Sensitivity analyses}
\label{subsec:simulation-sensitivity}

The sensitivity analyses examine AIPW with fitted nuisance models for
the mean target $\Psi_T^{(N)}((1,1,1);0.55)$ by separating structural
localization choices from finite-sample instability in the AIPW
weights. 
The structural analyses change the exposure representation
or the locality specification while keeping the observed-data mechanism
and target intervention fixed.
Under this design, persistent bias is interpreted as evidence that
the reduced representation does not recover the original mean target,
provided that the nuisance functions are adequately estimated for
that representation.
The limited-positivity analysis makes some observed local exposure
states increasingly rare and varies the lower bound applied to the
fitted observed-state probabilities entering the AIPW denominators,
thereby assessing the finite-sample consequences of denominator
stabilization.

\subsubsection{Exposure mappings and locality specifications}
\label{subsec:exposure-locality-sensitivity}

The exposure-summary analysis compares the design-matched state
$(A,U)$ with an $A$-only state and a state that replaces the neighbor
count by $\mathbbm{1}\{U>0\}$. 
The locality analysis is conducted under a data-generating mechanism
that depends on the first-order neighborhood and compares the
specifications $(k,r_H)=(0,0),(1,1),(1,2)$, where $k$ is the exposure
radius and $r_H$ is the working-history radius.
The first specification uses the $A$-only exposure state and focal-unit
working history, the second uses the design-matched state $(A,U)$ and
closed-one-neighborhood working history, and the third retains $(A,U)$
while expanding the working history to nodes at graph distance two.
These comparisons reuse the same observed dataset within each Monte
Carlo replicate and use working variance-estimation neighborhoods
constructed from overlaps of the corresponding observational supports.
Table~\ref{tab:moduleD1_aipw} reports mean-target performance across
the three exposure-summary specifications.
\begin{table}[htbp]
	\centering
	\caption{Mean-target performance of localized AIPW across exposure-summary choices under the ring design}
	\label{tab:moduleD1_aipw}
	\small
	\setlength{\tabcolsep}{4.5pt}
	\begin{tabular}{lccccccc}
		\toprule
		Exposure summary & $N$ & Truth & Bias & SD & SE & RMSE & CP \\
		\midrule
		Design-matched summary $(A,U)$
		&  60 & 5.388 & 0.004 & 0.519 & 0.435 & 0.518 & 0.894 \\
		Design-matched summary $(A,U)$
		& 120 & 5.387 & 0.014 & 0.357 & 0.325 & 0.357 & 0.926 \\
		Design-matched summary $(A,U)$
		& 240 & 5.387 & 0.007 & 0.241 & 0.235 & 0.241 & 0.945 \\
		\addlinespace
		Reduced summary, $A$ only
		&  60 & 5.388 & 0.139 & 0.610 & 0.515 & 0.625 & 0.878 \\
		Reduced summary, $A$ only
		& 120 & 5.387 & 0.186 & 0.423 & 0.371 & 0.462 & 0.855 \\
		Reduced summary, $A$ only
		& 240 & 5.387 & 0.196 & 0.297 & 0.267 & 0.356 & 0.836 \\
		\addlinespace
		Reduced summary, $(A,\mathbbm{1}\{U>0\})$
		&  60 & 5.388 & 0.045 & 0.544 & 0.468 & 0.546 & 0.900 \\
		Reduced summary, $(A,\mathbbm{1}\{U>0\})$
		& 120 & 5.387 & 0.078 & 0.372 & 0.349 & 0.380 & 0.916 \\
		Reduced summary, $(A,\mathbbm{1}\{U>0\})$
		& 240 & 5.387 & 0.081 & 0.262 & 0.254 & 0.274 & 0.927 \\
		\bottomrule
	\end{tabular}
\end{table}

The design-matched exposure state $(A,U)$ has bias close to zero
across the three network sizes. Removing neighbor exposure produces
persistent positive bias for the original mean target, reaching
$0.196$ at $N=240$, while replacing the neighbor count by
$\mathbbm{1}\{U>0\}$ reduces but does not remove the discrepancy.
Given that the original mean target is held fixed, the persistent bias
under the reduced summaries is consistent with the coarser exposure
representations omitting information required for the localized
representation to recover that target.
Table~\ref{tab:moduleD2_aipw} reports the corresponding comparison
across the three locality specifications.

\begin{table}[htbp]
	\centering
	\caption{Mean-target performance of localized AIPW across locality
		specifications under the ring design}
	\label{tab:moduleD2_aipw}
	\small
	\setlength{\tabcolsep}{2.5pt}
	\begin{tabular}{lccccccc}
		\toprule
		Locality specification & $N$ & Truth & Bias & SD & SE & RMSE & CP \\
		\midrule
		Focal-only specification $(k=0,r_H=0)$
		&  60 & 5.388 & 0.139 & 0.609 & 0.515 & 0.625 & 0.878 \\
		Focal-only specification $(k=0,r_H=0)$
		& 120 & 5.387 & 0.186 & 0.423 & 0.371 & 0.462 & 0.855 \\
		Focal-only specification $(k=0,r_H=0)$
		& 240 & 5.387 & 0.196 & 0.297 & 0.267 & 0.356 & 0.836 \\
		\addlinespace
		Design-matched specification $(k=1,r_H=1)$
		&  60 & 5.388 & 0.004 & 0.519 & 0.435 & 0.518 & 0.894 \\
		Design-matched specification $(k=1,r_H=1)$
		& 120 & 5.387 & 0.014 & 0.357 & 0.325 & 0.357 & 0.926 \\
		Design-matched specification $(k=1,r_H=1)$
		& 240 & 5.387 & 0.007 & 0.241 & 0.235 & 0.241 & 0.945 \\
		\addlinespace
		Expanded working history $(k=1,r_H=2)$
		&  60 & 5.388 & 0.003 & 0.538 & 0.412 & 0.537 & 0.843 \\
		Expanded working history $(k=1,r_H=2)$
		& 120 & 5.387 & 0.014 & 0.371 & 0.318 & 0.371 & 0.900 \\
		Expanded working history $(k=1,r_H=2)$
		& 240 & 5.387 & 0.007 & 0.241 & 0.234 & 0.241 & 0.940 \\
		\bottomrule
	\end{tabular}
\end{table}

The focal-only specification with $(k,r_H)=(0,0)$ omits first-order neighbor
information and reproduces the persistent positive bias observed
under the $A$-only exposure summary.
The design-matched specification with $(k,r_H)=(1,1)$ has bias close to zero
across the three network sizes, and the expanded working-history specification with
$(k,r_H)=(1,2)$ shows a similar bias pattern because it retains the
design-matched exposure state and working history.
This specification adds history variables from nodes at graph distance
two and shows slightly larger empirical variability and lower
coverage at $N=60$ and $N=120$, although its performance is close to
that of the design-matched specification by $N=240$.

\subsubsection{Truncation of local exposure probabilities under limited positivity}
\label{subsec:moduleE}

This sensitivity analysis examines the finite-sample consequences of
truncating fitted local exposure probabilities when some
target-relevant local exposure states have low probability under the
observed treatment mechanism.
The limited-positivity setting changes only the observed treatment
assignment mechanism, with all other components of the simulation
design held fixed.
Under the truncation-and-renormalization rule in
Section~\ref{subsec:local-weighting-augmentation}, the None, Mild, and
Strong settings use $\varepsilon=10^{-12}$, $10^{-2}$, and
$2\times10^{-2}$, respectively.

Table~\ref{tab:moduleE_main} focuses on E2 and E3, which isolate the
two cases in which exactly one longitudinal nuisance branch is
correctly specified.
E2 relies on the outcome-recursion branch, whereas E3 relies on the
local exposure mechanism before truncation.
Accordingly, fixed truncation modifies an already misspecified
exposure-mechanism branch in E2 but an otherwise correctly specified
exposure-mechanism branch in E3.
The supplementary material reports the baseline and limited-positivity
assignment coefficients.
\begin{table}[htbp]
	\centering
	\caption{Localized AIPW performance for the target mean across
		exposure-probability truncation levels under limited positivity
		in E2 and E3}
	\label{tab:moduleE_main}
	\small
	\setlength{\tabcolsep}{4.5pt}
	\begin{tabular}{ccccccccc}
		\toprule
		Scenario & $N$ & Truncation & Truth & Bias & SD & SE & RMSE & CP \\
		\midrule
		\multirow{9}{*}{E2}
		& 60  & None   & 5.388 &  0.080 & 4.149 & 1.084 & 4.148 & 0.817 \\
		& 60  & Mild   & 5.388 & -0.032 & 1.669 & 0.860 & 1.669 & 0.812 \\
		& 60  & Strong & 5.388 & -0.017 & 1.381 & 0.757 & 1.381 & 0.809 \\
		& 120 & None   & 5.387 &  0.039 & 2.523 & 1.111 & 2.522 & 0.915 \\
		& 120 & Mild   & 5.387 & -0.009 & 1.625 & 0.855 & 1.624 & 0.907 \\
		& 120 & Strong & 5.387 &  0.005 & 1.173 & 0.710 & 1.173 & 0.898 \\
		& 240 & None   & 5.387 &  0.157 & 5.352 & 1.202 & 5.352 & 0.941 \\
		& 240 & Mild   & 5.387 &  0.069 & 1.654 & 0.754 & 1.654 & 0.933 \\
		& 240 & Strong & 5.387 &  0.033 & 0.955 & 0.601 & 0.955 & 0.924 \\
		\addlinespace[0.2ex]
		\cmidrule(lr){1-9}
		\addlinespace[0.2ex]
		\multirow{9}{*}{E3}
		& 60  & None   & 5.388 & -0.330 & 2.645 & 1.594 & 2.664 & 0.744 \\
		& 60  & Mild   & 5.388 & -0.449 & 1.812 & 1.401 & 1.866 & 0.739 \\
		& 60  & Strong & 5.388 & -0.576 & 1.497 & 1.255 & 1.603 & 0.729 \\
		& 120 & None   & 5.387 & -0.174 & 4.335 & 1.599 & 4.336 & 0.834 \\
		& 120 & Mild   & 5.387 & -0.226 & 1.592 & 1.286 & 1.607 & 0.828 \\
		& 120 & Strong & 5.387 & -0.417 & 1.243 & 1.095 & 1.311 & 0.807 \\
		& 240 & None   & 5.387 & -0.028 & 2.105 & 1.250 & 2.104 & 0.851 \\
		& 240 & Mild   & 5.387 & -0.224 & 1.256 & 1.009 & 1.275 & 0.848 \\
		& 240 & Strong & 5.387 & -0.403 & 0.973 & 0.848 & 1.053 & 0.811 \\
		\bottomrule
	\end{tabular}
\end{table}

Under E2, truncation substantially reduces empirical standard
deviations and RMSE, while bias remains small relative to the
corresponding empirical standard deviations.
Estimated standard errors remain below the empirical standard
deviations, and stronger truncation does not improve coverage.
Under E3, the absolute bias of the untruncated estimator decreases as
$N$ increases, whereas fixed truncation produces a clear
bias--variance trade-off.
At $N=240$, for example, Strong truncation reduces the empirical
standard deviation from $2.105$ to $0.973$ while increasing the
absolute bias from $0.028$ to $0.403$.
The increased bias is consistent with fixed truncation altering the
fitted probabilities in the otherwise correctly specified
exposure-mechanism branch in E3.
The E1 and E4 results are reported in the supplementary material, with the E4
patterns interpreted descriptively because neither nuisance branch is
correctly specified.

Additional simulations under a torus design and a sparse stochastic
block model design are reported in Appendix~C of the supplementary material to assess whether the qualitative findings from the ring
design persist under alternative regular and heterogeneous network
structures.

\section{Application to adolescent friendship and smoking data}
\label{sec:s50-application}

This section applies the proposed framework to the \texttt{s50}
excerpt from the Teenage Friends and Lifestyle Study.
The study followed pupils at a secondary school in the West of
Scotland from 1995 to 1997, beginning when they were aged 13
\citep{PearsonWest2003}.
The data contain three waves of friendship nominations, smoking
behavior, and drinking behavior for 50 girls, with no missing values.
The \texttt{s50} excerpt is not a fully delineated friendship network,
and the application is therefore intended as a methodological
illustration rather than as a basis for substantive conclusions about
smoking diffusion or peer influence.

\subsection{Application setting and intervention targets}
\label{subsec:s50-design}

The primary baseline graph is the undirected wave-1 mutual friendship
network, where students $i$ and $j$ are adjacent if each nominated the
other at wave 1. The network-definition sensitivity analysis uses the
wave-1 union network, where an undirected edge is present if either
student nominated the other. Under a given network definition, let
$\mathcal N_i$ be the baseline friend set and $d_i=|\mathcal N_i|$.
The target subset is the network-specific non-isolated set
$\mathcal I_N=\{i\in\mathcal V_N:d_i>0\}$. 
This restriction focuses the targets on students with at least one
baseline friend, for whom the peer-exposure component can vary under
the intervention.
The mutual-network target
subset contains $|\mathcal I_N|=45$ students and $39$ undirected
edges, with median degree $2$ and degree range $1$--$3$. The
union-network target subset contains $47$ students and $74$
undirected edges, with median degree $3$ and degree range $1$--$8$.
The target means are averaged over the corresponding non-isolated
subset, and the direct and spillover effects are defined as contrasts
of these subset-specific means.
Changing from the mutual to the union network therefore changes the
graph, degree distribution, induced peer-exposure distribution, and
target subset, so the two analyses correspond to different
network-specific target parameters.

Wave 1 is treated as baseline, wave 2 as the single active treatment
wave, and wave 3 as the terminal outcome wave. The treatment is
$A_i=\mathbbm{1}\{\text{wave-2 smoking score}_i\geq2\}$, and the
outcome is
$Y_i=\mathbbm{1}\{\text{wave-3 smoking score}_i\geq2\}$. A smoking
score of $1$ denotes no smoking, while scores of $2$ or $3$ denote
occasional or regular smoking. 
The baseline own-smoking indicator is
$L_{i,\mathrm{sm}}
=
\mathbbm{1}\{\text{wave-1 smoking score}_i\geq2\}$.
The baseline friend-smoking exposure and the wave-2 peer exposure are
$$
L_{i,\mathrm{fr}}
=
\mathbbm{1}
\left\{
\sum_{j\in\mathcal N_i}L_{j,\mathrm{sm}}\geq1
\right\},
\qquad
U_i
=
\mathbbm{1}
\left\{
\sum_{j\in\mathcal N_i}A_j\geq1
\right\},
$$
with local exposure state $S_i=(A_i,U_i)$.
Let $L_{i,\mathrm{dr}}$ denote the wave-1 drinking score.
The standardized covariates $\widetilde d_i$ and
$\widetilde L_{i,\mathrm{dr}}$ are obtained by centering and scaling
degree and the wave-1 drinking score, respectively, within the
network-specific target subset.
The pretreatment working history used by both nuisance models is
$H_i=
(L_{i,\mathrm{sm}},
L_{i,\mathrm{fr}},
\widetilde d_i,
\widetilde L_{i,\mathrm{dr}})$.
Thus the working history contains only wave-1 information, whereas $S_i$
summarizes own and peer smoking at wave 2.

Under a target specification $(a;\alpha)$, the focal student's wave-2
smoking indicator is fixed at $a\in\{0,1\}$, and each nonfocal
student's wave-2 smoking indicator is independently assigned the value
$1$ with probability $\alpha$.
Conditional on the fixed baseline graph, the induced target
peer-exposure law is
$$
q_i^\alpha(0)
=
(1-\alpha)^{d_i},
\qquad
q_i^\alpha(1)
=
1-(1-\alpha)^{d_i}.
$$
Equivalently, the target law of the complete local exposure state is
$q_{0,i}^{(a),\alpha}((\widetilde a,u)\mid H_i)
=
\mathbbm{1}\{\widetilde a=a\}q_i^\alpha(u)$ for
$\widetilde a,u\in\{0,1\}$. 
Write $\Psi_{\mathcal I}^{(N)}(a;\alpha)$ as shorthand for the subset
target mean $\Psi_{0,\mathcal I}^{(N)}((a);\alpha)$.
In the primary
mutual-network subset, the observed wave-2 smoking prevalence is
$15/45=0.333$. 
The primary intervention levels are $\alpha_L=0.25$ and
$\alpha_H=0.40$, which bracket this observed prevalence.
The three target means are
$\Psi_{\mathcal I}^{(N)}(1;\alpha_H)$,
$\Psi_{\mathcal I}^{(N)}(0;\alpha_H)$, and
$\Psi_{\mathcal I}^{(N)}(1;\alpha_L)$. The direct effect is
$\Psi_{\mathcal I}^{(N)}(1;\alpha_H)
-
\Psi_{\mathcal I}^{(N)}(0;\alpha_H)$, and the spillover effect is
$\Psi_{\mathcal I}^{(N)}(1;\alpha_H)
-
\Psi_{\mathcal I}^{(N)}(1;\alpha_L)$. 
The intervention-level sensitivity analysis uses $\alpha_H=0.35$ in
place of $0.40$.
The target means and their contrasts are finite-network subset targets
conditional on the fixed baseline graph, rather than parameters
averaged over a distribution of networks.

\subsection{Estimation and diagnostics}
\label{subsec:s50-estimation}

The observed local exposure state $S_i$ takes values in
$\mathcal S=\{(0,0),(0,1),(1,0),(1,1)\}$.
Under each network
definition, the nuisance models are estimated on the corresponding
non-isolated target subset, without sample splitting or cross-fitting.
The common design vector is
$\bm x_i=
(1,
L_{i,\mathrm{sm}},
L_{i,\mathrm{fr}},
\widetilde d_i,
\widetilde L_{i,\mathrm{dr}})^\top$.

The treatment-side working model treats $S_i$ as a four-category
response.
Using $s^\circ=(0,0)$ as the reference state, the model is
$$
\log
\frac{\pi(s\mid H_i;\gamma)}
{\pi(s^\circ\mid H_i;\gamma)}
=
\gamma_s^\top\bm x_i,
\qquad
s\in\mathcal S\setminus\{s^\circ\}.
$$
The outcome-side working model is a logistic regression for the
observed outcome that includes the current local exposure state:
$$
\operatorname{logit}
m(H_i,(a,u);\beta)
=
\beta_0
+\beta_{\mathrm{sm}}L_{i,\mathrm{sm}}
+\beta_{\mathrm{fr}}L_{i,\mathrm{fr}}
+\beta_d\widetilde d_i
+\beta_{\mathrm{dr}}\widetilde L_{i,\mathrm{dr}}
+\beta_A a
+\beta_U u
+\beta_{AU}au.
$$
Both working models use a ridge penalty of $0.25$ on the slope
coefficients, with all intercept terms left unpenalized.
The standardization of degree and wave-1 drinking places these
covariates on comparable scales before penalization.

Let $\widehat\pi^{\mathrm{raw}}(s\mid H_i)$ denote the fitted
multinomial probabilities before truncation and renormalization.
The probabilities used in the AIPW denominators under a fixed
truncation threshold $\varepsilon>0$ are
$$
\widehat\pi^{\,\varepsilon}(s\mid H_i)
=
\frac{
	\max\{\widehat\pi^{\mathrm{raw}}(s\mid H_i),\varepsilon\}
}{
	\sum_{s'\in\mathcal S}
	\max\{\widehat\pi^{\mathrm{raw}}(s'\mid H_i),\varepsilon\}
}.
$$
The primary analysis uses $\varepsilon=0.02$, and sensitivity analyses
vary the truncation threshold over $\{0.01,0.02,0.05\}$.
This adjustment stabilizes the fitted AIPW denominators but does not
establish positivity or alter the identification conditions.

The single active treatment decision is indexed by $t=0$, giving the
$T=0$ specialization of the general longitudinal construction.
The time index is therefore suppressed in the expressions below.
For a target specification
$(a;\alpha)$, the outcome-side localized $\operatorname{g}$-computation
component is
$$
\widehat Q_i(a;\alpha)
=
\sum_{u=0}^{1}
q_i^\alpha(u)
\widehat m(H_i,(a,u)).
$$
The target-to-observed local likelihood ratio evaluated at the
observed state is
$$
\widehat W_i(a;\alpha)
=
\frac{
	\mathbbm{1}\{A_i=a\}q_i^\alpha(U_i)
}{
	\widehat\pi^{\,\varepsilon}(S_i\mid H_i)
}.
$$
The fitted AIPW contribution is
$$
\widehat\varphi_i(a;\alpha)
=
\widehat Q_i(a;\alpha)
+
\widehat W_i(a;\alpha)
\{
Y_i-\widehat m(H_i,S_i)
\},
$$
and the target-subset estimator is
$$
\widehat\Psi_{\mathcal I}^{(N)}(a;\alpha)
=
\frac{1}{|\mathcal I_N|}
\sum_{i\in\mathcal I_N}
\widehat\varphi_i(a;\alpha).
$$
Equivalently,
$$
\widehat\Psi_{\mathcal I}^{(N)}(a;\alpha)
\equiv
\widehat\Psi_{0,\mathcal I,\mathrm{AIPW}}^{(N)}
((a);\alpha).
$$
Localized $\operatorname{g}$-computation supplies the outcome-regression component,
whereas the primary inferential analysis uses localized AIPW.
The unit-level contributions for the direct and spillover effects are
$\widehat\varphi_i(1;\alpha_H)-\widehat\varphi_i(0;\alpha_H)$ and
$\widehat\varphi_i(1;\alpha_H)-\widehat\varphi_i(1;\alpha_L)$,
respectively.

Table~\ref{tab:s50-positivity-diagnostics} summarizes empirical
support for the four local exposure states and the fitted
observed-state probabilities entering the primary AIPW denominators.
All four local exposure states are observed in the primary analysis,
and the fitted observed-state probabilities do not indicate severe
denominator instability after truncation and renormalization.

The $95\%$ confidence intervals use a normal approximation with
standard errors from the graph-based sandwich construction in
Section~\ref{sec:large-sample-inference}. Graph distances are computed
on the network-specific graph induced by the non-isolated target
subset.
The observed local exposure state and working history depend on the
focal student and first-order friends, so the primary analysis uses
graph distance two as the working covariance neighborhood.
Standard errors are computed using sample-centered versions of the
fitted unit-level AIPW contributions for the corresponding target mean
or effect.
The reported confidence intervals serve as working finite-sample
uncertainty summaries for these small target subsets.

\begin{table}[!htbp]
	\centering
	\caption{Local exposure support and denominator diagnostics in the primary analysis}
	\label{tab:s50-positivity-diagnostics}
	\small
	\begin{tabular}{lcccc}
		\toprule
		\multicolumn{5}{l}{\textit{Panel A. Empirical support of local exposure states}}\\
		\midrule
		& $S_i=(0,0)$ & $S_i=(0,1)$ & $S_i=(1,0)$ & $S_i=(1,1)$ \\
		\midrule
		Count & 21 & 9 & 8 & 7 \\
		Proportion & 0.467 & 0.200 & 0.178 & 0.156 \\
		\addlinespace
		\midrule
		\multicolumn{5}{l}{\textit{Panel B. Fitted observed-state probabilities entering AIPW denominators}}\\
		\midrule
		Statistic & \multicolumn{4}{c}{Value} \\
		\midrule
		$\min_i\widehat\pi^{\,\varepsilon}(S_i\mid H_i)$
		& \multicolumn{4}{c}{0.0358} \\
		$5$th percentile of $\widehat\pi^{\,\varepsilon}(S_i\mid H_i)$
		& \multicolumn{4}{c}{0.1633} \\
		Median of $\widehat\pi^{\,\varepsilon}(S_i\mid H_i)$
		& \multicolumn{4}{c}{0.5743} \\
		Proportion with
		$\widehat\pi^{\,\varepsilon}(S_i\mid H_i)<0.05$
		& \multicolumn{4}{c}{0.022} \\
		\bottomrule
	\end{tabular}
	\vspace{0.5ex}
	\begin{minipage}{1\linewidth}
		\footnotesize
		\textit{Note.} Diagnostics use the wave-1 mutual friendship
		network, the non-isolated target subset $\mathcal I_N$, the local exposure state $S_i=(A_i,U_i)$, the working history
		$H_i$, and the primary truncation threshold $\varepsilon=0.02$ for
		the fitted exposure probabilities. Panel B summarizes the fitted observed-state probabilities after
		truncation and renormalization. The diagnostics
		describe finite-sample support and denominator stability but do
		not verify conditional positivity.
	\end{minipage}
\end{table}

\subsection{Results and sensitivity analyses}
\label{subsec:s50-results}

Table~\ref{tab:s50-case-main-results} reports localized AIPW
estimates and $95\%$ confidence intervals for the primary mutual
friendship network and its non-isolated target subset.
In the primary mutual-network analysis, the estimated direct effect is
$0.572$, with a $95\%$ confidence interval of $[0.248, 0.896]$, which
excludes zero.
The estimated spillover effect is $-0.052$, with a $95\%$ confidence
interval of $[-0.172, 0.067]$, which includes zero.

\begin{table}[!htbp]
	\centering
	\caption{Localized AIPW estimates and $95\%$ confidence intervals for the primary mutual-network analysis}
	\label{tab:s50-case-main-results}
	\small
	\begin{tabular}{lccc}
		\toprule
		Estimand & Estimate & SE & 95\% CI \\
		\midrule
		$\Psi_{\mathcal I}^{(N)}(1;\alpha_H)$ & 0.771 & 0.125 & [0.526, 1.015] \\
		$\Psi_{\mathcal I}^{(N)}(0;\alpha_H)$ & 0.199 & 0.093 & [0.016, 0.381] \\
		$\Psi_{\mathcal I}^{(N)}(1;\alpha_L)$ & 0.823 & 0.183 & [0.465, 1.181] \\
		\addlinespace
		Direct effect & 0.572 & 0.165 & [0.248, 0.896] \\
		Spillover effect & $-0.052$ & $0.061$ & $[-0.172,\,0.067]$ \\
		\bottomrule
	\end{tabular}
	\vspace{0.5ex}
	\begin{minipage}{1\linewidth}	
		\footnotesize
		\textit{Note.} Confidence intervals are not truncated to the natural
		parameter spaces. Intervals for target means and effect contrasts may
		therefore extend beyond $[0,1]$ and $[-1,1]$, respectively.
	\end{minipage}
\end{table}

Table~\ref{tab:s50-case-sensitivity} reports sensitivity analyses
that vary the network definition, the higher nonfocal intervention
probability $\alpha_H$, and the truncation threshold
$\varepsilon$.
The mutual-network rows use a target subset of $45$ students, whereas
the union-network rows use a target subset of $47$ students.
All settings
retain $\alpha_L=0.25$.
Changing the truncation threshold changes the fitted exposure
probabilities used in the AIPW denominators without changing the
causal target.
Within a fixed network and target intervention, the estimates
obtained with $\varepsilon=0.01$ and $\varepsilon=0.02$ are nearly
identical, whereas $\varepsilon=0.05$ produces modest changes.
Replacing $\alpha_H=0.40$ by $\alpha_H=0.35$ changes the target
intervention rather than the estimator or its robustness properties.

\begin{table}[!htbp]
	\centering
	\caption{Sensitivity analyses for the direct and spillover effects}
	\label{tab:s50-case-sensitivity}
	\small
	\begin{tabular}{lcccc}
		\toprule
		Network & $\alpha_H$ & Truncation threshold $\varepsilon$
		& Direct effect & Spillover effect \\
		\midrule
		Mutual & 0.40 & 0.01
		& $0.571\ [0.249,\,0.894]$
		& $-0.052\ [-0.172,\,0.067]$ \\
		Mutual & 0.40 & 0.02
		& $0.572\ [0.248,\,0.896]$
		& $-0.052\ [-0.172,\,0.067]$ \\
		Mutual & 0.40 & 0.05
		& $0.545\ [0.260,\,0.830]$
		& $-0.037\ [-0.131,\,0.056]$ \\
		\addlinespace
		Mutual & 0.35 & 0.01
		& $0.581\ [0.227,\,0.935]$
		& $-0.036\ [-0.119,\,0.046]$ \\
		Mutual & 0.35 & 0.02
		& $0.582\ [0.226,\,0.937]$
		& $-0.036\ [-0.119,\,0.046]$ \\
		Mutual & 0.35 & 0.05
		& $0.550\ [0.242,\,0.858]$
		& $-0.026\ [-0.090,\,0.038]$ \\
		\addlinespace
		Union & 0.40 & 0.01
		& $0.470\ [0.189,\,0.752]$
		& $0.084\ [0.007,\,0.162]$ \\
		Union & 0.40 & 0.02
		& $0.472\ [0.189,\,0.754]$
		& $0.084\ [0.007,\,0.162]$ \\
		Union & 0.40 & 0.05
		& $0.488\ [0.219,\,0.757]$
		& $0.075\ [0.015,\,0.135]$ \\
		\addlinespace
		Union & 0.35 & 0.01
		& $0.444\ [0.152,\,0.736]$
		& $0.060\ [0.005,\,0.114]$ \\
		Union & 0.35 & 0.02
		& $0.445\ [0.153,\,0.738]$
		& $0.060\ [0.005,\,0.114]$ \\
		Union & 0.35 & 0.05
		& $0.464\ [0.189,\,0.739]$
		& $0.053\ [0.011,\,0.096]$ \\
		\bottomrule
	\end{tabular}
	\vspace{0.5ex}
	\begin{minipage}{1\linewidth}
		\footnotesize
		\textit{Note.} Entries in the last two columns report localized AIPW
		estimates followed by $95\%$ confidence intervals in brackets.
		All settings use
		$\alpha_L=0.25$. The mutual- and union-network rows use non-isolated
		target subsets of $45$ and $47$ students, respectively, and therefore
		correspond to different finite-network targets.
	\end{minipage}
\end{table}

Across the reported settings, the estimated direct effects remain
positive, and the corresponding $95\%$ confidence intervals exclude
zero.
The spillover-effect estimates remain close to zero and their
intervals include zero under the mutual network, whereas the estimates
are positive and their intervals exclude zero under the union network.
Changing from the mutual to the union network alters the adjacency
relation, degree distribution, observed peer-exposure values, induced
target peer-exposure distribution, and network-specific target subset.
The mutual- and
union-network analyses therefore correspond to distinct
finite-network targets rather than two estimates of a single
unchanged estimand.
The union-network spillover pattern reflects sensitivity to the network
definition rather than confirmatory evidence of peer influence.

Overall, the application illustrates localized AIPW estimation,
denominator diagnostics, and confidence intervals based on the
graph-based sandwich construction under fixed-network dependence.
The findings are conditional on the chosen network, target
interventions, working models, and identifying assumptions.

\section{Discussion}

This article has developed a framework for focal mixed-intervention
targets under longitudinal network interference that integrates their
definition and identification with estimation and inference when the
network is observed and treated as fixed.
The observed graph determines the neighborhoods used to construct local
exposure histories, whereas the temporal ordering determines how
treatments, covariates, and outcomes are linked across waves.
These features connect target definition and localized identification
to doubly robust estimation, while overlap among the resulting histories
can induce dependence among node-level estimating contributions and
motivates graph-based inference.

The simulation studies showed the expected bias pattern when either
complete nuisance branch was correctly specified and documented the
finite-sample performance of graph-based standard errors and confidence
intervals under network dependence.
The adolescent friendship and smoking application illustrated how
questions about own and peer smoking can be formulated as direct and
spillover contrasts in a single-active-treatment-wave specialization of
the framework.
The empirical analysis is intended as a methodological illustration
rather than as decisive evidence about smoking diffusion or peer
influence.

The proposed analysis applies to longitudinal network studies in which
the observed network is treated as fixed over follow-up, leaving network
formation, time-varying ties, and measurement error in network ties
outside the present scope.
Within this scope, the exposure mapping, nonfocal intervention
mechanism, and target population determine the causal contrasts and
their interpretation, whereas the pre-assignment working histories and
locality specification determine the localized identifying
representation used for estimation.
Identification relies on the stated consistency, exchangeability,
positivity, and localization conditions, while graph-based inference
additionally requires the nuisance-estimation and network-dependence
conditions.
These boundaries suggest extensions to dynamic or error-prone
networks, principled guidance for choosing exposure-history and
locality specifications, and inference procedures that accommodate
more flexible nuisance estimation under network dependence.

\backmatter

\bmhead{Supplementary information}
Additional proofs, sufficient conditions, and supplementary simulation
results are provided in the supplementary material.

\section*{Statements and Declarations}

\noindent\textbf{Funding.}
No funds, grants, or other support was received.

\medskip
\noindent\textbf{Competing interests.}
The authors have no relevant financial or non-financial interests to disclose.

\medskip
\noindent\textbf{Ethics approval and consent to participate.}
The illustrative data analysis in this study used the publicly available
\texttt{s50} excerpt from the Teenage Friends and Lifestyle Study,
distributed with the \texttt{RSiena} R package. No new data were
collected, and the authors did not recruit or contact participants or
have access to names or other direct personal identifiers. No additional
ethics approval or consent to participate was required for the present
secondary analysis.

\medskip
\noindent\textbf{Data availability.}
The data used in the illustrative analysis are the publicly available
\texttt{s50} excerpt from the Teenage Friends and Lifestyle Study.
These data are distributed as built-in example data with the
\texttt{RSiena} R package and are also available at
\url{https://www.stats.ox.ac.uk/~snijders/siena/s50_data.htm}.
The simulation study did not use an external dataset. The simulated
datasets were generated under the designs and parameter settings
reported in the manuscript and the supplementary material and can be regenerated
using the code described below.

\medskip
\noindent\textbf{Code availability.}
The code used to generate the simulated data and reproduce the
simulation study and illustrative data analysis is available from the
corresponding author upon reasonable request.


\begin{thebibliography}{99}
	
	\bibitem[Aronow and Samii(2017)]{AronowSamii2017}
	Aronow PM, Samii C (2017)
	Estimating average causal effects under general interference, with
	application to a social network experiment.
	\textit{The Annals of Applied Statistics} 11(4):1912--1947.
	\url{https://doi.org/10.1214/16-AOAS1005}
	
	\bibitem[Baldi and Rinott(1989)]{BaldiRinott1989}
	Baldi P, Rinott Y (1989)
	On normal approximations of distributions in terms of dependency graphs.
	\textit{The Annals of Probability} 17(4):1646--1650.
	\url{https://doi.org/10.1214/aop/1176991178}
	
	\bibitem[Bang and Robins(2005)]{BangRobins2005}
	Bang H, Robins JM (2005)
	Doubly robust estimation in missing data and causal inference models.
	\textit{Biometrics} 61(4):962--973.
	\url{https://doi.org/10.1111/j.1541-0420.2005.00377.x}
	
	\bibitem[Christakis and Fowler(2007)]{ChristakisFowler2007}
	Christakis NA, Fowler JH (2007)
	The spread of obesity in a large social network over 32 years.
	\textit{The New England Journal of Medicine} 357(4):370--379.
	\url{https://doi.org/10.1056/NEJMsa066082}
	
	\bibitem[Christakis and Fowler(2008)]{ChristakisFowler2008}
	Christakis NA, Fowler JH (2008)
	The collective dynamics of smoking in a large social network.
	\textit{The New England Journal of Medicine} 358(21):2249--2258.
	\url{https://doi.org/10.1056/NEJMsa0706154}
	
	\bibitem[Daniel et al.(2011)]{DanielDeStavolaCousens2011}
	Daniel RM, De Stavola BL, Cousens SN (2011)
	Gformula: Estimating causal effects in the presence of time-varying
	confounding or mediation using the g-computation formula.
	\textit{The Stata Journal} 11(4):479--517.
	\url{https://doi.org/10.1177/1536867X1201100401}
	
	\bibitem[D\'{i}az et al.(2023)]{DiazWilliamsHoffmanSchenck2023}
	D\'{i}az I, Williams N, Hoffman KL, Schenck EJ (2023)
	Nonparametric causal effects based on longitudinal modified treatment
	policies.
	\textit{Journal of the American Statistical Association}
	118(542):846--857.
	\url{https://doi.org/10.1080/01621459.2021.1955691}
	
	\bibitem[Forastiere et al.(2021)]{ForastiereAiroldiMealli2021}
	Forastiere L, Airoldi EM, Mealli F (2021)
	Identification and estimation of treatment and interference effects in
	observational studies on networks.
	\textit{Journal of the American Statistical Association}
	116(534):901--918.
	\url{https://doi.org/10.1080/01621459.2020.1768100}
	
	\bibitem[Frydenberg(1990)]{Frydenberg1990}
	Frydenberg M (1990)
	The chain graph Markov property.
	\textit{Scandinavian Journal of Statistics} 17(4):333--353.
	
	\bibitem[Funk et al.(2011)]{FunkWestreichWiesenSturmerBrookhartDavidian2011}
	Funk MJ, Westreich D, Wiesen C, St{\"u}rmer T, Brookhart MA,
	Davidian M (2011)
	Doubly robust estimation of causal effects.
	\textit{American Journal of Epidemiology} 173(7):761--767.
	\url{https://doi.org/10.1093/aje/kwq439}
	
	\bibitem[Gill and Robins(2001)]{GillRobins2001}
	Gill RD, Robins JM (2001)
	Causal inference for complex longitudinal data: The continuous case.
	\textit{The Annals of Statistics} 29(6):1785--1811.
	\url{https://doi.org/10.1214/aos/1015345962}
	
	\bibitem[Hern\'{a}n and Robins(2020)]{HernanRobins2020}
	Hern\'{a}n MA, Robins JM (2020)
	\textit{Causal Inference: What If}.
	Chapman \& Hall/CRC, Boca Raton, FL.
	
	\bibitem[Hudgens and Halloran(2008)]{HudgensHalloran2008}
	Hudgens MG, Halloran ME (2008)
	Toward causal inference with interference.
	\textit{Journal of the American Statistical Association}
	103(482):832--842.
	\url{https://doi.org/10.1198/016214508000000292}
	
	\bibitem[Janson(1988)]{Janson1988}
	Janson S (1988)
	Normal convergence by higher semiinvariants with applications to sums
	of dependent random variables and random graphs.
	\textit{The Annals of Probability} 16(1):305--312.
	\url{https://doi.org/10.1214/aop/1176991903}
	
	\bibitem[Jetsupphasuk et al.(2025)]{JetsupphasukLiHudgens2025}
	Jetsupphasuk M, Li D, Hudgens MG (2025)
	Efficient nonparametric estimation with difference-in-differences in
	the presence of network dependence and interference.
	\textit{arXiv preprint arXiv:2502.03414}, revised 2026.
	\url{https://doi.org/10.48550/arXiv.2502.03414}
	
	\bibitem[Kang and Schafer(2007)]{KangSchafer2007}
	Kang JDY, Schafer JL (2007)
	Demystifying double robustness: A comparison of alternative strategies
	for estimating a population mean from incomplete data.
	\textit{Statistical Science} 22(4):523--539.
	\url{https://doi.org/10.1214/07-STS227}
	
	\bibitem[Keil et al.(2014)]{KeilEdwardsRichardsonNaimiCole2014}
	Keil AP, Edwards JK, Richardson DB, Naimi AI, Cole SR (2014)
	The parametric g-formula for time-to-event data: Intuition and a worked
	example.
	\textit{Epidemiology} 25(6):889--897.
	\url{https://doi.org/10.1097/EDE.0000000000000160}
	
	\bibitem[Kojevnikov et al.(2021)]{KojevnikovMarmerSong2021}
	Kojevnikov D, Marmer V, Song K (2021)
	Limit theorems for network dependent random variables.
	\textit{Journal of Econometrics} 222(2):882--908.
	\url{https://doi.org/10.1016/j.jeconom.2020.05.019}
	
	\bibitem[Lauritzen(1996)]{Lauritzen1996}
	Lauritzen SL (1996)
	\textit{Graphical Models}.
	Oxford University Press, Oxford.
	\url{https://doi.org/10.1093/oso/9780198522195.001.0001}
	
	\bibitem[Lauritzen and Wermuth(1989)]{LauritzenWermuth1989}
	Lauritzen SL, Wermuth N (1989)
	Graphical models for associations between variables, some of which
	are qualitative and some quantitative.
	\textit{The Annals of Statistics} 17(1):31--57.
	\url{https://doi.org/10.1214/aos/1176347003}
	
	\bibitem[Leung(2020)]{Leung2020}
	Leung MP (2020)
	Treatment and spillover effects under network interference.
	\textit{The Review of Economics and Statistics} 102(2):368--380.
	\url{https://doi.org/10.1162/rest_a_00818}
	
	\bibitem[Leung(2022)]{Leung2022}
	Leung MP (2022)
	Causal inference under approximate neighborhood interference.
	\textit{Econometrica} 90(1):267--293.
	\url{https://doi.org/10.3982/ECTA17841}
	
	\bibitem[Liu et al.(2025)]{LiuZhangTchetgenTchetgen2025}
	Liu J, Zhang D, Tchetgen Tchetgen EJ (2025)
	Auto-doubly robust estimation of causal effects on a network.
	\textit{arXiv preprint arXiv:2506.23332}.
	\url{https://doi.org/10.48550/arXiv.2506.23332}
	
	\bibitem[Liu et al.(2016)]{LiuHudgensBeckerDreps2016}
	Liu L, Hudgens MG, Becker-Dreps S (2016)
	On inverse probability-weighted estimators in the presence of
	interference.
	\textit{Biometrika} 103(4):829--842.
	\url{https://doi.org/10.1093/biomet/asw047}
	
	\bibitem[Naimi et al.(2017)]{NaimiColeKennedy2017}
	Naimi AI, Cole SR, Kennedy EH (2017)
	An introduction to g methods.
	\textit{International Journal of Epidemiology} 46(2):756--762.
	\url{https://doi.org/10.1093/ije/dyw323}
	
	\bibitem[Ogburn et al.(2024)]{OgburnSofryginDiazVanDerLaan2024}
	Ogburn EL, Sofrygin O, D\'{i}az I, van der Laan MJ (2024)
	Causal inference for social network data.
	\textit{Journal of the American Statistical Association}
	119(545):597--611.
	\url{https://doi.org/10.1080/01621459.2022.2131557}
	
	\bibitem[Papadogeorgou et al.(2025)]{PapadogeorgouSongImbensMealli2025}
	Papadogeorgou G, Song Z, Imbens GW, Mealli F (2025)
	Causal inference when intervention units and outcome units differ.
	\textit{arXiv preprint arXiv:2507.20231}.
	\url{https://doi.org/10.48550/arXiv.2507.20231}
	
	\bibitem[Pearson and West(2003)]{PearsonWest2003}
	Pearson M, West P (2003)
	Drifting smoke rings: Social network analysis and Markov processes in
	a longitudinal study of friendship groups and risk-taking.
	\textit{Connections} 25(2):59--76.
	
	\bibitem[Robins(1986)]{Robins1986}
	Robins JM (1986)
	A new approach to causal inference in mortality studies with a
	sustained exposure period---application to control of the healthy
	worker survivor effect.
	\textit{Mathematical Modelling} 7(9--12):1393--1512.
	\url{https://doi.org/10.1016/0270-0255(86)90088-6}
	
	\bibitem[Robins et al.(1994)]{RobinsRotnitzkyZhao1994}
	Robins JM, Rotnitzky A, Zhao LP (1994)
	Estimation of regression coefficients when some regressors are not
	always observed.
	\textit{Journal of the American Statistical Association}
	89(427):846--866.
	\url{https://doi.org/10.1080/01621459.1994.10476818}
	
	\bibitem[Robins et al.(2000)]{RobinsHernanBrumback2000}
	Robins JM, Hern\'{a}n MA, Brumback B (2000)
	Marginal structural models and causal inference in epidemiology.
	\textit{Epidemiology} 11(5):550--560.
	\url{https://doi.org/10.1097/00001648-200009000-00011}
	
	\bibitem[S\"{a}vje(2024)]{Savje2024}
	S\"{a}vje F (2024)
	Causal inference with misspecified exposure mappings: Separating
	definitions and assumptions.
	\textit{Biometrika} 111(1):1--15.
	\url{https://doi.org/10.1093/biomet/asad019}
	
	\bibitem[S\"{a}vje et al.(2021)]{SavjeAronowHudgens2021}
	S\"{a}vje F, Aronow PM, Hudgens MG (2021)
	Average treatment effects in the presence of unknown interference.
	\textit{The Annals of Statistics} 49(2):673--701.
	\url{https://doi.org/10.1214/20-AOS1973}
	
	\bibitem[Sofrygin and van der Laan(2017)]{SofryginVanDerLaan2017}
	Sofrygin O, van der Laan MJ (2017)
	Semi-parametric estimation and inference for the mean outcome of the
	single time-point intervention in a causally connected population.
	\textit{Journal of Causal Inference} 5(1):20160003.
	\url{https://doi.org/10.1515/jci-2016-0003}
	
	\bibitem[Steglich et al.(2010)]{SteglichSnijdersPearson2010}
	Steglich C, Snijders TAB, Pearson M (2010)
	Dynamic networks and behavior: Separating selection from influence.
	\textit{Sociological Methodology} 40(1):329--393.
	\url{https://doi.org/10.1111/j.1467-9531.2010.01225.x}
	
	\bibitem[Tchetgen Tchetgen et al.(2021)]{TchetgenTchetgenFulcherShpitser2021}
	Tchetgen Tchetgen EJ, Fulcher I, Shpitser I (2021)
	Auto-\(\operatorname{g}\)-computation of causal effects on a network.
	\textit{Journal of the American Statistical Association}
	116(534):833--844.
	\url{https://doi.org/10.1080/01621459.2020.1811098}
	
	\bibitem[van der Laan(2014)]{VanDerLaan2014}
	van der Laan MJ (2014)
	Causal inference for a population of causally connected units.
	\textit{Journal of Causal Inference} 2(1):13--74.
	\url{https://doi.org/10.1515/jci-2013-0002}
	
	\bibitem[van der Laan and Gruber(2012)]{VanDerLaanGruber2012}
	van der Laan MJ, Gruber S (2012)
	Targeted minimum loss based estimation of causal effects of multiple
	time point interventions.
	\textit{The International Journal of Biostatistics} 8(1):Article 9.
	\url{https://doi.org/10.1515/1557-4679.1370}
	
	\bibitem[van der Laan and Robins(2003)]{VanDerLaanRobins2003}
	van der Laan MJ, Robins JM (2003)
	\textit{Unified Methods for Censored Longitudinal Data and Causality}.
	Springer Series in Statistics. Springer, New York.
	\url{https://doi.org/10.1007/978-0-387-21700-0}
	
	\bibitem[Wang and Jetsupphasuk(2021)]{WangJetsupphasuk2025}
	Wang Y, Jetsupphasuk M (2021)
	Causal inference in longitudinal data under unknown interference.
	\textit{arXiv preprint arXiv:2106.15074}, revised 2025.
	\url{https://doi.org/10.48550/arXiv.2106.15074}
	
	\bibitem[Weinstein and Nevo(2026)]{WeinsteinNevo2026}
	Weinstein B, Nevo D (2026)
	Causal inference with misspecified network interference structure.
	\textit{Biometrics} 82(1):ujag023.
	\url{https://doi.org/10.1093/biomtc/ujag023}
	
\end{thebibliography}
\end{document}


\bibpunct{(}{)}{;}{a}{}{,}	
	
\begin{center}
	{\LARGE\bfseries Supplementary Information\par}
	
	\vspace{0.5em}
	
	{\large for\par}
	
	\vspace{0.4em}
	
	{\Large\itshape
		Localized Doubly Robust Estimation and Inference for Longitudinal Causal Effects under Network Interference
		\par}
	
	\vspace{0.8em}
	
	{\large Li Li and Wei Liu\textsuperscript{*}\par}
	
	\vspace{0.4em}
	
	{\normalsize
		School of Mathematics, Harbin Institute of Technology,
		Harbin 150001, Heilongjiang, China
		\par}
	
	\vspace{0.4em}
	
	{\normalsize
		\textsuperscript{*}Corresponding author:
		Wei Liu,
		\href{mailto:liuwhit@hit.edu.cn}{liuwhit@hit.edu.cn}
		\par}

\end{center}
	
	\vspace{1.5em}
	
	\appendix
	
	\makeatletter
	\@addtoreset{figure}{section}
	\@addtoreset{table}{section}
	\makeatother
	
	\renewcommand{\thefigure}{\thesection\arabic{figure}}
	\renewcommand{\thetable}{\thesection\arabic{table}}

Unless otherwise stated, references to numbered sections, assumptions,
lemmas, corollaries, theorems, equations, and tables without an appendix
letter refer to the main text.

	\renewcommand{\proofname}{Proof}
	
\section{Proofs of main results}

This appendix collects the proofs of the main formal results in
Sections~2--5 of the main text.
Throughout, probability laws and expectations are interpreted
conditional on the fixed observed network $G_N$, as specified in
Section~2.1.
The asymptotic arguments additionally follow the nonrandom-network
sequence convention in Section~5.

\subsection{Proof of the full-history longitudinal network
	\texorpdfstring{$\operatorname{g}$}{g}-formula}
\label{app:full-history-identification}

\begin{proof}
	
	Fix the network size $N$, a focal unit $i\in\mathcal V_N$,
	and a target mixed intervention $(\bar a,\alpha)$. Use the
	completed treatment vector and treatment history in
	(1) and (2), with the nonfocal
	mechanism $g^\alpha=(g_0^\alpha,\ldots,g_T^\alpha)$.
	Write $P^\star=P^{\,i,\bar a,\alpha}$ and
	$\bar{\bm A}_T^\star
	=
	\bar{\bm A}_T^{\,i,\bar a,\alpha}$.
	Let $A_t^\star$ denote the time-$t$ component of
	$\bar{\bm A}_T^\star$, and define
	$$
	L_t^\star
	=
	L_t^{\bar{\bm A}_{t-1}^\star},
	\qquad
	Y_t^\star
	=
	Y_t^{\bar{\bm A}_t^\star},
	\qquad
	t=0,\ldots,T,
	$$
	with $\bar{\bm A}_{-1}^\star$ interpreted as empty. Bars on the
	starred variables denote their corresponding histories. In particular,
	$Y_{T,i}^\star=Y_{T,i}^{\bar a,\alpha}$.
	The proof identifies the sequential conditional kernels of this
	process and then applies the chain rule in the within-wave order
	$L_t\to A_t\to Y_t$.
	
	At $t=0$, sequential consistency gives
	$L_0^\star=L_0$ almost surely. Given the identified law of the
	target-generated pre-assignment history at time $t$, condition on a
	target-supported realization of that history and on a completed current
	treatment vector. 
	Full-history sequential exchangeability, followed by sequential
	consistency on the matching observed history, identifies the
	conditional distribution of $Y_t^\star$ with the observed outcome
	transition distribution. When $t<T$, the same argument identifies the
	conditional distribution of $L_{t+1}^\star$ with the observed
	covariate transition distribution.
	Induction over $t$ therefore shows that the covariate and
	outcome kernels under $P^\star$ agree with the corresponding
	observed-data kernels on target-supported histories. Specifically, for
	$t=0,\ldots,T$,
	$$
	\begin{aligned}
		&
		P^\star
		\left(
		L_t^\star\in dl_t
		\mid
		\bar L_{t-1}^\star,\bar A_{t-1}^\star,\bar Y_{t-1}^\star
		\right)
		\\
		&\qquad =
		p_{L,t}
		\left(
		l_t
		\mid
		\bar L_{t-1}^\star,\bar A_{t-1}^\star,\bar Y_{t-1}^\star
		\right)
		d\mu_t^L(l_t),
		\\[3pt]
		&
		P^\star
		\left(
		A_{t,-i}^\star\in da_{t,-i}
		\mid
		\bar L_t^\star,\bar A_{t-1}^\star,\bar Y_{t-1}^\star
		\right)
		\\
		&\qquad =
		g_t^\alpha
		\left(
		a_{t,-i}
		\mid
		\bar L_t^\star,\bar A_{t-1}^\star,\bar Y_{t-1}^\star
		\right)
		d\mu_{t,-i}^A(a_{t,-i}),
		\qquad
		A_{t,i}^\star=a_t,
		\\[3pt]
		&
		P^\star
		\left(
		Y_t^\star\in dy_t
		\mid
		\bar L_t^\star,\bar A_t^\star,\bar Y_{t-1}^\star
		\right)
		\\
		&\qquad =
		p_{Y,t}
		\left(
		y_t
		\mid
		\bar L_t^\star,\bar A_t^\star,\bar Y_{t-1}^\star
		\right)
		d\mu_t^Y(y_t).
	\end{aligned}
	$$
	The first and third identities are those established by the preceding
	induction. The second is the definition of the target mixed
	intervention.
	Full-history positivity ensures that, at each target-supported
	pre-assignment history, every completed treatment vector formed from
	the fixed focal coordinate and a nonfocal configuration with positive
	probability under $g_t^\alpha$ has positive conditional probability
	under the observed treatment mechanism. The existence and domination
	conditions stated before (8) permit the conditional distributions to
	be represented by the displayed treatment probability mass functions
	and covariate and outcome densities.
	Along a realization with nonfocal history
	$\bar a_{t,-i}$, the intervention-generated treatment history satisfies
	$$
	\bar A_t^\star
	=
	\bar{\bm a}_t^{\,i}(\bar a_{t,-i}).
	$$
	The stated integrability condition ensures that the terminal
	expectation is well defined under this path factorization.
	Applying the chain rule to the preceding regular conditional kernels
	and substituting these completed histories therefore gives
	$$
	\begin{aligned}
		&
		\mathbb E_{P^{\,i,\bar a,\alpha}}
		\left[
		Y_{T,i}^{\bar a,\alpha}
		\right]
		\\
		&=
		\int
		y_{T,i}
		\prod_{t=0}^{T}
		\Bigg[
		p_{L,t}
		\left(
		l_t
		\mid
		\bar l_{t-1},
		\bar{\bm a}_{t-1}^{\,i}(\bar a_{t-1,-i}),
		\bar y_{t-1}
		\right)
		\\
		&\qquad\qquad\qquad\qquad
		\times
		g_t^\alpha
		\left(
		a_{t,-i}
		\mid
		\bar l_t,
		\bar{\bm a}_{t-1}^{\,i}(\bar a_{t-1,-i}),
		\bar y_{t-1}
		\right)
		\\
		&\qquad\qquad\qquad\qquad
		\times
		p_{Y,t}
		\left(
		y_t
		\mid
		\bar l_t,
		\bar{\bm a}_{t}^{\,i}(\bar a_{t,-i}),
		\bar y_{t-1}
		\right)
		\Bigg]\,
		\mu_i(d\bar l,d\bar a_{-i},d\bar y).
	\end{aligned}
	$$
	The expectation on the left equals
	$\psi_{T,i}^{(N)}(\bar a;\alpha)$ by
	(3). Hence the displayed identity gives
	(8).
	
\end{proof}

\subsection{Terminal potential outcomes indexed by local exposure histories}
\label{app:exposure-indexed-representation}

The following lemma formalizes the re-indexing used in
Section~3.1. The common
full-probability event in
Assumption~3.1 makes the
re-indexing simultaneous over complete treatment histories, while the
joint-measurability conditions permit evaluation at a random complete
treatment history and its induced random local exposure history.

\begin{lemma}[Measurable local-exposure indexing of terminal potential outcomes]
	\label{lem:exposure-indexed-potential-outcome}
	Fix a unit $i\in\mathcal V_N$, an exposure radius $k\geq0$, and
	exposure maps $\{s_{t,i}:t=0,\ldots,T\}$. Suppose
	Assumption~3.1 holds.
	
	There exists an exposure-indexed collection
	$$
	\left\{
	Y_{T,i}^{\bar{\mathsf s}_{T,i}}:
	\bar{\mathsf s}_{T,i}
	\in
	\overline{\mathcal S}_{T,i}^{\mathrm{att}}
	\right\}
	$$
	whose evaluation map
	$$
	(\omega,\bar{\mathsf s}_{T,i})
	\longmapsto
	Y_{T,i}^{\bar{\mathsf s}_{T,i}}(\omega)
	$$
	is jointly measurable and such that, simultaneously for every complete
	network treatment history $\bar{\bm a}_T$,
	$$
	Y_{T,i}^{\bar{\bm a}_T}(\omega)
	=
	Y_{T,i}^{\bar S_{T,i}(\bar{\bm a}_T)}(\omega),
	\qquad
	\omega\in\Omega_i^\star.
	$$
	
	Let $\bar{\bm A}_T^\star$ be any measurable random complete network
	treatment history defined on the common probability space or on a
	product extension carrying additional intervention randomization.
	Define the randomly indexed outcomes by evaluating the corresponding
	jointly measurable maps at $\bar{\bm A}_T^\star$ and
	$\bar S_{T,i}(\bar{\bm A}_T^\star)$.
	Then
	$$
	Y_{T,i}^{\bar{\bm A}_T^\star}
	=
	Y_{T,i}^{\bar S_{T,i}(\bar{\bm A}_T^\star)}
	\quad\text{a.s.}
	$$
	Here and below, almost-sure statements refer to $\mathbb P$ on the
	original probability space and to the corresponding product measure
	when additional intervention randomization is used.
	In particular,
	$$
	Y_{T,i}^{\bar a,\alpha}
	=
	Y_{T,i}^{\bar{\bm A}_T^{\,i,\bar a,\alpha}}
	=
	Y_{T,i}^{\bar S_{T,i}^{\,\bar a,\alpha}}
	\quad\text{a.s.}
	$$
\end{lemma}

\begin{proof}
	The proof first defines the exposure-indexed potential outcome through
	equivalence classes of complete treatment histories and then uses the
	common full-probability event and joint measurability to justify
	substitution of a random treatment history.
	Fix $\omega\in\Omega_i^\star$ and an attainable local exposure history
	$\bar{\mathsf s}_{T,i}
	\in
	\overline{\mathcal S}_{T,i}^{\mathrm{att}}$.
	By attainability, there exists at least one complete network treatment
	history $\bar{\bm a}_T$ satisfying
	$$
	\bar S_{T,i}(\bar{\bm a}_T)
	=
	\bar{\mathsf s}_{T,i}.
	$$
	Define
	$$
	Y_{T,i}^{\bar{\mathsf s}_{T,i}}(\omega)
	=
	Y_{T,i}^{\bar{\bm a}_T}(\omega)
	$$
	using any such representative $\bar{\bm a}_T$.
	
	Suppose that another complete treatment history
	$\bar{\bm a}'_T$ has the same induced exposure history. Then
	$$
	\bar S_{T,i}(\bar{\bm a}_T)
	=
	\bar S_{T,i}(\bar{\bm a}'_T).
	$$
	The simultaneous implication in
	Assumption~3.1 gives
	$$
	Y_{T,i}^{\bar{\bm a}_T}(\omega)
	=
	Y_{T,i}^{\bar{\bm a}'_T}(\omega)
	$$
	for every $\omega\in\Omega_i^\star$. Thus, the definition is
	independent of the representative complete treatment history on the
	same full-probability event for all attainable exposure histories.
	
	The measurable-extension condition in
	Assumption~3.1 permits this
	map, initially defined on
	$$
	\Omega_i^\star
	\times
	\overline{\mathcal S}_{T,i}^{\mathrm{att}},
	$$
	to be chosen jointly measurable on
	$$
	\Omega
	\times
	\overline{\mathcal S}_{T,i}^{\mathrm{att}}.
	$$
	Denote this jointly measurable extension by
	$$
	(\omega,\bar{\mathsf s}_{T,i})
	\longmapsto
	Y_{T,i}^{\bar{\mathsf s}_{T,i}}(\omega).
	$$
	The construction gives, simultaneously for every complete treatment
	history $\bar{\bm a}_T$,
	$$
	Y_{T,i}^{\bar{\bm a}_T}(\omega)
	=
	Y_{T,i}^{\bar S_{T,i}(\bar{\bm a}_T)}(\omega),
	\qquad
	\omega\in\Omega_i^\star.
	$$
	
	First suppose that $\bar{\bm A}_T^\star$ is a measurable random
	complete treatment history defined on the original probability space,
	and define
	$$
	\bar S_{T,i}^\star
	=
	\bar S_{T,i}(\bar{\bm A}_T^\star).
	$$
	Measurability of the exposure maps makes
	$\bar S_{T,i}^\star$ a measurable random exposure history taking
	values in
	$\overline{\mathcal S}_{T,i}^{\mathrm{att}}$.
	Define
	$$
	Y_{T,i}^{\bar{\bm A}_T^\star}(\omega)
	=
	Y_{T,i}^{\bar{\bm A}_T^\star(\omega)}(\omega),
	\qquad
	Y_{T,i}^{\bar S_{T,i}^\star}(\omega)
	=
	Y_{T,i}^{\bar S_{T,i}^\star(\omega)}(\omega).
	$$
	Joint measurability of the original treatment-indexed potential-outcome
	map and of its exposure-indexed extension makes both compositions
	measurable.
	
	At every $\omega\in\Omega_i^\star$, the simultaneous
	deterministic-history equality may be evaluated at
	$\bar{\bm a}_T=\bar{\bm A}_T^\star(\omega)$.
	This gives
	$$
	Y_{T,i}^{\bar{\bm A}_T^\star(\omega)}(\omega)
	=
	Y_{T,i}^{\bar S_{T,i}(\bar{\bm A}_T^\star(\omega))}(\omega),
	\qquad
	\omega\in\Omega_i^\star.
	$$
	Therefore,
	$$
	Y_{T,i}^{\bar{\bm A}_T^\star}
	=
	Y_{T,i}^{\bar S_{T,i}(\bar{\bm A}_T^\star)}
	\quad\text{a.s.}
	$$
	
	If additional intervention randomization is carried on a product
	extension, extend both potential-outcome maps to the product space by
	making them constant in the added randomization coordinate. Joint
	measurability is preserved, and the product of $\Omega_i^\star$ with
	the intervention-randomization space has probability one under the
	product measure. The preceding pointwise substitution therefore
	applies on this product event. Taking
	$$
	\bar{\bm A}_T^\star
	=
	\bar{\bm A}_T^{\,i,\bar a,\alpha}
	$$
	gives
	$$
	Y_{T,i}^{\bar a,\alpha}
	=
	Y_{T,i}^{\bar{\bm A}_T^{\,i,\bar a,\alpha}}
	=
	Y_{T,i}^{\bar S_{T,i}^{\,\bar a,\alpha}}
	\quad\text{a.s.}
	$$
	This is also an almost-sure identity under the counterfactual law
	$P^{\,i,\bar a,\alpha}$ induced by this construction.
\end{proof}

\begin{remark}
	The lemma establishes only the measurable re-indexing of terminal
	potential outcomes. It does not introduce a new causal estimand or
	identify an estimand from the observed law. Observed-law identification
	and estimation continue to rely on the full-history
	$\operatorname{g}$-formula and the additional local conditions imposed
	in the main text.
\end{remark}

\subsection{Proof of Lemma~3.1}
\label{app:local-markov-localization}

\begin{proof}
	Fix the network size $N$, a time point
	$t\in\{0,\ldots,T\}$, a unit $i\in\mathcal V_N$, and an exposure
	radius $k\geq 0$. Define
	$$
	\mathcal V_{i,\mathrm{dist}}^{(k)}
	=
	\mathcal V_N\setminus
	\left(
	\mathcal N_i^{(k)}
	\cup
	\partial^+\mathcal N_i^{(k)}
	\right).
	$$
	The proof first uses the positive local-to-global Markov implication
	to remove the distal current treatments, then reconstructs the
	neighborhood block law from its nodewise full conditionals, and
	finally applies the exposure map.
	Let $(\bar l_t,\bar a_{t-1},\bar y_{t-1})$ be a complete
	pre-assignment history at which the relevant regular conditional
	kernels and the strict-positivity condition in
	Assumption~3.2 hold.
	At $t=0$, the histories indexed by $-1$ are interpreted as empty.
	All conditional-kernel equalities below are understood up to null
	sets under the corresponding conditioning distributions.
	
	Conditional on
	$(\bar l_t,\bar a_{t-1},\bar y_{t-1})$,
	Assumption~3.2 specifies the nodewise
	full conditional kernels of the treatment block $A_t$.
	Once the pre-assignment history is fixed, each such kernel depends on
	the remaining current treatments only through the immediate treatment
	neighbors. Thus, the conditional distribution of $A_t$ satisfies the
	nodewise local Markov property for the undirected graph of the
	treatment block. Because this conditional distribution has a strictly positive
	probability mass function on the finite product state space, the
	local and global Markov properties are equivalent
	\citep{Lauritzen1996}. This use of strict positivity is distinct from
	causal positivity.
	
	The external boundary $\partial^+\mathcal N_i^{(k)}$ separates
	$\mathcal N_i^{(k)}$ from
	$\mathcal V_{i,\mathrm{dist}}^{(k)}$ in the undirected graph of the
	treatment block. The global Markov property therefore gives
	$$
	\begin{aligned}
		&
		P_0
		\left(
		A_{t,\mathcal N_i^{(k)}}\in
		da_{\mathcal N_i^{(k)}}
		\mid
		A_{t,\partial^+\mathcal N_i^{(k)}},
		A_{t,\mathcal V_{i,\mathrm{dist}}^{(k)}},
		\bar l_t,\bar a_{t-1},\bar y_{t-1}
		\right)
		\\
		&\qquad =
		P_0
		\left(
		A_{t,\mathcal N_i^{(k)}}\in
		da_{\mathcal N_i^{(k)}}
		\mid
		A_{t,\partial^+\mathcal N_i^{(k)}},
		\bar l_t,\bar a_{t-1},\bar y_{t-1}
		\right).
	\end{aligned}
	$$
	The boundary-separation reduction removes only the distal current
	treatments $A_{t,\mathcal V_{i,\mathrm{dist}}^{(k)}}$, while the
	complete pre-assignment history
	$(\bar l_t,\bar a_{t-1},\bar y_{t-1})$ remains in the conditioning
	set.
	
	The remaining dependence on the complete pre-assignment history is
	reduced through the parent variables entering
	$\mathcal C_{t,i}^{A,k}$.
	For a boundary value
	$a_{\partial^+\mathcal N_i^{(k)}}$ at which the relevant regular
	conditional kernel is defined, and for the same complete
	pre-assignment history
	$(\bar l_t,\bar a_{t-1},\bar y_{t-1})$, consider the conditional
	block law
	$$
	P_0
	\left(
	A_{t,\mathcal N_i^{(k)}}\in
	da_{\mathcal N_i^{(k)}}
	\mid
	A_{t,\partial^+\mathcal N_i^{(k)}}
	=
	a_{\partial^+\mathcal N_i^{(k)}},
	\bar l_t,\bar a_{t-1},\bar y_{t-1}
	\right).
	$$
	For $u\in\mathcal N_i^{(k)}$, the corresponding nodewise full
	conditional is
	$$
	P_0
	\left(
	A_{t,u}\in da_u
	\mid
	A_{t,\mathcal N_i^{(k)}\setminus\{u\}},
	A_{t,\partial^+\mathcal N_i^{(k)}}
	=
	a_{\partial^+\mathcal N_i^{(k)}},
	\bar l_t,\bar a_{t-1},\bar y_{t-1}
	\right).
	$$
	By the conditional independence established above, for almost every
	compatible value of
	$A_{t,\mathcal V_{i,\mathrm{dist}}^{(k)}}$ under the relevant
	conditional law, adding that value to the conditioning set does not
	change the nodewise full conditional.
	Assumption~3.2 then reduces the
	nodewise kernel to
	$$
	P_0
	\left(
	A_{t,u}\in da_u
	\mid
	M_{t,u}^{A,\mathrm{loc}}
	\right).
	$$
	For $u\in\mathcal N_i^{(k)}$, every current treatment neighbor of
	$u$ lies in
	$\mathcal N_i^{(k)}\cup\partial^+\mathcal N_i^{(k)}$, so
	$$
	\mathcal N_u^{(1)}
	\subseteq
	\mathcal N_i^{(k)}
	\cup
	\partial^+\mathcal N_i^{(k)}.
	$$
	Consequently, the nodewise full conditional depends on the complete
	pre-assignment history only through the realized parent variables in
	$$
	\bigcup_{v\in
		\mathcal N_i^{(k)}
		\cup
		\partial^+\mathcal N_i^{(k)}}
	\operatorname{pa}_{t,v}^{A}.
	$$
	Its current-treatment arguments are contained in
	$\mathcal N_i^{(k)}\setminus\{u\}$ and the external boundary
	$\partial^+\mathcal N_i^{(k)}$.
	
	Strict positivity of the conditional treatment-block law allows the
	neighborhood block law to be recovered from its nodewise full
	conditionals.
	
	Order the nodes in
	$\mathcal N_i^{(k)}$ as $u_1,\ldots,u_m$ and choose a reference
	configuration $a_{\mathcal N_i^{(k)}}^\circ$ in the product state
	space. Let $\varrho$ denote the positive conditional mass function of
	the neighborhood block law, and let $\varrho_{u_r}$ denote the
	corresponding nodewise full conditional mass functions, with the fixed
	boundary value and complete pre-assignment history suppressed from the
	notation. Brook's reconstruction identity \citep{Brook1964} gives,
	for every $a_{\mathcal N_i^{(k)}}$ in the product state space,
	$$
	\frac{
		\varrho(a_{\mathcal N_i^{(k)}})
	}{
		\varrho(a_{\mathcal N_i^{(k)}}^\circ)
	}
	=
	\prod_{r=1}^{m}
	\frac{
		\varrho_{u_r}
		\left(
		a_{u_r}
		\mid
		a_{u_1},\ldots,a_{u_{r-1}},
		a_{u_{r+1}}^\circ,\ldots,a_{u_m}^\circ
		\right)
	}{
		\varrho_{u_r}
		\left(
		a_{u_r}^\circ
		\mid
		a_{u_1},\ldots,a_{u_{r-1}},
		a_{u_{r+1}}^\circ,\ldots,a_{u_m}^\circ
		\right)
	}.
	$$

	Every factor on the right-hand side above depends
	on the complete pre-assignment history only through the parent variables in
	$$
	\bigcup_{v\in
		\mathcal N_i^{(k)}
		\cup
		\partial^+\mathcal N_i^{(k)}}
	\operatorname{pa}_{t,v}^{A}.
	$$
	After normalization, the conditional probability of any measurable
	set in the state space of $A_{t,\mathcal N_i^{(k)}}$ is therefore
	measurable with respect to
	$$
	\sigma
	\left(
	\left\{
	A_{t,j}:j\in\partial^+\mathcal N_i^{(k)}
	\right\}
	\cup
	\bigcup_{v\in
		\mathcal N_i^{(k)}
		\cup
		\partial^+\mathcal N_i^{(k)}}
	\operatorname{pa}_{t,v}^{A}
	\right)
	=
	\sigma
	\left(
	\mathcal C_{t,i}^{A,k}
	\right).
	$$
	Since
	$\sigma(\mathcal C_{t,i}^{A,k})$ is contained in the sigma-field
	generated by the current boundary treatments and the complete
	pre-assignment history, the tower property shows that this
	$\sigma(\mathcal C_{t,i}^{A,k})$-measurable kernel is a version of the
	conditional block law given $\mathcal C_{t,i}^{A,k}$. Hence
	$$
	P_0
	\left(
	A_{t,\mathcal N_i^{(k)}}\in
	da_{\mathcal N_i^{(k)}}
	\mid
	A_{t,\partial^+\mathcal N_i^{(k)}},
	\bar L_t,\bar A_{t-1},\bar Y_{t-1}
	\right)
	=
	P_0
	\left(
	A_{t,\mathcal N_i^{(k)}}\in
	da_{\mathcal N_i^{(k)}}
	\mid
	\mathcal C_{t,i}^{A,k}
	\right).
	$$
	Combining this block-law reduction with the boundary-separation
	reduction, and using
	$$
	\mathcal V_N\setminus\mathcal N_i^{(k)}
	=
	\partial^+\mathcal N_i^{(k)}
	\cup
	\mathcal V_{i,\mathrm{dist}}^{(k)},
	$$
	gives
	$$
	\begin{aligned}
		P_0
		\left(
		A_{t,\mathcal N_i^{(k)}}
		\in da_{\mathcal N_i^{(k)}}
		\mid
		\bar L_t,\bar A_{t-1},\bar Y_{t-1},
		A_{t,\mathcal V_N\setminus\mathcal N_i^{(k)}}
		\right)
		=
		P_0
		\left(
		A_{t,\mathcal N_i^{(k)}}
		\in da_{\mathcal N_i^{(k)}}
		\mid
		\mathcal C_{t,i}^{A,k}
		\right).
	\end{aligned}
	$$
	
	Since
	$S_{t,i}=s_{t,i}(A_{t,\mathcal N_i^{(k)}})$ is a measurable
	function of $A_{t,\mathcal N_i^{(k)}}$, the conditional distribution
	of $S_{t,i}$ is the pushforward of the conditional distribution of
	$A_{t,\mathcal N_i^{(k)}}$. For every measurable set
	$E\subseteq\mathcal S_{t,i}$,
	$$
	\begin{aligned}
		&
		P_0
		\left(
		S_{t,i}\in E
		\mid
		\bar L_t,\bar A_{t-1},\bar Y_{t-1},
		A_{t,\mathcal V_N\setminus\mathcal N_i^{(k)}}
		\right)
		\\
		&\qquad =
		\int
		\mathbbm{1}
		\left\{
		s_{t,i}(a_{\mathcal N_i^{(k)}})\in E
		\right\}
		P_0
		\left(
		A_{t,\mathcal N_i^{(k)}}
		\in da_{\mathcal N_i^{(k)}}
		\mid
		\bar L_t,\bar A_{t-1},\bar Y_{t-1},
		A_{t,\mathcal V_N\setminus\mathcal N_i^{(k)}}
		\right)
		\\
		&\qquad =
		\int
		\mathbbm{1}
		\left\{
		s_{t,i}(a_{\mathcal N_i^{(k)}})\in E
		\right\}
		P_0
		\left(
		A_{t,\mathcal N_i^{(k)}}
		\in da_{\mathcal N_i^{(k)}}
		\mid
		\mathcal C_{t,i}^{A,k}
		\right)
		\\
		&\qquad =
		P_0
		\left(
		S_{t,i}\in E
		\mid
		\mathcal C_{t,i}^{A,k}
		\right).
	\end{aligned}
	$$
	Equivalently, in the conditional-kernel notation used in the lemma,
	$$
	\begin{aligned}
		P_0
		\left(
		S_{t,i}\in ds
		\mid
		\bar L_t,\bar A_{t-1},\bar Y_{t-1},
		A_{t,\mathcal V_N\setminus\mathcal N_i^{(k)}}
		\right)
		=
		P_0
		\left(
		S_{t,i}\in ds
		\mid
		\mathcal C_{t,i}^{A,k}
		\right).
	\end{aligned}
	$$
\end{proof}

\subsection{Sufficient conditions for terminal local change of measure}
\label{app:terminal-local-measure-bridge-sufficient-conditions}

Assumption~3.4 directly states a
change of measure on the terminal local path space. The following
proposition gives sufficient conditions under which this identity
follows from a sequential factorization of the observed and target
local path distributions. Define the post-exposure local sigma-field
by
$$
\mathcal G_{t,i}^{+}
=
\sigma
\left(
\mathcal G_{t,i},S_{t,i}
\right)
=
\sigma
\left(
H_{0,i},S_{0,i},\ldots,H_{t,i},S_{t,i}
\right),
\qquad
t=0,\ldots,T.
$$
Write
$\bar H_{t,i}=(H_{0,i},\ldots,H_{t,i})$ and retain
$\bar S_{t,i}=(S_{0,i},\ldots,S_{t,i})$.

\begin{proposition}[Sufficient conditions for the terminal local
	change-of-measure identity]
	\label{prop:terminal-local-measure-bridge-sufficient-conditions}
	
	Fix a focal unit $i\in\mathcal V_N$ and a target mixed intervention
	$(\bar a,\alpha)$, and write
	$P^\star=P^{\,i,\bar a,\alpha}$.
	Suppose that the local path variables take values in standard Borel
	spaces, so that the regular conditional distributions used below
	exist.
	Suppose also that
	Assumption~3.3 holds.
	Assume the following additional conditions.
	
	\begin{enumerate}[label=(\roman*)]
		
		\item \textit{Initial working-history invariance.}
		The initial working history has the same distribution under
		$P_0$ and $P^\star$. Thus, for every measurable set $B$ in the
		state space of $H_{0,i}$,
		$$
		P_0
		\left(
		H_{0,i}\in B
		\right)
		=
		P^\star
		\left(
		H_{0,i}\in B
		\right).
		$$
		
		\item \textit{Post-exposure working-history transition
			invariance.}
		At each $t=0,\ldots,T-1$, there exists a regular conditional
		kernel
		$$
		\kappa_{t,i}
		\left(
		dh_{t+1}
		\mid
		\bar h_t,\bar s_t
		\right)
		$$
		that is a version of the conditional distribution of
		$H_{t+1,i}$ given $\mathcal G_{t,i}^{+}$ under both $P_0$ and
		$P^\star$. In particular,
		$$
		\begin{aligned}
			P_0
			\left(
			H_{t+1,i}\in dh_{t+1}
			\mid
			\mathcal G_{t,i}^{+}
			\right)
			&=
			\kappa_{t,i}
			\left(
			dh_{t+1}
			\mid
			\bar H_{t,i},\bar S_{t,i}
			\right),\\
			P^\star
			\left(
			H_{t+1,i}\in dh_{t+1}
			\mid
			\mathcal G_{t,i}^{+}
			\right)
			&=
			\kappa_{t,i}
			\left(
			dh_{t+1}
			\mid
			\bar H_{t,i},\bar S_{t,i}
			\right).
		\end{aligned}
		$$
		The first equality holds $P_0$-almost surely, and the second holds
		$P^\star$-almost surely.
		
		\item \textit{Terminal outcome-kernel invariance.}
		There exists a regular conditional kernel
		$$
		\lambda_i
		\left(
		dy
		\mid
		\bar h_T,\bar s_T
		\right)
		$$
		that is a version of the conditional distribution of the
		terminal outcome coordinate given
		$\mathcal G_{T,i}^{+}$ under both $P_0$ and $P^\star$. Thus,
		$$
		\begin{aligned}
			P_0
			\left(
			Y_{T,i}\in dy
			\mid
			\mathcal G_{T,i}^{+}
			\right)
			&=
			\lambda_i
			\left(
			dy
			\mid
			\bar H_{T,i},\bar S_{T,i}
			\right),\\
			P^\star
			\left(
			Y_{T,i}\in dy
			\mid
			\mathcal G_{T,i}^{+}
			\right)
			&=
			\lambda_i
			\left(
			dy
			\mid
			\bar H_{T,i},\bar S_{T,i}
			\right).
		\end{aligned}
		$$
		The first equality holds $P_0$-almost surely, and the second holds
		$P^\star$-almost surely. Under $P^\star$, the terminal outcome
		coordinate is interpreted as the exposure-indexed terminal
		potential outcome generated by the target mixed intervention.
		
	\end{enumerate}
	
	Then, for every bounded
	$\mathcal F_{T,i}^{\mathrm{loc}}$-measurable function $f$ on the
	common local path space,
	$$
	\mathbb E_{P^\star}
	\left[
	f
	\right]
	=
	\mathbb E_{P_0}
	\left[
	\bar W_{T,i}^{\bar a,\alpha}(\pi_0)f
	\right].
	$$
	Consequently,
	$\left.P^\star\right|_{\mathcal F_{T,i}^{\mathrm{loc}}}$
	is absolutely continuous with respect to
	$\left.P_0\right|_{\mathcal F_{T,i}^{\mathrm{loc}}}$,
	Assumption~3.4 holds, and
	$$
	\frac{
		d\left(
		\left.P^\star\right|_{\mathcal F_{T,i}^{\mathrm{loc}}}
		\right)
	}{
		d\left(
		\left.P_0\right|_{\mathcal F_{T,i}^{\mathrm{loc}}}
		\right)
	}
	=
	\bar W_{T,i}^{\bar a,\alpha}(\pi_0)
	\qquad
	P_0\text{-a.s.}
	$$
\end{proposition}

\begin{proof}
	The proof factorizes the observed and target local path
	distributions in temporal order and compares their corresponding
	conditional kernels.
	Let $\nu_i$ denote the common distribution of $H_{0,i}$ under
	$P_0$ and $P^\star$, which is well defined by condition (i).
	For each $t=0,\ldots,T$, let $\mu_{t,i}^{S}$ be the counting measure
	on the finite local exposure space $\mathcal S_{t,i}$. Define the
	observed and target conditional exposure kernels by
	$$
	\begin{aligned}
		\Pi_{0,t,i}
		\left(
		ds_t
		\mid
		h_t
		\right)
		&=
		\pi_{0,t,i}
		\left(
		s_t
		\mid
		h_t
		\right)
		d\mu_{t,i}^{S}(s_t),\\
		\Pi_{t,i}^{\bar a,\alpha}
		\left(
		ds_t
		\mid
		h_t
		\right)
		&=
		q_{t,i}^{\bar a,\alpha}
		\left(
		s_t
		\mid
		h_t
		\right)
		d\mu_{t,i}^{S}(s_t).
	\end{aligned}
	$$

	Observed sequential compatibility in
	Assumption~3.3
	implies that
	$\Pi_{0,t,i}(\cdot\mid H_{t,i})$ is a version of the conditional
	distribution of $S_{t,i}$ given $\mathcal G_{t,i}$ under $P_0$.
	Target sequential compatibility implies that
	$\Pi_{t,i}^{\bar a,\alpha}(\cdot\mid H_{t,i})$ is a version of the
	corresponding conditional distribution under $P^\star$.
	When $T=0$, condition (ii) is vacuous and the products indexed by
	$t=0,\ldots,T-1$ below are interpreted as empty.
	
	Successive disintegration according to the local path order
	$$
	H_{0,i},S_{0,i},H_{1,i},S_{1,i},
	\ldots,H_{T,i},S_{T,i},Y_{T,i}
	$$
	and conditions (i)--(iii) gives the following observed local path
	distribution:
	$$
	\begin{aligned}
		&
		\nu_i(dh_0)
		\left\{
		\prod_{t=0}^{T-1}
		\Pi_{0,t,i}
		\left(
		ds_t
		\mid
		h_t
		\right)
		\kappa_{t,i}
		\left(
		dh_{t+1}
		\mid
		\bar h_t,\bar s_t
		\right)
		\right\}
		\times
		\Pi_{0,T,i}
		\left(
		ds_T
		\mid
		h_T
		\right)
		\lambda_i
		\left(
		dy
		\mid
		\bar h_T,\bar s_T
		\right).
	\end{aligned}
	$$
	The target local path distribution is
	$$
	\begin{aligned}
		&
		\nu_i(dh_0)
		\left\{
		\prod_{t=0}^{T-1}
		\Pi_{t,i}^{\bar a,\alpha}
		\left(
		ds_t
		\mid
		h_t
		\right)
		\kappa_{t,i}
		\left(
		dh_{t+1}
		\mid
		\bar h_t,\bar s_t
		\right)
		\right\}
		\times
		\Pi_{T,i}^{\bar a,\alpha}
		\left(
		ds_T
		\mid
		h_T
		\right)
		\lambda_i
		\left(
		dy
		\mid
		\bar h_T,\bar s_T
		\right).
	\end{aligned}
	$$
	The two factorizations have the same initial distribution,
	working-history transition kernels, and terminal outcome kernel.
	They differ only in the conditional kernels of the local exposure
	states.
	
	The local support condition in
	Assumption~3.3
	implies, on target-supported histories,
	$$
	\Pi_{t,i}^{\bar a,\alpha}
	\left(
	\cdot
	\mid
	h_t
	\right)
	\ll
	\Pi_{0,t,i}
	\left(
	\cdot
	\mid
	h_t
	\right).
	$$
	A version of the corresponding one-step Radon--Nikodym derivative is
	$$
	r_{t,i}^{\bar a,\alpha}(s_t\mid h_t)
	=
	\begin{cases}
		\dfrac{
			q_{t,i}^{\bar a,\alpha}(s_t\mid h_t)
		}{
			\pi_{0,t,i}(s_t\mid h_t)
		},
		&
		\pi_{0,t,i}(s_t\mid h_t)>0,\\[8pt]
		0,
		&
		\pi_{0,t,i}(s_t\mid h_t)=0.
	\end{cases}
	$$
	On target-supported histories, the local support condition ensures
	that states with zero observed exposure probability also have zero
	target exposure probability.
	
	Let $f$ be a bounded
	$\mathcal F_{T,i}^{\mathrm{loc}}$-measurable function. On the common
	local path space, write its coordinate representation as
	$f(\bar h_T,\bar s_T,y)$. Multiplying the observed local path
	factorization by
	$\prod_{t=0}^{T}
	r_{t,i}^{\bar a,\alpha}(s_t\mid h_t)$ replaces each observed
	exposure-state kernel by its target counterpart. Therefore,
	$$
	\begin{aligned}
		&
		\mathbb E_{P_0}
		\left[
		\left\{
		\prod_{t=0}^{T}
		r_{t,i}^{\bar a,\alpha}
		\left(
		S_{t,i}\mid H_{t,i}
		\right)
		\right\}
		f
		\right]
		\\
		&\quad =
		\int
		f(\bar h_T,\bar s_T,y)\,
		\nu_i(dh_0)
		\left\{
		\prod_{t=0}^{T-1}
		\Pi_{t,i}^{\bar a,\alpha}
		\left(
		ds_t\mid h_t
		\right)
		\kappa_{t,i}
		\left(
		dh_{t+1}
		\mid
		\bar h_t,\bar s_t
		\right)
		\right\}
		\\
		&\qquad\qquad\times
		\Pi_{T,i}^{\bar a,\alpha}
		\left(
		ds_T\mid h_T
		\right)
		\lambda_i
		\left(
		dy
		\mid
		\bar h_T,\bar s_T
		\right)
		\\
		&\quad =
		\mathbb E_{P^\star}
		\left[
		f
		\right].
	\end{aligned}
	$$
	By the definition in (16),
	$$
	\prod_{t=0}^{T}
	r_{t,i}^{\bar a,\alpha}
	\left(
	S_{t,i}\mid H_{t,i}
	\right)
	=
	\bar W_{T,i}^{\bar a,\alpha}(\pi_0)
	\qquad
	P_0\text{-a.s.}
	$$
	Hence
	$$
	\mathbb E_{P^\star}
	\left[
	f
	\right]
	=
	\mathbb E_{P_0}
	\left[
	\bar W_{T,i}^{\bar a,\alpha}(\pi_0)f
	\right].
	$$
	The preceding identity holds for every bounded
	$\mathcal F_{T,i}^{\mathrm{loc}}$-measurable function $f$ and
	therefore establishes
	Assumption~3.4.
	The weight
	$\bar W_{T,i}^{\bar a,\alpha}(\pi_0)$ is nonnegative and
	$\mathcal F_{T,i}^{\mathrm{loc}}$-measurable. Taking
	$f=\mathbbm{1}\{B\}$ for
	$B\in\mathcal F_{T,i}^{\mathrm{loc}}$ therefore shows that
	$\left.P^\star\right|_{\mathcal F_{T,i}^{\mathrm{loc}}}$
	is absolutely continuous with respect to
	$\left.P_0\right|_{\mathcal F_{T,i}^{\mathrm{loc}}}$ and identifies
	$\bar W_{T,i}^{\bar a,\alpha}(\pi_0)$ as the stated
	Radon--Nikodym derivative.
\end{proof}

\begin{remark}
	The conditions in
	Proposition~\ref{prop:terminal-local-measure-bridge-sufficient-conditions}
	are sufficient but not necessary.
	Assumption~3.3
	specifies the observed and target conditional distributions of the
	local exposure states.
	Conditions (i)--(iii) require the remaining components of the local
	path factorization to be invariant under the target intervention.
	Consequently, the likelihood ratio between the target and observed
	local path distributions contains only the target-to-observed local
	exposure ratios.
\end{remark}

\subsection{Proof of Corollary~3.1}
\label{app:localized-weighted-representation-proof}

The proof applies the terminal local change-of-measure identity to the
terminal outcome coordinate, using truncation to accommodate an
integrable but potentially unbounded outcome.

\begin{proof}
	Fix the network size $N$, a focal unit $i\in\mathcal V_N$, and a
	target mixed intervention $(\bar a,\alpha)$. By
	Assumption~3.3, the
	cumulative target-to-observed local exposure weight
	$\bar W_{T,i}^{\bar a,\alpha}(\pi_0)$ in (16) is well defined
	on the relevant local paths.
	
	Under $P^{\,i,\bar a,\alpha}$, the terminal coordinate $Y_{T,i}$ on
	the common local path space represents
	$Y_{T,i}^{\bar S_{T,i}^{\,\bar a,\alpha}}$.
	Lemma~\ref{lem:exposure-indexed-potential-outcome} applies under
	Assumption~3.1 and gives
	$$
	Y_{T,i}^{\bar S_{T,i}^{\,\bar a,\alpha}}
	=
	Y_{T,i}^{\bar a,\alpha}
	\quad
	P^{\,i,\bar a,\alpha}\text{-a.s.}
	$$
	
	By the integrability condition in
	Corollary~3.1 and the preceding
	almost-sure equality, the terminal coordinate $Y_{T,i}$ is integrable
	under $P^{\,i,\bar a,\alpha}$.
	For $M>0$, define
	$$
	f_M^+
	=
	Y_{T,i}^+\wedge M,
	\qquad
	f_M^-
	=
	Y_{T,i}^-\wedge M.
	$$
	The functions $f_M^+$ and $f_M^-$ are bounded and
	$\mathcal F_{T,i}^{\mathrm{loc}}$-measurable. Applying
	Assumption~3.4 to each function
	gives
	$$
	\mathbb E_{P^{\,i,\bar a,\alpha}}
	\left[
	f_M^\pm
	\right]
	=
	\mathbb E_{P_0}
	\left[
	\bar W_{T,i}^{\bar a,\alpha}(\pi_0)
	f_M^\pm
	\right].
	$$
	The nonnegativity of
	$\bar W_{T,i}^{\bar a,\alpha}(\pi_0)$ allows monotone convergence to
	be applied on both sides, giving
	$$
	\mathbb E_{P^{\,i,\bar a,\alpha}}
	\left[
	Y_{T,i}^\pm
	\right]
	=
	\mathbb E_{P_0}
	\left[
	\bar W_{T,i}^{\bar a,\alpha}(\pi_0)
	Y_{T,i}^\pm
	\right].
	$$
	Integrability of $Y_{T,i}$ under
	$P^{\,i,\bar a,\alpha}$ makes both expectations on the left finite.
	Adding the corresponding right-hand expectations therefore gives
	$$
	\mathbb E_{P_0}
	\left[
	\bar W_{T,i}^{\bar a,\alpha}(\pi_0)
	\left|Y_{T,i}\right|
	\right]
	<
	\infty.
	$$
	Subtracting the positive- and negative-part identities yields
	$$
	\mathbb E_{P^{\,i,\bar a,\alpha}}
	\left[
	Y_{T,i}
	\right]
	=
	\mathbb E_{P_0}
	\left[
	\bar W_{T,i}^{\bar a,\alpha}(\pi_0)
	Y_{T,i}
	\right].
	$$
	
	The preceding terminal-coordinate representation and the definition
	in (3) give
	$$
	\begin{aligned}
		\mathbb E_{P^{\,i,\bar a,\alpha}}
		\left[
		Y_{T,i}
		\right]
		&=
		\mathbb E_{P^{\,i,\bar a,\alpha}}
		\left[
		Y_{T,i}^{\bar S_{T,i}^{\,\bar a,\alpha}}
		\right]\\
		&=
		\mathbb E_{P^{\,i,\bar a,\alpha}}
		\left[
		Y_{T,i}^{\bar a,\alpha}
		\right]\\
		&=
		\psi_{T,i}^{(N)}(\bar a;\alpha).
	\end{aligned}
	$$
	Combining the two identities gives
	$$
	\psi_{T,i}^{(N)}(\bar a;\alpha)
	=
	\mathbb E_{P_0}
	\left[
	\bar W_{T,i}^{\bar a,\alpha}(\pi_0)
	Y_{T,i}
	\right],
	$$
	which is (17).
	Averaging over $i=1,\ldots,N$ and using
	$$
	\Psi_T^{(N)}(\bar a;\alpha)
	=
	\frac{1}{N}
	\sum_{i=1}^{N}
	\psi_{T,i}^{(N)}(\bar a;\alpha)
	$$
	gives (18).
\end{proof}

\subsection{Proof of the recursive identification formula}
\label{app:recursive-identification}

\begin{proof}
	Fix the network size $N$, a unit $i\in\mathcal V_N$, and a target
	mixed intervention $(\bar a,\alpha)$. The proof first verifies that
	the target exposure kernel is supported by the observed exposure
	kernel on histories receiving positive cumulative weight, then
	establishes a one-step weighted recursion and iterates it backward.
	Assume that all expectations appearing below are finite, as required
	for (20).
	By Assumption~3.3, the
	true cumulative local exposure weights
	$\bar W_{t,i}^{\bar a,\alpha}(\pi_0)$ are well defined on the
	relevant local paths for $t=0,\ldots,T$.

Define
	$$
	\mathcal S_{t,i}^{\pi}(h)
	=
	\left\{
	s\in\mathcal S_{t,i}:
	\pi_{0,t,i}(s\mid h)>0
	\right\}
	$$
	and
	$$
	c_{t,i}(h)
	=
	\sum_{s\in\mathcal S_{t,i}^{\pi}(h)}
	q_{t,i}^{\bar a,\alpha}(s\mid h)
	\leq 1.
	$$

	Choose the version of the one-step ratio
	$$
	r_{t,i}^{\bar a,\alpha}(s\mid h)
	=
	\begin{cases}
		\dfrac{
			q_{t,i}^{\bar a,\alpha}(s\mid h)
		}{
			\pi_{0,t,i}(s\mid h)
		},
		&
		\pi_{0,t,i}(s\mid h)>0,\\[8pt]
		0,
		&
		\pi_{0,t,i}(s\mid h)=0.
	\end{cases}
	$$
	This convention does not change the cumulative weight
	$P_0$-almost surely. Observed sequential compatibility and the
	$\mathcal G_{t,i}$-measurability of
	$\bar W_{t-1,i}^{\bar a,\alpha}(\pi_0)$ give
	$$
	\begin{aligned}
		\mathbb E_{P_0}
		\left[
		\bar W_{t,i}^{\bar a,\alpha}(\pi_0)
		\right]
		&=
		\mathbb E_{P_0}
		\left[
		\bar W_{t-1,i}^{\bar a,\alpha}(\pi_0)
		c_{t,i}(H_{t,i})
		\right]\\
		&\leq
		\mathbb E_{P_0}
		\left[
		\bar W_{t-1,i}^{\bar a,\alpha}(\pi_0)
		\right].
	\end{aligned}
	$$
	Assumption~3.4, applied with
	$f=1$, gives
	$$
	\mathbb E_{P_0}
	\left[
	\bar W_{T,i}^{\bar a,\alpha}(\pi_0)
	\right]
	=
	1.
	$$
	Since
	$\bar W_{-1,i}^{\bar a,\alpha}(\pi_0)=1$, the preceding sequence of
	inequalities has equal endpoints. Hence, for every
	$t=0,\ldots,T$,
	$$
	\mathbb E_{P_0}
	\left[
	\bar W_{t-1,i}^{\bar a,\alpha}(\pi_0)
	\left\{
	1-c_{t,i}(H_{t,i})
	\right\}
	\right]
	=
	0.
	$$
	The integrand is nonnegative, so
	$$
	\bar W_{t-1,i}^{\bar a,\alpha}(\pi_0)
	\left\{
	1-c_{t,i}(H_{t,i})
	\right\}
	=
	0
	\quad
	P_0\text{-a.s.}
	$$
	Thus, on histories receiving positive lagged cumulative weight, the
	target conditional distribution of $S_{t,i}$ assigns no mass outside
	the conditional support of the observed exposure distribution.
	
	For $t=0,\ldots,T$, the one-step weighted recursion is
	$$
	\mathbb E_{P_0}
	\left[
	\bar W_{t,i}^{\bar a,\alpha}(\pi_0)
	R_{t+1,i}^{m_0}
	\right]
	=
	\mathbb E_{P_0}
	\left[
	\bar W_{t-1,i}^{\bar a,\alpha}(\pi_0)
	R_{t,i}^{m_0}
	\right].
	$$
	To verify this identity, expand
	$\bar W_{t,i}^{\bar a,\alpha}(\pi_0)$ and condition on
	$\mathcal G_{t,i}$:
	$$
	\begin{aligned}
		&
		\mathbb E_{P_0}
		\left[
		\bar W_{t,i}^{\bar a,\alpha}(\pi_0)
		R_{t+1,i}^{m_0}
		\right]
		\\
		&\quad =
		\mathbb E_{P_0}
		\left[
		\bar W_{t-1,i}^{\bar a,\alpha}(\pi_0)
		\frac{
			q_{t,i}^{\bar a,\alpha}
			(S_{t,i}\mid H_{t,i})
		}{
			\pi_{0,t,i}(S_{t,i}\mid H_{t,i})
		}
		R_{t+1,i}^{m_0}
		\right]
		\\
		&\quad =
		\mathbb E_{P_0}
		\left[
		\bar W_{t-1,i}^{\bar a,\alpha}(\pi_0)
		\sum_{s\in\mathcal S_{t,i}^{\pi}(H_{t,i})}
		q_{t,i}^{\bar a,\alpha}(s\mid H_{t,i})
		\mathbb E_{P_0}
		\left[
		R_{t+1,i}^{m_0}
		\mid
		\mathcal G_{t,i},S_{t,i}=s
		\right]
		\right]
		\\
		&\quad =
		\mathbb E_{P_0}
		\left[
		\bar W_{t-1,i}^{\bar a,\alpha}(\pi_0)
		\sum_{s\in\mathcal S_{t,i}}
		q_{t,i}^{\bar a,\alpha}(s\mid H_{t,i})
		\mathbb E_{P_0}
		\left[
		R_{t+1,i}^{m_0}
		\mid
		\mathcal G_{t,i},S_{t,i}=s
		\right]
		\right]
		\\
		&\quad =
		\mathbb E_{P_0}
		\left[
		\bar W_{t-1,i}^{\bar a,\alpha}(\pi_0)
		\sum_{s\in\mathcal S_{t,i}}
		q_{t,i}^{\bar a,\alpha}(s\mid H_{t,i})
		m_{0,t,i}(H_{t,i},s)
		\right]
		\\
		&\quad =
		\mathbb E_{P_0}
		\left[
		\bar W_{t-1,i}^{\bar a,\alpha}(\pi_0)
		Q_{t,i}^{m_0}(H_{t,i})
		\right]
		\\
		&\quad =
		\mathbb E_{P_0}
		\left[
		\bar W_{t-1,i}^{\bar a,\alpha}(\pi_0)
		R_{t,i}^{m_0}
		\right].
	\end{aligned}
	$$
	The first equality uses the recursive definition of
	$\bar W_{t,i}^{\bar a,\alpha}(\pi_0)$.
	For the second equality,
	$\bar W_{t-1,i}^{\bar a,\alpha}(\pi_0)$ and $H_{t,i}$ are
	$\mathcal G_{t,i}$-measurable, and observed sequential compatibility
	in Assumption~3.3
	gives the conditional distribution
	$\pi_{0,t,i}(\cdot\mid H_{t,i})$ of $S_{t,i}$ given
	$\mathcal G_{t,i}$ under $P_0$.
	The third equality uses
	$$
	\bar W_{t-1,i}^{\bar a,\alpha}(\pi_0)
	\left\{
	1-c_{t,i}(H_{t,i})
	\right\}
	=
	0
	\quad
	P_0\text{-a.s.}
	$$
	to extend the sum from
	$\mathcal S_{t,i}^{\pi}(H_{t,i})$ to
	$\mathcal S_{t,i}$.
	At $t=0$, the lagged weight is
	$\bar W_{-1,i}^{\bar a,\alpha}(\pi_0)=1$ and is therefore
	$\mathcal G_{0,i}$-measurable.
	The fourth equality uses
	Assumption~4.1, and the last two
	equalities use the definitions of $Q_{t,i}^{m_0}$ and
	$R_{t,i}^{m_0}$.
	
	Iterating the one-step identity from $t=T$ down to $t=0$, with
	$R_{T+1,i}^{m_0}=Y_{T,i}$ and
	$\bar W_{-1,i}^{\bar a,\alpha}(\pi_0)=1$, yields
	$$
	\mathbb E_{P_0}
	\left[
	\bar W_{T,i}^{\bar a,\alpha}(\pi_0)Y_{T,i}
	\right]
	=
	\mathbb E_{P_0}
	\left[
	R_{0,i}^{m_0}
	\right].
	$$
	By (17),
	$$
	\mathbb E_{P_0}
	\left[
	\bar W_{T,i}^{\bar a,\alpha}(\pi_0)Y_{T,i}
	\right]
	=
	\psi_{T,i}^{(N)}(\bar a;\alpha).
	$$
	Combining the preceding two identities gives
	$$
	\mathbb E_{P_0}
	\left[
	R_{0,i}^{m_0}
	\right]
	=
	\psi_{T,i}^{(N)}(\bar a;\alpha).
	$$
	Averaging over $i\in\mathcal V_N$ and using the definition of
	$\Psi_T^{(N)}(\bar a;\alpha)$ gives
	$$
	\frac{1}{N}
	\sum_{i\in\mathcal V_N}
	\mathbb E_{P_0}
	\left[
	R_{0,i}^{m_0}
	\right]
	=
	\Psi_T^{(N)}(\bar a;\alpha).
	$$
	These are the two identities in (20).
\end{proof}

\subsection{Proof of Theorem~4.1}
\label{app:aipw-double-robustness-proof}

\begin{proof}
	Fix the network size $N$, a unit $i\in\mathcal V_N$, a target mixed
	intervention $(\bar a,\alpha)$, and a candidate nuisance collection
	$\eta=(m,\pi)$. The two nuisance-correctness branches are considered
	separately.
	The measurability and integrability conditions in
	Theorem~4.1 are understood throughout.
	By (28),
	$$
	\begin{aligned}
		\varphi_{T,i}^{(N)}(\bar a;\alpha;\eta)
		&=
		R_{0,i}^{m}
		+
		\sum_{t=0}^{T}
		\bar W_{t,i}^{\bar a,\alpha}(\pi)
		\Delta_{t,i}^{m}
		\\
		&=
		R_{0,i}^{m}
		+
		\sum_{t=0}^{T}
		\bar W_{t,i}^{\bar a,\alpha}(\pi)
		\left\{
		R_{t+1,i}^{m}
		-
		m_{t,i}(H_{t,i},S_{t,i})
		\right\}.
	\end{aligned}
	$$
	
	\textit{Outcome-recursion correctness.}
	Suppose $m=m_0$ on the relevant support and
	Assumption~4.1 holds. Then
	$R_{t,i}^{m}=R_{t,i}^{m_0}$ and
	$m_{t,i}=m_{0,t,i}$ for $t=0,\ldots,T$.
	Assumption~4.1 gives
	$$
	\mathbb E_{P_0}
	\left[
	\Delta_{t,i}^{m_0}
	\mid
	\mathcal G_{t,i},S_{t,i}
	\right]
	=
	0,
	\qquad
	t=0,\ldots,T.
	$$
	For any candidate $\pi$ satisfying the candidate-support,
	measurability, and integrability conditions of the theorem, the weight
	$\bar W_{t,i}^{\bar a,\alpha}(\pi)$ is measurable with respect to
	$\sigma(\mathcal G_{t,i},S_{t,i})$. Iterated expectation therefore
	yields
	$$
	\begin{aligned}
		\mathbb E_{P_0}
		\left[
		\bar W_{t,i}^{\bar a,\alpha}(\pi)
		\Delta_{t,i}^{m_0}
		\right]
		&=
		\mathbb E_{P_0}
		\left[
		\bar W_{t,i}^{\bar a,\alpha}(\pi)
		\mathbb E_{P_0}
		\left[
		\Delta_{t,i}^{m_0}
		\mid
		\mathcal G_{t,i},S_{t,i}
		\right]
		\right]
		\\
		&=
		0.
	\end{aligned}
	$$
	Hence the weighted residual augmentation has mean zero under
	outcome-recursion correctness:
	$$
	\mathbb E_{P_0}
	\left[
	\sum_{t=0}^{T}
	\bar W_{t,i}^{\bar a,\alpha}(\pi)
	\Delta_{t,i}^{m_0}
	\right]
	=
	0.
	$$
	Using (20),
	$$
	\begin{aligned}
		\mathbb E_{P_0}
		\left[
		\varphi_{T,i}^{(N)}(\bar a;\alpha;\eta)
		\right]
		&=
		\mathbb E_{P_0}
		\left[
		R_{0,i}^{m_0}
		\right]
		\\
		&=
		\psi_{T,i}^{(N)}(\bar a;\alpha).
	\end{aligned}
	$$
	
	\textit{Exposure-mechanism correctness.}
	Suppose $\pi=\pi_0$ on the relevant support, while the candidate
	outcome recursion $m$ is arbitrary subject to the stated support,
	measurability, and integrability conditions. Then
	$\bar W_{t,i}^{\bar a,\alpha}(\pi)
	=
	\bar W_{t,i}^{\bar a,\alpha}(\pi_0)$ for $t=0,\ldots,T$.
	Define
	$$
	\mathcal S_{t,i}^{\pi}(h)
	=
	\left\{
	s\in\mathcal S_{t,i}:
	\pi_{0,t,i}(s\mid h)>0
	\right\}.
	$$
	The weighted-support argument in the proof of (20) establishes
	$$
	\bar W_{t-1,i}^{\bar a,\alpha}(\pi_0)
	\sum_{s\in
		\mathcal S_{t,i}\setminus\mathcal S_{t,i}^{\pi}(H_{t,i})}
	q_{t,i}^{\bar a,\alpha}(s\mid H_{t,i})
	=
	0
	\quad
	P_0\text{-a.s.}
	$$

	For each $t$, expand the cumulative weight and condition on
	$\mathcal G_{t,i}$:
	$$
	\begin{aligned}
		&
		\mathbb E_{P_0}
		\left[
		\bar W_{t,i}^{\bar a,\alpha}(\pi_0)
		m_{t,i}(H_{t,i},S_{t,i})
		\right]
		\\
		&\quad =
		\mathbb E_{P_0}
		\left[
		\bar W_{t-1,i}^{\bar a,\alpha}(\pi_0)
		\frac{
			q_{t,i}^{\bar a,\alpha}
			(S_{t,i}\mid H_{t,i})
		}{
			\pi_{0,t,i}(S_{t,i}\mid H_{t,i})
		}
		m_{t,i}(H_{t,i},S_{t,i})
		\right]
		\\
		&\quad =
		\mathbb E_{P_0}
		\left[
		\bar W_{t-1,i}^{\bar a,\alpha}(\pi_0)
		\sum_{s\in\mathcal S_{t,i}^{\pi}(H_{t,i})}
		q_{t,i}^{\bar a,\alpha}(s\mid H_{t,i})
		m_{t,i}(H_{t,i},s)
		\right]
		\\
		&\quad =
		\mathbb E_{P_0}
		\left[
		\bar W_{t-1,i}^{\bar a,\alpha}(\pi_0)
		\sum_{s\in\mathcal S_{t,i}}
		q_{t,i}^{\bar a,\alpha}(s\mid H_{t,i})
		m_{t,i}(H_{t,i},s)
		\right]
		\\
		&\quad =
		\mathbb E_{P_0}
		\left[
		\bar W_{t-1,i}^{\bar a,\alpha}(\pi_0)
		Q_{t,i}^{m}(H_{t,i})
		\right]
		\\
		&\quad =
		\mathbb E_{P_0}
		\left[
		\bar W_{t-1,i}^{\bar a,\alpha}(\pi_0)
		R_{t,i}^{m}
		\right].
	\end{aligned}
	$$
	The first equality uses the recursive definition of
	$\bar W_{t,i}^{\bar a,\alpha}(\pi_0)$.
	For the second equality,
	$\bar W_{t-1,i}^{\bar a,\alpha}(\pi_0)$ and $H_{t,i}$ are
	$\mathcal G_{t,i}$-measurable, and observed sequential compatibility
	in Assumption~3.3
	gives the conditional distribution
	$\pi_{0,t,i}(\cdot\mid H_{t,i})$ of $S_{t,i}$ given
	$\mathcal G_{t,i}$ under $P_0$.
	The third equality uses the weighted-support identity above to extend
	the sum from $\mathcal S_{t,i}^{\pi}(H_{t,i})$ to
	$\mathcal S_{t,i}$.
	At $t=0$,
	$\bar W_{-1,i}^{\bar a,\alpha}(\pi_0)=1$ and is therefore
	$\mathcal G_{0,i}$-measurable.
	The last two equalities use the definitions of $Q_{t,i}^{m}$ and
	$R_{t,i}^{m}$.
	
	Consequently,
	$$
	\begin{aligned}
		&
		\mathbb E_{P_0}
		\left[
		\bar W_{t,i}^{\bar a,\alpha}(\pi_0)
		\Delta_{t,i}^{m}
		\right]
		\\
		&\quad =
		\mathbb E_{P_0}
		\left[
		\bar W_{t,i}^{\bar a,\alpha}(\pi_0)
		R_{t+1,i}^{m}
		\right]
		-
		\mathbb E_{P_0}
		\left[
		\bar W_{t-1,i}^{\bar a,\alpha}(\pi_0)
		R_{t,i}^{m}
		\right].
	\end{aligned}
	$$
	Summing over $t=0,\ldots,T$, the negative term at $t=0$ cancels
	$\mathbb E_{P_0}[R_{0,i}^{m}]$, and all intermediate current and
	lagged terms cancel pairwise. Using
	$R_{T+1,i}^{m}=Y_{T,i}$ and
	$\bar W_{-1,i}^{\bar a,\alpha}(\pi_0)=1$ then gives
	$$
	\begin{aligned}
		\mathbb E_{P_0}
		\left[
		\varphi_{T,i}^{(N)}(\bar a;\alpha;\eta)
		\right]
		&=
		\mathbb E_{P_0}
		\left[
		R_{0,i}^{m}
		\right]
		+
		\sum_{t=0}^{T}
		\mathbb E_{P_0}
		\left[
		\bar W_{t,i}^{\bar a,\alpha}(\pi_0)
		\Delta_{t,i}^{m}
		\right]
		\\
		&=
		\mathbb E_{P_0}
		\left[
		\bar W_{T,i}^{\bar a,\alpha}(\pi_0)
		Y_{T,i}
		\right].
	\end{aligned}
	$$
	Equation~(17) gives
	$$
	\mathbb E_{P_0}
	\left[
	\bar W_{T,i}^{\bar a,\alpha}(\pi_0)
	Y_{T,i}
	\right]
	=
	\psi_{T,i}^{(N)}(\bar a;\alpha).
	$$
	Thus, under exposure-mechanism correctness,
	$$
	\mathbb E_{P_0}
	\left[
	\varphi_{T,i}^{(N)}(\bar a;\alpha;\eta)
	\right]
	=
	\psi_{T,i}^{(N)}(\bar a;\alpha).
	$$
	
	The two arguments show that the unit-level identity holds whenever
	either nuisance-correctness branch in
	Theorem~4.1 is satisfied.
	Averaging over the fixed network gives
	$$
	\begin{aligned}
		\mathbb E_{P_0}
		\left[
		\frac{1}{N}
		\sum_{i\in\mathcal V_N}
		\varphi_{T,i}^{(N)}(\bar a;\alpha;\eta)
		\right]
		&=
		\frac{1}{N}
		\sum_{i\in\mathcal V_N}
		\psi_{T,i}^{(N)}(\bar a;\alpha)
		\\
		&=
		\Psi_T^{(N)}(\bar a;\alpha).
	\end{aligned}
	$$
\end{proof}

\subsection{Proof of Theorem~5.1}
\label{app:oracle-consistency-clt-proof}

\begin{proof}
	Fix the target mixed intervention $(\bar a,\alpha)$. At each $N$,
	write $\eta^\star=\eta_N^\star$. The proof first uses population-level
	double robustness to center each oracle contribution at the
	corresponding unit-specific target mean and then applies the variance
	and central limit conditions to the resulting centered sum.
	
	Under Assumption~5.1 and the identification,
	support, measurability, and integrability conditions required by
	Theorem~4.1, that theorem applies at
	$\eta=\eta^\star$ for every $i\in\mathcal V_N$. Hence
	$$
	\bar\varphi_{T,i}^{(N)}(\eta^\star)
	=
	\mathbb E_{P_0}
	\left[
	\varphi_{T,i}^{(N)}(\eta^\star)
	\right]
	=
	\psi_{T,i}^{(N)}(\bar a;\alpha).
	$$
	
	Substituting this equality into
	(33) yields
	$$
	\xi_i^{(N)}
	=
	\varphi_{T,i}^{(N)}(\eta^\star)
	-
	\psi_{T,i}^{(N)}(\bar a;\alpha).
	$$
	Averaging over the fixed network gives
	$$
	\begin{aligned}
		\frac{1}{N}
		\sum_{i\in\mathcal V_N}
		\varphi_{T,i}^{(N)}(\eta^\star)
		-
		\Psi_T^{(N)}(\bar a;\alpha)
		&=
		\frac{1}{N}
		\sum_{i\in\mathcal V_N}
		\left[
		\varphi_{T,i}^{(N)}(\eta^\star)
		-
		\psi_{T,i}^{(N)}(\bar a;\alpha)
		\right]
		\\
		&=
		\frac{1}{N}
		\sum_{i\in\mathcal V_N}
		\xi_i^{(N)}.
	\end{aligned}
	$$
	
	Since $\mathbb E_{P_0}[\xi_i^{(N)}]=0$, the definition of
	$\sigma_N^2$ in (36) gives
	$$
	\operatorname{Var}_{P_0}
	\left(
	\frac{1}{N}
	\sum_{i\in\mathcal V_N}
	\xi_i^{(N)}
	\right)
	=
	\frac{\sigma_N^2}{N}.
	$$
	Assumption~5.3(i) gives
	$\sigma_N^2\le C_\sigma$ for all sufficiently large $N$, and hence
	$$
	\operatorname{Var}_{P_0}
	\left(
	\frac{1}{N}
	\sum_{i\in\mathcal V_N}
	\xi_i^{(N)}
	\right)
	\le
	\frac{C_\sigma}{N}
	\longrightarrow 0.
	$$
	Chebyshev's inequality implies
	$$
	\frac{1}{N}
	\sum_{i\in\mathcal V_N}
	\xi_i^{(N)}
	\xrightarrow{p}
	0.
	$$
	The preceding exact identity therefore yields
	$$
	\frac{1}{N}
	\sum_{i\in\mathcal V_N}
	\varphi_{T,i}^{(N)}(\eta^\star)
	-
	\Psi_T^{(N)}(\bar a;\alpha)
	\xrightarrow{p}
	0.
	$$
	
	Assumption~5.3(ii) directly states the
	standardized oracle central limit condition for the centered array
	$\{\xi_i^{(N)}:i\in\mathcal V_N\}$, while the lower bound in
	Assumption~5.3(i) keeps the normalization
	nondegenerate:
	$$
	\frac{
		N^{-1/2}
		\sum_{i\in\mathcal V_N}
		\xi_i^{(N)}
	}{
		\sigma_N
	}
	\rightsquigarrow
	\mathcal N(0,1).
	$$
	The exact identity above gives
	$$
	N^{-1/2}
	\sum_{i\in\mathcal V_N}
	\xi_i^{(N)}
	=
	\sqrt N
	\left[
	\frac{1}{N}
	\sum_{i\in\mathcal V_N}
	\varphi_{T,i}^{(N)}(\eta^\star)
	-
	\Psi_T^{(N)}(\bar a;\alpha)
	\right].
	$$
	Substitution yields
	$$
	\frac{
		\sqrt N
		\left[
		N^{-1}
		\sum_{i\in\mathcal V_N}
		\varphi_{T,i}^{(N)}(\eta^\star)
		-
		\Psi_T^{(N)}(\bar a;\alpha)
		\right]
	}{
		\sigma_N
	}
	\rightsquigarrow
	\mathcal N(0,1).
	$$
\end{proof}

\subsection{Proof of Theorem~5.2}
\label{app:plugin-consistency-clt-proof}

\begin{proof}
	Fix the target mixed intervention $(\bar a,\alpha)$, and at each $N$
	write $\eta^\star=\eta_N^\star$. The proof transfers the oracle
	expansion to the feasible estimator by separating the aggregate
	nuisance-replacement error from the oracle average.
	Condition (i) of Assumption~5.4 records
	convergence of the fitted nuisance collection to the deterministic
	reference sequence and is used in the sufficient-condition analysis in
	Appendix~\ref{app:oracle-equivalence-sufficient-conditions}.
	The transfer argument itself uses the aggregate replacement rate in
	condition (ii).
	
	By (29), after adding and subtracting
	the oracle average
	$N^{-1}\sum_{i\in\mathcal V_N}
	\varphi_{T,i}^{(N)}(\bar a;\alpha;\eta^\star)$,
	$$
	\begin{aligned}
		\widehat\Psi_T^{(N)}
		-
		\Psi_T^{(N)}(\bar a;\alpha)
		={}&
		\frac{1}{N}
		\sum_{i\in\mathcal V_N}
		\left[
		\varphi_{T,i}^{(N)}(\bar a;\alpha;\widehat\eta)
		-
		\varphi_{T,i}^{(N)}(\bar a;\alpha;\eta^\star)
		\right]
		\\
		&+
		\left[
		\frac{1}{N}
		\sum_{i\in\mathcal V_N}
		\varphi_{T,i}^{(N)}(\bar a;\alpha;\eta^\star)
		-
		\Psi_T^{(N)}(\bar a;\alpha)
		\right].
	\end{aligned}
	$$
	Assumption~5.4(ii) gives
	$$
	\frac{1}{N}
	\sum_{i\in\mathcal V_N}
	\left[
	\varphi_{T,i}^{(N)}(\bar a;\alpha;\widehat\eta)
	-
	\varphi_{T,i}^{(N)}(\bar a;\alpha;\eta^\star)
	\right]
	=
	o_p(N^{-1/2}).
	$$
	The oracle decomposition in
	Theorem~5.1 gives
	$$
	\frac{1}{N}
	\sum_{i\in\mathcal V_N}
	\varphi_{T,i}^{(N)}(\bar a;\alpha;\eta^\star)
	-
	\Psi_T^{(N)}(\bar a;\alpha)
	=
	\frac{1}{N}
	\sum_{i\in\mathcal V_N}
	\xi_i^{(N)}.
	$$
	Substitution yields
	$$
	\widehat\Psi_T^{(N)}
	-
	\Psi_T^{(N)}(\bar a;\alpha)
	=
	\frac{1}{N}
	\sum_{i\in\mathcal V_N}
	\xi_i^{(N)}
	+
	o_p(N^{-1/2}).
	$$
	
	The oracle consistency in
	Theorem~5.1 gives
	$$
	\frac{1}{N}
	\sum_{i\in\mathcal V_N}
	\xi_i^{(N)}
	\xrightarrow{p}
	0.
	$$
	Since $o_p(N^{-1/2})=o_p(1)$, the asymptotic-linear expansion
	implies
	$$
	\widehat\Psi_T^{(N)}
	-
	\Psi_T^{(N)}(\bar a;\alpha)
	\xrightarrow{p}
	0.
	$$
	
	Multiplying the asymptotic-linear expansion by $\sqrt N$ gives
	$$
	\sqrt N
	\left[
	\widehat\Psi_T^{(N)}
	-
	\Psi_T^{(N)}(\bar a;\alpha)
	\right]
	=
	N^{-1/2}
	\sum_{i\in\mathcal V_N}
	\xi_i^{(N)}
	+
	o_p(1).
	$$
	Assumption~5.3(i) gives
	$\sigma_N^2\geq c_\sigma>0$ for all sufficiently large $N$, so that
	$\sigma_N^{-1}\leq c_\sigma^{-1/2}$. Division by $\sigma_N$ therefore
	preserves the $o_p(1)$ remainder:
	$$
	\frac{
		\sqrt N
		\left[
		\widehat\Psi_T^{(N)}
		-
		\Psi_T^{(N)}(\bar a;\alpha)
		\right]
	}{
		\sigma_N
	}
	=
	\frac{
		N^{-1/2}
		\sum_{i\in\mathcal V_N}
		\xi_i^{(N)}
	}{
		\sigma_N
	}
	+
	o_p(1).
	$$
	The oracle central limit theorem in
	Theorem~5.1 and Slutsky's theorem yield
	$$
	\frac{
		\sqrt N
		\left[
		\widehat\Psi_T^{(N)}
		-
		\Psi_T^{(N)}(\bar a;\alpha)
		\right]
	}{
		\sigma_N
	}
	\rightsquigarrow
	\mathcal N(0,1).
	$$
\end{proof}

\subsection{Proof of Theorem~5.3}
\label{app:graph-sandwich-proof}

\begin{proof}
	The proof first compares the fitted graph quadratic form with its
	oracle counterpart and then uses the nondegenerate oracle variance
	scale to establish ratio consistency and studentized asymptotic
	normality.
	
	Let
	$$
	\widetilde\sigma_N^2
	=
	\frac{1}{N}
	\sum_{i\in\mathcal V_N}
	\sum_{j\in D_N(i)}
	\xi_i^{(N)}\xi_j^{(N)}
	$$
	denote the oracle graph quadratic form. Since
	$\mathbb E_{P_0}[\xi_i^{(N)}]=0$, the covariance-neighborhood
	coverage in Assumption~5.5(i) and
	the variance-scale definition in (36)
	give
	$$
	\sigma_N^2
	=
	\frac{1}{N}
	\sum_{i\in\mathcal V_N}
	\sum_{j\in D_N(i)}
	\mathbb E_{P_0}
	\left[
	\xi_i^{(N)}\xi_j^{(N)}
	\right].
	$$
	Therefore,
	$$
	\widetilde\sigma_N^2-\sigma_N^2
	=
	\frac{1}{N}
	\sum_{i\in\mathcal V_N}
	\sum_{j\in D_N(i)}
	\left\{
	\xi_i^{(N)}\xi_j^{(N)}
	-
	\mathbb E_{P_0}
	\left[
	\xi_i^{(N)}\xi_j^{(N)}
	\right]
	\right\}.
	$$
	Assumption~5.5(ii) yields
	$$
	\widetilde\sigma_N^2-\sigma_N^2=o_p(1).
	$$
	
	Using the definitions of $\widehat\sigma_N^2$ and
	$\widetilde\sigma_N^2$, the fitted quadratic-form equivalence in
	Assumption~5.5(iii) gives
	$$
	\begin{aligned}
		\widehat\sigma_N^2-\widetilde\sigma_N^2
		&=
		\frac{1}{N}
		\sum_{i\in\mathcal V_N}
		\sum_{j\in D_N(i)}
		\left[
		\widehat\xi_i\widehat\xi_j
		-
		\xi_i^{(N)}\xi_j^{(N)}
		\right]
		\\
		&=
		o_p(1).
	\end{aligned}
	$$
	It follows that
	$$
	\widehat\sigma_N^2-\sigma_N^2
	=
	\left(
	\widehat\sigma_N^2-\widetilde\sigma_N^2
	\right)
	+
	\left(
	\widetilde\sigma_N^2-\sigma_N^2
	\right)
	=
	o_p(1).
	$$
	
	Assume now that the conditions of
	Theorem~5.2 also hold.
	These conditions include
	Assumption~5.3(i), so there exists
	$c_\sigma>0$ such that $\sigma_N^2\geq c_\sigma$ for all
	sufficiently large $N$. Hence
	$$
	\frac{\widehat\sigma_N^2}{\sigma_N^2}
	=
	1+
	\frac{
		\widehat\sigma_N^2-\sigma_N^2
	}{
		\sigma_N^2
	}
	\xrightarrow{p}
	1.
	$$
	Since $\sigma_N^2>0$ for all sufficiently large $N$,
	$$
	\begin{aligned}
		P_0
		\left(
		\widehat\sigma_N^2>0
		\right)
		&\geq
		P_0
		\left(
		\left|
		\frac{\widehat\sigma_N^2}{\sigma_N^2}-1
		\right|
		<
		\frac{1}{2}
		\right)
		\\
		&\longrightarrow
		1.
	\end{aligned}
	$$
	
	Let
	$\mathcal Q_N^{+}=\{\widehat\sigma_N^2>0\}$ and define
	$\widehat\sigma_N=(\widehat\sigma_N^2)^{1/2}$ on
	$\mathcal Q_N^{+}$.
	For the convergence argument, extend $\widehat\sigma_N$ to
	$(\mathcal Q_N^{+})^c$ by setting
	$\widehat\sigma_N=\sigma_N$ there.
	Define
	$$
	\mathfrak h(x)
	=
	\begin{cases}
		x^{1/2}, & x>0,\\
		1, & x\leq 0.
	\end{cases}
	$$
	The extended ratio then satisfies
	$$
	\frac{\widehat\sigma_N}{\sigma_N}
	=
	\mathfrak h
	\left(
	\frac{\widehat\sigma_N^2}{\sigma_N^2}
	\right).
	$$
	The function $\mathfrak h$ is continuous at $1$. Hence the continuous mapping
	theorem and
	$\widehat\sigma_N^2/\sigma_N^2\xrightarrow{p}1$ give
	$$
	\frac{\widehat\sigma_N}{\sigma_N}
	\xrightarrow{p}
	1.
	$$
	
	Theorem~5.2 gives the
	$\sigma_N$-normalized feasible central limit theorem
	$$
	\frac{
		\sqrt N
		\left[
		\widehat\Psi_T^{(N)}
		-
		\Psi_T^{(N)}(\bar a;\alpha)
		\right]
	}{
		\sigma_N
	}
	\rightsquigarrow
	\mathcal N(0,1).
	$$
	Since $\widehat\sigma_N/\sigma_N\xrightarrow{p}1$, Slutsky's
	theorem yields
	$$
	\frac{
		\sqrt N
		\left[
		\widehat\Psi_T^{(N)}
		-
		\Psi_T^{(N)}(\bar a;\alpha)
		\right]
	}{
		\widehat\sigma_N
	}
	\rightsquigarrow
	\mathcal N(0,1).
	$$
	The extended statistic agrees with the studentized statistic in
	Theorem~5.3 on $\mathcal Q_N^{+}$, whose probability tends to one.
\end{proof}

\subsection{Proof of Corollary~5.1}
\label{app:joint-effect-inference}

\begin{proof}
	The proof first transfers the Gaussian approximation and covariance
	consistency through the fixed contrast matrix $C$ and then standardizes
	each component of the resulting effect vector.
	
	Let
	$$
	\boldsymbol r_N
	=
	\sqrt N
	\left(
	\widehat{\boldsymbol\Psi}_T^{(N)}
	-
	\boldsymbol\Psi_T^{(N)}
	\right)
	-
	\boldsymbol Z_N.
	$$
	Assumption~5.6(i) gives
	$\|\boldsymbol r_N\|=o_p(1)$. The definitions of
	$\boldsymbol\Theta_T^{(N)}$ and
	$\widehat{\boldsymbol\Theta}_T^{(N)}$ therefore give
	$$
	\begin{aligned}
		\sqrt N
		\left(
		\widehat{\boldsymbol\Theta}_T^{(N)}
		-
		\boldsymbol\Theta_T^{(N)}
		\right)
		&=
		C
		\sqrt N
		\left(
		\widehat{\boldsymbol\Psi}_T^{(N)}
		-
		\boldsymbol\Psi_T^{(N)}
		\right)
		\\
		&=
		C\boldsymbol Z_N+C\boldsymbol r_N.
	\end{aligned}
	$$
	
	The fixed linear map $x\mapsto Cx$ sends
	$\mathcal N_3(0,\Sigma_{\Psi,N})$ to
	$\mathcal N_2(0,C\Sigma_{\Psi,N}C^\top)$. Let
	$$
	K_C
	=
	\max
	\left\{
	1,\|C\|_{\mathrm{op}}
	\right\}.
	$$
	The definition of bounded-Lipschitz distance gives
	$$
	\begin{aligned}
		&
		d_{\mathrm{BL}}
		\left\{
		\mathcal L(C\boldsymbol Z_N),
		\mathcal N_2
		\left(
		0,C\Sigma_{\Psi,N}C^\top
		\right)
		\right\}
		\\
		&\qquad\leq
		K_C
		d_{\mathrm{BL}}
		\left\{
		\mathcal L(\boldsymbol Z_N),
		\mathcal N_3(0,\Sigma_{\Psi,N})
		\right\}
		\longrightarrow
		0.
	\end{aligned}
	$$
	Moreover,
	$$
	\begin{aligned}
		&
		d_{\mathrm{BL}}
		\left\{
		\mathcal L(C\boldsymbol Z_N+C\boldsymbol r_N),
		\mathcal L(C\boldsymbol Z_N)
		\right\}
		\\
		&\qquad\leq
		\mathbb E_{P_0}
		\left[
		\min
		\left\{
		2,\|C\boldsymbol r_N\|
		\right\}
		\right]
		\longrightarrow
		0,
	\end{aligned}
	$$
	where the final convergence follows from
	$\|C\boldsymbol r_N\|=o_p(1)$ and boundedness of the integrand.
	Using
	$\Sigma_{\Theta,N}=C\Sigma_{\Psi,N}C^\top$ and the triangle
	inequality therefore gives
	$$
	d_{\mathrm{BL}}
	\left\{
	\mathcal L
	\left[
	\sqrt N
	\left(
	\widehat{\boldsymbol\Theta}_T^{(N)}
	-
	\boldsymbol\Theta_T^{(N)}
	\right)
	\right],
	\mathcal N_2(0,\Sigma_{\Theta,N})
	\right\}
	\longrightarrow
	0.
	$$
	
	By Assumption~5.6(ii)
	and (iii),
	$$
	\left\|
	\widehat\Sigma_{\Psi,N}
	-
	\Sigma_{\Psi,N}
	\right\|_{\mathrm{op}}
	=
	o_p(1).
	$$
	Using
	$\widehat\Sigma_{\Theta,N}=C\widehat\Sigma_{\Psi,N}C^\top$ and
	$\Sigma_{\Theta,N}=C\Sigma_{\Psi,N}C^\top$, with fixed $C$, yields
	$$
	\begin{aligned}
		\left\|
		\widehat\Sigma_{\Theta,N}
		-
		\Sigma_{\Theta,N}
		\right\|_{\mathrm{op}}
		&=
		\left\|
		C
		\left(
		\widehat\Sigma_{\Psi,N}
		-
		\Sigma_{\Psi,N}
		\right)
		C^\top
		\right\|_{\mathrm{op}}
		\\
		&\leq
		\|C\|_{\mathrm{op}}^2
		\left\|
		\widehat\Sigma_{\Psi,N}
		-
		\Sigma_{\Psi,N}
		\right\|_{\mathrm{op}}
		\\
		&=
		o_p(1).
	\end{aligned}
	$$
	
	Fix $\iota\in\{1,2\}$. The operator-norm consistency implies
	$$
	\left|
	(\widehat\Sigma_{\Theta,N})_{\iota\iota}
	-
	(\Sigma_{\Theta,N})_{\iota\iota}
	\right|
	=
	o_p(1).
	$$
	If
	$(\Sigma_{\Theta,N})_{\iota\iota}
	\geq c_{\Theta,\iota}>0$
	for all sufficiently large $N$, then
	$$
	\left|
	\frac{
		(\widehat\Sigma_{\Theta,N})_{\iota\iota}
	}{
		(\Sigma_{\Theta,N})_{\iota\iota}
	}
	-1
	\right|
	\leq
	\frac{
		\left|
		(\widehat\Sigma_{\Theta,N})_{\iota\iota}
		-
		(\Sigma_{\Theta,N})_{\iota\iota}
		\right|
	}{
		c_{\Theta,\iota}
	}
	=
	o_p(1).
	$$
	Since
	$(\Sigma_{\Theta,N})_{\iota\iota}>0$
	for all sufficiently large $N$,
	$$
	\begin{aligned}
		P_0
		\left\{
		(\widehat\Sigma_{\Theta,N})_{\iota\iota}>0
		\right\}
		&\geq
		P_0
		\left(
		\left|
		\frac{
			(\widehat\Sigma_{\Theta,N})_{\iota\iota}
		}{
			(\Sigma_{\Theta,N})_{\iota\iota}
		}
		-1
		\right|
		<
		\frac{1}{2}
		\right)
		\\
		&\longrightarrow
		1.
	\end{aligned}
	$$
	
	The coordinate projection and true diagonal standardization have
	uniformly bounded Lipschitz constants under the lower diagonal bound.
	Under
	$\mathcal N_2(0,\Sigma_{\Theta,N})$, the standardized
	$\iota$th coordinate has the standard normal distribution.
	Hence the Gaussian approximation for the effect vector gives
	$$
	\frac{
		\sqrt N
		\left(
		\widehat\Theta_{T,\iota}^{(N)}
		-
		\Theta_{T,\iota}^{(N)}
		\right)
	}{
		\left\{
		(\Sigma_{\Theta,N})_{\iota\iota}
		\right\}^{1/2}
	}
	\rightsquigarrow
	\mathcal N(0,1).
	$$
	
	Let
	$$
	\sigma_{\Theta,N,\iota}
	=
	\left\{
	(\Sigma_{\Theta,N})_{\iota\iota}
	\right\}^{1/2}
	$$
	and
	$$	
	\mathcal Q_{N,\iota}^{+}
	=
	\left\{
	(\widehat\Sigma_{\Theta,N})_{\iota\iota}>0
	\right\}.
	$$
	Define the extended estimated marginal standard deviation by
	$$
	\widehat\sigma_{\Theta,N,\iota}
	=
	\begin{cases}
		\left\{
		(\widehat\Sigma_{\Theta,N})_{\iota\iota}
		\right\}^{1/2},
		&
		\text{on }\mathcal Q_{N,\iota}^{+},
		\\[6pt]
		\sigma_{\Theta,N,\iota},
		&
		\text{on }(\mathcal Q_{N,\iota}^{+})^c.
	\end{cases}
	$$
	Also define
	$$
	\mathfrak h(x)
	=
	\begin{cases}
		x^{1/2}, & x>0,\\
		1, & x\leq0.
	\end{cases}
	$$
	The extended standard-deviation ratio satisfies
	$$
	\frac{
		\widehat\sigma_{\Theta,N,\iota}
	}{
		\sigma_{\Theta,N,\iota}
	}
	=
	\mathfrak h\left(
	\frac{
		(\widehat\Sigma_{\Theta,N})_{\iota\iota}
	}{
		(\Sigma_{\Theta,N})_{\iota\iota}
	}
	\right).
	$$
	The function $\mathfrak h$ is continuous at $1$. The continuous mapping theorem
	and the diagonal variance ratio therefore give
	$$
	\frac{
		\widehat\sigma_{\Theta,N,\iota}
	}{
		\sigma_{\Theta,N,\iota}
	}
	\xrightarrow{p}
	1.
	$$
	Slutsky's theorem yields
	$$
	\frac{
		\sqrt N
		\left(
		\widehat\Theta_{T,\iota}^{(N)}
		-
		\Theta_{T,\iota}^{(N)}
		\right)
	}{
		\widehat\sigma_{\Theta,N,\iota}
	}
	\rightsquigarrow
	\mathcal N(0,1).
	$$
	On $\mathcal Q_{N,\iota}^{+}$, the extended denominator
	$\widehat\sigma_{\Theta,N,\iota}$ equals
	$\{(\widehat\Sigma_{\Theta,N})_{\iota\iota}\}^{1/2}$.
	Since $P_0(\mathcal Q_{N,\iota}^{+})\to1$, the extended statistic agrees
	with the studentized statistic stated in
	Corollary~5.1 with probability tending to
	one. The argument applies separately to $\iota=1$ and $\iota=2$.
\end{proof}

\section{Additional technical conditions and target-subset extensions}
\label{app:technical-conditions}

\subsection{Sufficient conditions for dependency-graph Gaussian approximation}
\label{app:dependency-graph-clt-conditions}

The main text states the scalar oracle central limit condition and the
fixed-dimensional Gaussian approximation in high-level form. The first
proposition below gives a sufficient condition for the scalar result in
terms of the effective dependency neighborhoods, the moment bound on
the oracle contributions, and the oracle variance scale. The second
applies the same dependency-graph argument to fixed-dimensional linear
combinations of the three target-specific contribution arrays.

\begin{proposition}[Sufficient conditions for the oracle central limit condition]
	\label{prop:oracle-dependency-graph-clt}
	Suppose that
	Assumption~5.2(i)--(ii) and
	Assumption~5.3(i) hold. 
	Assume that, for some
	constant
	\[
	0\leq\delta_D<
	\frac{p-2}{2(p-1)},
	\]
	the maximum effective dependency-neighborhood size satisfies
	\[
	D_N^{\max}=O(N^{\delta_D}).
	\]
	Then
	\[
	\frac{
		N^{-1/2}
		\sum_{i\in\mathcal V_N}
		\xi_i^{(N)}
	}{
		\sigma_N
	}
	\rightsquigarrow
	\mathcal N(0,1).
	\]
	Consequently,
	Assumption~5.3(ii) holds.
\end{proposition}

\begin{proof}
	We truncate the centered oracle contributions, apply a bounded
	dependency-graph normal-approximation criterion to the truncated
	array, and then show that the discarded tail is negligible.
	For each $N$, construct an undirected graph $\mathfrak D_N$ on
	$\mathcal V_N$ by joining distinct units $i$ and $j$ whenever
	$j\in D_N(i)$. By the symmetry of the effective dependency
	neighborhoods, this relation is symmetric, and the maximum degree of
	$\mathfrak D_N$ is at most $D_N^{\max}-1$.
	Assumption~5.2(i) implies that
	$\mathfrak D_N$ is a dependency graph for
	$\{\xi_i^{(N)}:i\in\mathcal V_N\}$. Indeed, if disjoint sets
	$A,B\subseteq\mathcal V_N$ have no edge between them in
	$\mathfrak D_N$, then $A\cap D_N(B)=\varnothing$, and
	Assumption~5.2(i) gives independence of
	the corresponding sigma-fields.
	
	Choose a constant $\chi$ satisfying
	\[
	\frac{\delta_D}{p-2}
	<
	\chi
	<
	\frac12-\delta_D.
	\]
	Such a choice is possible because
	\[
	\frac{\delta_D}{p-2}
	<
	\frac12-\delta_D
	\quad\Longleftrightarrow\quad
	\delta_D
	<
	\frac{p-2}{2(p-1)}.
	\]
	Let $b_N=N^\chi$ and define the centered truncated contribution
	\[
	X_{N,i}
	=
	\xi_i^{(N)}
	\mathbbm{1}
	\left\{
	\left|
	\xi_i^{(N)}
	\right|
	\leq b_N
	\right\}
	-
	\mathbb E_{P_0}
	\left[
	\xi_i^{(N)}
	\mathbbm{1}
	\left\{
	\left|
	\xi_i^{(N)}
	\right|
	\leq b_N
	\right\}
	\right].
	\]
	Write
	\[
	\xi_{i,\mathrm{tail}}^{(N)}
	=
	\xi_i^{(N)}-X_{N,i}.
	\]
	Since
	$\mathbb E_{P_0}[\xi_i^{(N)}]=0$,
	\[
	\xi_{i,\mathrm{tail}}^{(N)}
	=
	\xi_i^{(N)}
	\mathbbm{1}
	\left\{
	\left|
	\xi_i^{(N)}
	\right|
	>
	b_N
	\right\}
	-
	\mathbb E_{P_0}
	\left[
	\xi_i^{(N)}
	\mathbbm{1}
	\left\{
	\left|
	\xi_i^{(N)}
	\right|
	>
	b_N
	\right\}
	\right].
	\]
	Both $\{X_{N,i}:i\in\mathcal V_N\}$ and
	$\{\xi_{i,\mathrm{tail}}^{(N)}:i\in\mathcal V_N\}$ have
	$\mathfrak D_N$ as a dependency graph because they are obtained from
	$\{\xi_i^{(N)}:i\in\mathcal V_N\}$ by coordinatewise measurable
	transformations.
	
	By Assumption~5.2(ii),
	\[
	\begin{aligned}
		\operatorname{Var}_{P_0}
		\left(
		\xi_{i,\mathrm{tail}}^{(N)}
		\right)
		&\leq
		\mathbb E_{P_0}
		\left[
		\left|\xi_i^{(N)}\right|^2
		\mathbbm{1}
		\left\{
		\left|\xi_i^{(N)}\right|>b_N
		\right\}
		\right]
		\\
		&\leq
		b_N^{2-p}
		\mathbb E_{P_0}
		\left[
		\left|\xi_i^{(N)}\right|^p
		\right]
		\leq
		C_\xi b_N^{2-p}.
	\end{aligned}
	\]
	Covariances vanish outside the dependency neighborhoods. Therefore,
	by the Cauchy--Schwarz inequality,
	\[
	\begin{aligned}
		\operatorname{Var}_{P_0}
		\left(
		\sum_{i\in\mathcal V_N}
		\xi_{i,\mathrm{tail}}^{(N)}
		\right)
		&=
		\sum_{i\in\mathcal V_N}
		\sum_{j\in D_N(i)}
		\operatorname{Cov}_{P_0}
		\left(
		\xi_{i,\mathrm{tail}}^{(N)},
		\xi_{j,\mathrm{tail}}^{(N)}
		\right)
		\\
		&\leq
		\sum_{i\in\mathcal V_N}
		\sum_{j\in D_N(i)}
		\left|
		\operatorname{Cov}_{P_0}
		\left(
		\xi_{i,\mathrm{tail}}^{(N)},
		\xi_{j,\mathrm{tail}}^{(N)}
		\right)
		\right|
		\\
		&\leq
		K_{\mathrm{tail}} N D_N^{\max}b_N^{2-p}
	\end{aligned}
	\]
	for a constant $K_{\mathrm{tail}}<\infty$ independent of $N$.
	
	Assumption~5.3(i) gives a uniform positive lower
	bound on $\sigma_N^2$. Hence
	\[
	\frac{
		\operatorname{Var}_{P_0}
		\left(
		\sum_{i\in\mathcal V_N}
		\xi_{i,\mathrm{tail}}^{(N)}
		\right)
	}{
		N\sigma_N^2
	}
	\leq
	\frac{K_{\mathrm{tail}}}{c_\sigma}
	D_N^{\max}b_N^{2-p}
	=
	O
	\left(
	N^{\delta_D-\chi(p-2)}
	\right)
	\longrightarrow0,
	\]
	where the convergence follows from
	$\chi>\delta_D/(p-2)$. Thus,
	\[
	\frac{
		\sum_{i\in\mathcal V_N}
		\xi_{i,\mathrm{tail}}^{(N)}
	}{
		\sqrt N\,\sigma_N
	}
	\xrightarrow{p}
	0.
	\]
	
	Let
	\[
	\mathcal X_N^{(b)}
	=
	\sum_{i\in\mathcal V_N}X_{N,i},
	\qquad
	\sigma_{N,b}^2
	=
	\operatorname{Var}_{P_0}
	\left(
	\mathcal X_N^{(b)}
	\right).
	\]
	The decomposition
	\[
	\sum_{i\in\mathcal V_N}\xi_i^{(N)}
	=
	\mathcal X_N^{(b)}
	+
	\sum_{i\in\mathcal V_N}
	\xi_{i,\mathrm{tail}}^{(N)}
	\]
	and the $L^2(P_0)$ triangle inequality give
	\[
	\left|
	\sigma_{N,b}-\sqrt N\,\sigma_N
	\right|
	\leq
	\left\{
	\operatorname{Var}_{P_0}
	\left(
	\sum_{i\in\mathcal V_N}
	\xi_{i,\mathrm{tail}}^{(N)}
	\right)
	\right\}^{1/2}
	=
	o(\sqrt N).
	\]
	The preceding bound and
	Assumption~5.3(i) yield
	\[
	\frac{\sigma_{N,b}}{\sqrt N\,\sigma_N}
	\longrightarrow1
	\qquad\text{and}\qquad
	\sigma_{N,b}\asymp\sqrt N.
	\]
	
	Moreover,
	\[
	|X_{N,i}|
	\leq
	2b_N
	\qquad
	P_0\text{-a.s.}
	\]
	The bounded dependency-graph normality criterion of
	\citet[Theorem~2]{Janson1988} states that a centered array with $N$
	summands, uniform bound $A_N$, dependency-graph maximum degree plus
	one bounded by $D_N^{\max}$, and total standard deviation
	$\sigma_{N,b}$ is asymptotically normal if, for some fixed integer
	$r_{\mathrm J}\geq3$,
	\[
	\left(
	\frac{N}{D_N^{\max}}
	\right)^{1/r_{\mathrm J}}
	\frac{
		D_N^{\max}A_N
	}{
		\sigma_{N,b}
	}
	\longrightarrow0.
	\]
	Here $A_N=2b_N$. Since $\sigma_{N,b}\asymp\sqrt N$ and
	$D_N^{\max}=O(N^{\delta_D})$,
	\[
	\begin{aligned}
		\left(
		\frac{N}{D_N^{\max}}
		\right)^{1/r_{\mathrm J}}
		\frac{
			D_N^{\max}A_N
		}{
			\sigma_{N,b}
		}
		&=
		N^{1/r_{\mathrm J}}
		\left(D_N^{\max}\right)^{1-1/r_{\mathrm J}}
		\frac{A_N}{\sigma_{N,b}}
		\\
		&=
		O
		\left(
		N^{(1-\delta_D)/r_{\mathrm J}
			+\delta_D+\chi-1/2}
		\right).
	\end{aligned}
	\]
	The inequality $\delta_D+\chi<1/2$ allows a fixed integer
	$r_{\mathrm J}$ to be chosen sufficiently large that
	\[
	\frac{1-\delta_D}{r_{\mathrm J}}
	+
	\delta_D+\chi-\frac12
	<0.
	\]
	The dependency-graph criterion therefore gives
	\[
	\frac{\mathcal X_N^{(b)}}{\sigma_{N,b}}
	\rightsquigarrow
	\mathcal N(0,1).
	\]
	
	Finally,
	\[
	\frac{
		N^{-1/2}
		\sum_{i\in\mathcal V_N}
		\xi_i^{(N)}
	}{
		\sigma_N
	}
	=
	\frac{\mathcal X_N^{(b)}}{\sigma_{N,b}}
	\frac{\sigma_{N,b}}{\sqrt N\,\sigma_N}
	+
	\frac{
		\sum_{i\in\mathcal V_N}
		\xi_{i,\mathrm{tail}}^{(N)}
	}{
		\sqrt N\,\sigma_N
	}.
	\]
	The second factor in the first term converges to one, and the final
	term converges to zero in probability. Slutsky's theorem yields
	\[
	\frac{
		N^{-1/2}
		\sum_{i\in\mathcal V_N}
		\xi_i^{(N)}
	}{
		\sigma_N
	}
	\rightsquigarrow
	\mathcal N(0,1),
	\]
	which is Assumption~5.3(ii).
\end{proof}

\begin{proposition}[Fixed-dimensional Gaussian approximation for the target-mean vector]
	\label{prop:fixed-dimensional-gaussian-approximation}
	For $\ell=1,2,3$, let
	$(\bar a_\ell,\alpha_\ell)$ be the three target interventions defined
	in Section~5.3, and let
	$\boldsymbol\xi_i^{(N)}$, $\boldsymbol Z_N$, and
	$\Sigma_{\Psi,N}$ be the vector oracle contribution, its root-$N$
	sum, and the corresponding covariance matrix defined in that section.
	
	Suppose that, for each $\ell$, the conditions of
	Corollary~3.1 and the
	target-specific analogue of
	Assumption~5.1 hold.
	Assume that $\eta_\ell^\star$ is nonrandom and satisfies the
	candidate-support condition in
	Section~4.2, that its kernels
	and recursive quantities are measurable, and that the required
	conditional expectations and oracle contribution terms are well
	defined and integrable.
	Suppose also that the target-specific analogue of
	Assumption~5.4(ii) holds.
	
	Assume further that the following conditions hold.
	
	\begin{enumerate}[label=(\roman*)]
		\item The graph on $\mathcal V_N$ that joins distinct units $i$ and
		$j$ whenever $j\in D_N^{\mathrm{vec}}(i)$ is a dependency graph for
		$\{\boldsymbol\xi_i^{(N)}:i\in\mathcal V_N\}$.
		
		\item There exist $p>4$ and $C_{\mathrm{vec}}<\infty$ such that
		\[
		\sup_{N\geq1}
		\max_{i\in\mathcal V_N}
		\mathbb E_{P_0}
		\left[
		\left\|
		\boldsymbol\xi_i^{(N)}
		\right\|_2^p
		\right]
		\leq
		C_{\mathrm{vec}}.
		\]
		
		\item There exist constants
		$0<c_\Psi<C_\Psi<\infty$ such that, for all sufficiently large $N$,
		\[
		c_\Psi
		\leq
		\lambda_{\min}(\Sigma_{\Psi,N})
		\leq
		\lambda_{\max}(\Sigma_{\Psi,N})
		\leq
		C_\Psi.
		\]
		
		\item For some
		\[
		0\leq\delta_D<
		\frac{p-2}{2(p-1)},
		\]
		the maximum vector dependency-neighborhood size satisfies
		\[
		D_N^{\mathrm{vec},\max}
		=
		\max_{i\in\mathcal V_N}
		\left|
		D_N^{\mathrm{vec}}(i)
		\right|
		=
		O(N^{\delta_D}).
		\]
	\end{enumerate}
	
	Then
	\[
	\sqrt N
	\left(
	\widehat{\boldsymbol\Psi}_T^{(N)}
	-
	\boldsymbol\Psi_T^{(N)}
	\right)
	=
	\boldsymbol Z_N+o_p(1),
	\]
	and
	\[
	d_{\mathrm{BL}}
	\left\{
	\mathcal L(\boldsymbol Z_N),
	\mathcal N_3(0,\Sigma_{\Psi,N})
	\right\}
	\longrightarrow0.
	\]
	Consequently,
	Assumption~5.6(i) holds.
\end{proposition}

\begin{proof}
	We first stack the three target-specific asymptotic-linear
	expansions. We then apply the scalar dependency-graph truncation
	argument to every fixed linear projection of the vector oracle array
	and use a subsequence Cram\'er--Wold argument to accommodate the
	$N$-dependent covariance matrices.
	
	Write
	$\widehat\Psi_{T,\ell}^{(N)}$ and
	$\Psi_{T,\ell}^{(N)}$ for the $\ell$th components of
	$\widehat{\boldsymbol\Psi}_T^{(N)}$ and
	$\boldsymbol\Psi_T^{(N)}$, respectively.
	For each $\ell=1,2,3$,
	Theorem~4.1, applied under the
	target-specific union-model and identification conditions, gives
	\[
	\mathbb E_{P_0}
	\left[
	\varphi_{T,i}^{(N)}
	\left(
	\bar a_\ell;
	\alpha_\ell;
	\eta_\ell^\star
	\right)
	\right]
	=
	\psi_{T,i}^{(N)}
	\left(
	\bar a_\ell;
	\alpha_\ell
	\right).
	\]
	Combining the resulting oracle-centered decomposition with the
	target-specific version of
	Assumption~5.4(ii) gives
	\[
	\sqrt N
	\left(
	\widehat\Psi_{T,\ell}^{(N)}
	-
	\Psi_{T,\ell}^{(N)}
	\right)
	=
	N^{-1/2}
	\sum_{i\in\mathcal V_N}
	\xi_{i\ell}^{(N)}
	+
	o_p(1),
	\qquad
	\ell=1,2,3.
	\]
	The target dimension is fixed, so stacking these three
	expansions gives
	\[
	\sqrt N
	\left(
	\widehat{\boldsymbol\Psi}_T^{(N)}
	-
	\boldsymbol\Psi_T^{(N)}
	\right)
	=
	N^{-1/2}
	\sum_{i\in\mathcal V_N}
	\boldsymbol\xi_i^{(N)}
	+
	o_p(1)
	=
	\boldsymbol Z_N+o_p(1).
	\]
	
	It remains to establish the Gaussian approximation for
	$\boldsymbol Z_N$. Fix a nonzero vector
	$c\in\mathbb R^3$ and define the centered scalar projection
	\[
	\xi_{i,c}^{(N)}
	=
	c^\top\boldsymbol\xi_i^{(N)}.
	\]
	Condition (i) implies that the same graph is a dependency graph for
	$\{\xi_{i,c}^{(N)}:i\in\mathcal V_N\}$. By condition (ii),
	\[
	\mathbb E_{P_0}
	\left[
	\left|
	\xi_{i,c}^{(N)}
	\right|^p
	\right]
	\leq
	\|c\|_2^p
	\mathbb E_{P_0}
	\left[
	\left\|
	\boldsymbol\xi_i^{(N)}
	\right\|_2^p
	\right]
	\leq
	C_{\mathrm{vec}}\|c\|_2^p.
	\]
	The variance scale of the projected root-$N$ sum is
	\[
	v_N^2(c)
	=
	\operatorname{Var}_{P_0}
	\left(
	N^{-1/2}
	\sum_{i\in\mathcal V_N}
	\xi_{i,c}^{(N)}
	\right)
	=
	c^\top\Sigma_{\Psi,N}c.
	\]
	For every fixed $c\neq0$, condition (iii) gives
	\[
	c_\Psi\|c\|_2^2
	\leq
	v_N^2(c)
	\leq
	C_\Psi\|c\|_2^2
	\]
	for all sufficiently large $N$.
	
	The truncation argument in the proof of
	Proposition~\ref{prop:oracle-dependency-graph-clt} uses only the
	dependency-graph property, the uniform $p$th-moment bound, the
	nondegenerate variance scale, and the growth rate of the maximum
	dependency-neighborhood size. Conditions (i)--(iv) therefore allow
	that argument to be applied to the scalar array
	$\{\xi_{i,c}^{(N)}:i\in\mathcal V_N\}$. Hence
	\[
	\frac{
		c^\top\boldsymbol Z_N
	}{
		\left(
		c^\top\Sigma_{\Psi,N}c
		\right)^{1/2}
	}
	\rightsquigarrow
	\mathcal N(0,1)
	\]
	for every fixed $c\neq0$.
	
	To accommodate covariance matrices that may vary with $N$, consider an
	arbitrary subsequence. Condition (iii) implies that this subsequence
	contains a further subsequence, still indexed by $N$, such that
	\[
	\Sigma_{\Psi,N}
	\longrightarrow
	\Sigma_{\Psi,\infty}
	\]
	for some positive-definite matrix
	$\Sigma_{\Psi,\infty}$. Along this further subsequence,
	\[
	c^\top\Sigma_{\Psi,N}c
	\longrightarrow
	c^\top\Sigma_{\Psi,\infty}c
	\]
	for every fixed $c\in\mathbb R^3$. The preceding standardized scalar
	convergence and Slutsky's theorem therefore give
	\[
	c^\top\boldsymbol Z_N
	\rightsquigarrow
	\mathcal N
	\left(
	0,
	c^\top\Sigma_{\Psi,\infty}c
	\right)
	\]
	for every fixed $c$. By the Cram\'er--Wold theorem,
	\[
	\boldsymbol Z_N
	\rightsquigarrow
	\mathcal N_3
	\left(
	0,
	\Sigma_{\Psi,\infty}
	\right)
	\]
	along this further subsequence.
	
	If
	$\boldsymbol Z_N^{\mathrm G}\sim
	\mathcal N_3(0,\Sigma_{\Psi,N})$,
	then covariance convergence also gives
	\[
	\boldsymbol Z_N^{\mathrm G}
	\rightsquigarrow
	\mathcal N_3
	\left(
	0,
	\Sigma_{\Psi,\infty}
	\right)
	\]
	along the same further subsequence. Since bounded-Lipschitz distance
	metrizes weak convergence on $\mathbb R^3$, the triangle inequality
	yields
	\[
	d_{\mathrm{BL}}
	\left\{
	\mathcal L(\boldsymbol Z_N),
	\mathcal N_3(0,\Sigma_{\Psi,N})
	\right\}
	\longrightarrow0
	\]
	along this further subsequence. Every subsequence contains a further
	subsequence with this property, so the convergence holds along
	the full sequence. This establishes the stated fixed-dimensional
	Gaussian approximation.
\end{proof}

\subsection{Sufficient conditions for graph quadratic-form stability}
\label{app:dependency-quadratic-lln}

This subsection gives a sufficient condition for the oracle
quadratic-form stability requirement in
Assumption~5.5(ii) and a vector
extension for
Assumption~5.6(ii). These
results support the corresponding high-level conditions and do not
alter the assumptions or conclusions of the main theorems. Let
$D_N(i)$ denote the scalar effective dependency neighborhood used in
Sections~5.1 and
5.2, and let $\xi_i^{(N)}$ be the centered
oracle contribution in (33).
Assumption~5.5(ii) requires
\[
\frac{1}{N}
\sum_{i\in\mathcal V_N}
\sum_{j\in D_N(i)}
\left[
\xi_i^{(N)}\xi_j^{(N)}
-
\mathbb E_{P_0}
\left\{
\xi_i^{(N)}\xi_j^{(N)}
\right\}
\right]
=
o_p(1).
\]

\begin{lemma}[A sufficient condition for the oracle graph quadratic-form law of large numbers]
	\label{lem:dependency-quadratic-lln}
	Let
	\[
	\mathcal J_N
	=
	\{(i,j):i\in\mathcal V_N,\ j\in D_N(i)\}
	\]
	be the set of ordered unit pairs within the dependency neighborhoods.
	Define
	\[
	\Xi_e^{(N)}
	=
	\xi_i^{(N)}\xi_j^{(N)}
	\]
	for $e=(i,j)\in\mathcal J_N$.
	Suppose that $\{\Xi_e^{(N)}:e\in\mathcal J_N\}$ admits a dependency
	graph with maximum degree $\Gamma_N$. Assume that there exists a
	constant $C_\Xi<\infty$ such that
	\[
	\sup_{N\geq1}
	\max_{e\in\mathcal J_N}
	\operatorname{Var}_{P_0}
	\left(
	\Xi_e^{(N)}
	\right)
	\leq C_\Xi,
	\]
	and
	\[
	\frac{|\mathcal J_N|(\Gamma_N+1)}{N^2}
	\longrightarrow0.
	\]
	Then Assumption~5.5(ii) holds.
\end{lemma}

\begin{proof}
	We bound the variance of the centered pair-product sum and apply
	Chebyshev's inequality. Define
	\[
	T_N^{\Xi}
	=
	\frac{1}{N}
	\sum_{e\in\mathcal J_N}
	\left\{
	\Xi_e^{(N)}
	-
	\mathbb E_{P_0}
	\left(
	\Xi_e^{(N)}
	\right)
	\right\}.
	\]
	Distinct nonadjacent vertices $e$ and $e'$ in the dependency graph
	index independent variables $\Xi_e^{(N)}$ and $\Xi_{e'}^{(N)}$, so
	their covariance is zero. The Cauchy--Schwarz inequality and the
	uniform variance bound give, for every remaining pair,
	\[
	\left|
	\operatorname{Cov}_{P_0}
	\left(
	\Xi_e^{(N)},\Xi_{e'}^{(N)}
	\right)
	\right|
	\leq
	\left\{
	\operatorname{Var}_{P_0}(\Xi_e^{(N)})
	\operatorname{Var}_{P_0}(\Xi_{e'}^{(N)})
	\right\}^{1/2}
	\leq C_\Xi.
	\]
	Each $e\in\mathcal J_N$ has at most $\Gamma_N$ neighbors. Including
	the diagonal term $e'=e$, at most
	$|\mathcal J_N|(\Gamma_N+1)$ terms in the covariance sum can be
	nonzero. Hence
	\[
	\begin{aligned}
		\operatorname{Var}_{P_0}(T_N^{\Xi})
		&=
		\frac{1}{N^2}
		\sum_{e\in\mathcal J_N}
		\sum_{e'\in\mathcal J_N}
		\operatorname{Cov}_{P_0}
		\left(
		\Xi_e^{(N)},\Xi_{e'}^{(N)}
		\right)
		\\
		&\leq
		\frac{C_\Xi|\mathcal J_N|(\Gamma_N+1)}{N^2}
		\longrightarrow0.
	\end{aligned}
	\]
	Chebyshev's inequality yields $T_N^{\Xi}=o_p(1)$. Substituting
	$\Xi_e^{(N)}=\xi_i^{(N)}\xi_j^{(N)}$ and
	$\mathcal J_N=\{(i,j):i\in\mathcal V_N,\ j\in D_N(i)\}$ gives
	Assumption~5.5(ii).
\end{proof}

The growth condition in
Lemma~\ref{lem:dependency-quadratic-lln} can be verified directly from
the scalar effective dependency neighborhoods. Write, for
$B\subseteq\mathcal V_N$,
\[
D_N(B)
=
\bigcup_{u\in B}D_N(u).
\]
Construct a graph on $\mathcal J_N$ by joining distinct ordered pairs
$e=(i,j)$ and $e'=(u,v)$ whenever
\[
\{u,v\}
\cap
D_N(\{i,j\})
\ne\varnothing.
\]
Symmetry of the neighborhoods $D_N(i)$ makes this adjacency relation
symmetric. To verify the dependency-graph property, let
$\mathcal P_1,\mathcal P_2\subseteq\mathcal J_N$ be disjoint
collections with no edge between them, and define
\[
\operatorname{vtx}(\mathcal P_a)
=
\bigcup_{(u,v)\in\mathcal P_a}\{u,v\},
\qquad
a=1,2.
\]
The absence of edges gives
\[
\operatorname{vtx}(\mathcal P_2)
\cap
D_N
\left(
\operatorname{vtx}(\mathcal P_1)
\right)
=
\varnothing.
\]
Assumption~5.2(i) therefore implies
independence of the sigma-fields generated by the oracle
contributions indexed by the two endpoint sets. The corresponding
collections of pair products are measurable with respect to these
sigma-fields and are consequently independent. Thus, the constructed
graph is a dependency graph for
$\{\Xi_e^{(N)}:e\in\mathcal J_N\}$.

A fixed pair $e=(i,j)$ satisfies
\[
|D_N(\{i,j\})|
\leq
2D_N^{\max}.
\]
At most $2(D_N^{\max})^2$ ordered pairs have their first coordinate
in this set, and symmetry gives the same bound for the second
coordinate. Thus, the pair-product dependency graph has maximum
degree at most
\[
4(D_N^{\max})^2.
\]

Assumption~5.2(ii) also gives the
uniform variance bound in the lemma. In fact,
\[
\begin{aligned}
	\operatorname{Var}_{P_0}(\Xi_e^{(N)})
	&\leq
	\mathbb E_{P_0}
	\left[
	\{\xi_i^{(N)}\}^2
	\{\xi_j^{(N)}\}^2
	\right]
	\\
	&\leq
	\left\{
	\mathbb E_{P_0}|\xi_i^{(N)}|^4
	\mathbb E_{P_0}|\xi_j^{(N)}|^4
	\right\}^{1/2}
	\leq K_{\Xi}
\end{aligned}
\]
for a constant $K_{\Xi}<\infty$, uniformly over
$N$ and $(i,j)\in\mathcal J_N$. Since
$|\mathcal J_N|\leq ND_N^{\max}$, the lemma's growth condition follows
from
\[
\frac{(D_N^{\max})^3}{N}
\longrightarrow0.
\]

\begin{corollary}[Graph-based covariance stability for the target-mean vector]
	\label{cor:vector-graph-covariance-stability}
	Suppose that condition (i) of
	Proposition~\ref{prop:fixed-dimensional-gaussian-approximation} holds
	for the symmetric vector dependency neighborhoods
	$D_N^{\mathrm{vec}}(i)$. Assume that, for some $p>4$ and
	$C_{\mathrm{vec}}<\infty$,
	\[
	\sup_{N\geq1}
	\max_{i\in\mathcal V_N}
	\max_{1\leq\ell\leq3}
	\mathbb E_{P_0}
	\left[
	|\xi_{i\ell}^{(N)}|^p
	\right]
	\leq
	C_{\mathrm{vec}}.
	\]
	Let
	\[
	D_N^{\mathrm{vec},\max}
	=
	\max_{i\in\mathcal V_N}
	|D_N^{\mathrm{vec}}(i)|.
	\]
	If
	\[
	\frac{
		\left(D_N^{\mathrm{vec},\max}\right)^3
	}{N}
	\longrightarrow0,
	\]
	then
	\[
	\left\|
	\widetilde\Sigma_{\Psi,N}
	-
	\Sigma_{\Psi,N}
	\right\|_{\mathrm{op}}
	=
	o_p(1).
	\]
	Consequently,
	Assumption~5.6(ii) holds.
\end{corollary}

\begin{proof}
	We apply the scalar pair-product variance bound to each of the nine
	entries of the target-mean covariance matrix. Let
	\[
	\mathcal J_N^{\mathrm{vec}}
	=
	\left\{
	(i,j):
	i\in\mathcal V_N,\
	j\in D_N^{\mathrm{vec}}(i)
	\right\}.
	\]
	Define, for each $\ell,r\in\{1,2,3\}$ and
	$e=(i,j)\in\mathcal J_N^{\mathrm{vec}}$,
	\[
	\Xi_{e,\ell r}^{(N)}
	=
	\xi_{i\ell}^{(N)}
	\xi_{jr}^{(N)}.
	\]
	Write, for $B\subseteq\mathcal V_N$,
	\[
	D_N^{\mathrm{vec}}(B)
	=
	\bigcup_{u\in B}D_N^{\mathrm{vec}}(u).
	\]
	
	Construct a graph on $\mathcal J_N^{\mathrm{vec}}$ by joining
	distinct ordered pairs $e=(i,j)$ and $e'=(u,v)$ whenever
	\[
	\{u,v\}
	\cap
	D_N^{\mathrm{vec}}(\{i,j\})
	\ne\varnothing.
	\]
	Symmetry of the vector dependency neighborhoods makes this adjacency
	relation symmetric. The endpoint-set argument used in the scalar
	construction shows that this is a dependency graph for
	$\{\Xi_{e,\ell r}^{(N)}:e\in\mathcal J_N^{\mathrm{vec}}\}$.
	Specifically, disjoint collections of ordered pairs with no edge
	between them have endpoint sets separated by the vector dependency
	neighborhoods. Condition (i) of
	Proposition~\ref{prop:fixed-dimensional-gaussian-approximation}
	therefore gives independence of the sigma-fields generated by the
	corresponding vector contributions, and the associated collections of
	pair products are consequently independent.
	
	A fixed pair $e=(i,j)$ satisfies
	\[
	\left|
	D_N^{\mathrm{vec}}(\{i,j\})
	\right|
	\leq
	2D_N^{\mathrm{vec},\max}.
	\]
	At most
	\[
	2\left(D_N^{\mathrm{vec},\max}\right)^2
	\]
	ordered pairs $(u,v)\in\mathcal J_N^{\mathrm{vec}}$ have their first
	coordinate in this set. Symmetry gives the same bound for ordered
	pairs whose second coordinate belongs to the set. Thus, the
	pair-product dependency graph has maximum degree at most
	\[
	4\left(D_N^{\mathrm{vec},\max}\right)^2.
	\]
	
	The uniform $p$th-moment bound, with $p>4$, implies a uniform
	fourth-moment bound. The Cauchy--Schwarz inequality therefore gives
	\[
	\begin{aligned}
		\mathbb E_{P_0}
		\left[
		\left\{
		\Xi_{e,\ell r}^{(N)}
		\right\}^2
		\right]
		&=
		\mathbb E_{P_0}
		\left[
		\{\xi_{i\ell}^{(N)}\}^2
		\{\xi_{jr}^{(N)}\}^2
		\right]
		\\
		&\leq
		\left\{
		\mathbb E_{P_0}
		|\xi_{i\ell}^{(N)}|^4
		\,
		\mathbb E_{P_0}
		|\xi_{jr}^{(N)}|^4
		\right\}^{1/2}
		\\
		&\leq K_{\Sigma}
	\end{aligned}
	\]
	uniformly over $N$, $i$, $j$, $\ell$, and $r$, where
	$K_{\Sigma}<\infty$ does not depend on these indices.
	
	Define, for each $\ell,r\in\{1,2,3\}$,
	\[
	V_{\ell r,N}^{\Sigma}
	=
	\frac{1}{N}
	\sum_{(i,j)\in\mathcal J_N^{\mathrm{vec}}}
	\left[
	\xi_{i\ell}^{(N)}
	\xi_{jr}^{(N)}
	-
	\mathbb E_{P_0}
	\left\{
	\xi_{i\ell}^{(N)}
	\xi_{jr}^{(N)}
	\right\}
	\right].
	\]
	Since $D_N^{\mathrm{vec},\max}\geq1$ and
	\[
	|\mathcal J_N^{\mathrm{vec}}|
	\leq
	N D_N^{\mathrm{vec},\max},
	\]
	the pair-product dependency graph and the uniform second-moment bound
	give
	\[
	\begin{aligned}
		\operatorname{Var}_{P_0}
		\left(
		V_{\ell r,N}^{\Sigma}
		\right)
		&\leq
		\frac{K_{\Sigma}}{N^2}
		|\mathcal J_N^{\mathrm{vec}}|
		\left\{
		4\left(D_N^{\mathrm{vec},\max}\right)^2+1
		\right\}
		\\
		&\leq
		5K_{\Sigma}
		\frac{
			\left(D_N^{\mathrm{vec},\max}\right)^3
		}{N}
		\longrightarrow0.
	\end{aligned}
	\]
	Chebyshev's inequality yields
	\[
	V_{\ell r,N}^{\Sigma}
	=
	o_p(1),
	\qquad
	\ell,r\in\{1,2,3\}.
	\]
	
	The vector dependency graph implies zero cross-covariances outside
	$D_N^{\mathrm{vec}}(i)$. Since each
	$\boldsymbol\xi_i^{(N)}$ is centered,
	\[
	\begin{aligned}
		\Sigma_{\Psi,N}
		&=
		\frac{1}{N}
		\sum_{i\in\mathcal V_N}
		\sum_{j\in\mathcal V_N}
		\mathbb E_{P_0}
		\left[
		\boldsymbol\xi_i^{(N)}
		\boldsymbol\xi_j^{(N)\top}
		\right]
		\\
		&=
		\frac{1}{N}
		\sum_{i\in\mathcal V_N}
		\sum_{j\in D_N^{\mathrm{vec}}(i)}
		\mathbb E_{P_0}
		\left[
		\boldsymbol\xi_i^{(N)}
		\boldsymbol\xi_j^{(N)\top}
		\right]
		\\
		&=
		\mathbb E_{P_0}
		\left[
		\widetilde\Sigma_{\Psi,N}
		\right].
	\end{aligned}
	\]
	The $(\ell,r)$ entry of
	$\widetilde\Sigma_{\Psi,N}-\Sigma_{\Psi,N}$ is
	$V_{\ell r,N}^{\Sigma}$ and is therefore $o_p(1)$. The fixed matrix
	dimension then gives
	\[
	\left\|
	\widetilde\Sigma_{\Psi,N}
	-
	\Sigma_{\Psi,N}
	\right\|_{\mathrm{op}}
	\leq
	\left\|
	\widetilde\Sigma_{\Psi,N}
	-
	\Sigma_{\Psi,N}
	\right\|_{\mathrm F}
	=
	o_p(1),
	\]
	which is
	Assumption~5.6(ii).
\end{proof}

The sufficient conditions above are conservative. The main text
retains the scalar and vector covariance-stability requirements in
high-level form so that the inference results are not tied to a
particular network sequence or a minimal dependency-graph
construction.

\subsection{Sufficient conditions for negligible nuisance-replacement error}
\label{app:oracle-equivalence-sufficient-conditions}

This subsection gives an abstract verification template for the
nuisance-replacement condition in
Assumption~5.4(ii). Fix a target mixed
intervention $(\bar a,\alpha)$, and use the contribution notation in
(28) and the reference sequence
$\eta^\star$ from Section~5.1.
Define the network-average nuisance-replacement error functional
\[
\mathcal B_N(\eta)
=
\frac{1}{N}
\sum_{i\in\mathcal V_N}
\left[
\varphi_{T,i}^{(N)}(\bar a;\alpha;\eta)
-
\varphi_{T,i}^{(N)}(\bar a;\alpha;\eta^\star)
\right].
\]
Assumption~5.4(ii) requires
\[
\mathcal B_N(\widehat\eta)
=
o_p(N^{-1/2}).
\]
The following lemma separates the local convergence needed for
Assumption~5.4(i) from the first-order and
remainder controls needed for
Assumption~5.4(ii).

\begin{lemma}[An expansion-based sufficient condition for oracle equivalence]
	\label{lem:oracle-equivalence-sufficient-condition}
	Suppose that there exists a positive deterministic sequence
	$\delta_N\to0$ such that, for
	\[
	\mathcal U_N(\eta^\star)
	=
	\left\{
	\eta:
	\|\eta-\eta^\star\|_{\mathcal H_N}
	\leq
	\delta_N
	\right\},
	\]
	we have
	\[
	P_0
	\left\{
	\widehat\eta\in\mathcal U_N(\eta^\star)
	\right\}
	\longrightarrow
	1.
	\]
	Assume that every $\eta\in\mathcal U_N(\eta^\star)$ satisfies the
	candidate-support condition in
	Section~4.2, and that the
	corresponding contributions and all displayed random quantities below
	are well defined, finite $P_0$-almost surely, and measurable.
	
	Assume further that, on a common event of $P_0$-probability one,
	$\mathcal B_N$ admits, simultaneously for every
	$\eta\in\mathcal U_N(\eta^\star)$, the expansion
	\[
	\mathcal B_N(\eta)
	=
	\dot{\mathcal B}_{N,\eta^\star}
	\left[
	\eta-\eta^\star
	\right]
	+
	\operatorname{Rem}_N(\eta,\eta^\star),
	\]
	where $\dot{\mathcal B}_{N,\eta^\star}$ is a possibly random
	first-order linear functional of the perturbation
	$\eta-\eta^\star$. Assume that the supremum over
	$\mathcal U_N(\eta^\star)$ displayed below is measurable. If
	\[
	\dot{\mathcal B}_{N,\eta^\star}
	\left[
	\widehat\eta-\eta^\star
	\right]
	=
	o_p(N^{-1/2})
	\]
	and
	\[
	\sup_{\eta\in\mathcal U_N(\eta^\star)}
	\left|
	\operatorname{Rem}_N(\eta,\eta^\star)
	\right|
	=
	o_p(N^{-1/2}),
	\]
	then Assumption~5.4(i) and
	Assumption~5.4(ii) hold.
\end{lemma}

\begin{proof}
	We first obtain local nuisance convergence from the shrinking
	neighborhood and then apply the expansion on the event that
	$\widehat\eta$ belongs to that neighborhood. Let
	\[
	E_N
	=
	\left\{
	\widehat\eta\in\mathcal U_N(\eta^\star)
	\right\}.
	\]
	Given any $\epsilon_{\mathrm{tol}}>0$, we have
	$\delta_N<\epsilon_{\mathrm{tol}}$ for all sufficiently large $N$. Hence
	\[
	P_0
	\left(
	\|\widehat\eta-\eta^\star\|_{\mathcal H_N}
	>
	\epsilon_{\mathrm{tol}}
	\right)
	\leq
	P_0(E_N^c)
	\longrightarrow0.
	\]
	Thus,
	\[
	\|\widehat\eta-\eta^\star\|_{\mathcal H_N}
	=
	o_p(1),
	\]
	which is Assumption~5.4(i).
	
	On $E_N$, the expansion of $\mathcal B_N$ at $\eta^\star$ gives
	\[
	\mathcal B_N(\widehat\eta)
	=
	\dot{\mathcal B}_{N,\eta^\star}
	\left[
	\widehat\eta-\eta^\star
	\right]
	+
	\operatorname{Rem}_N(\widehat\eta,\eta^\star).
	\]
	Therefore, on $E_N$,
	\[
	\left|
	\mathcal B_N(\widehat\eta)
	\right|
	\leq
	\left|
	\dot{\mathcal B}_{N,\eta^\star}
	\left[
	\widehat\eta-\eta^\star
	\right]
	\right|
	+
	\sup_{\eta\in\mathcal U_N(\eta^\star)}
	\left|
	\operatorname{Rem}_N(\eta,\eta^\star)
	\right|.
	\]
	Given any $\epsilon_{\mathrm{tol}}>0$,
	\[
	\begin{aligned}
		&P_0
		\left\{
		N^{1/2}
		\left|
		\mathcal B_N(\widehat\eta)
		\right|
		>
		\epsilon_{\mathrm{tol}}
		\right\}
		\\
		&\quad\leq
		P_0(E_N^c)
		\\
		&\qquad+
		P_0
		\Bigg[
		N^{1/2}
		\Bigg\{
		\left|
		\dot{\mathcal B}_{N,\eta^\star}
		\left[
		\widehat\eta-\eta^\star
		\right]
		\right|
		+
		\sup_{\eta\in\mathcal U_N(\eta^\star)}
		\left|
		\operatorname{Rem}_N(\eta,\eta^\star)
		\right|
		\Bigg\}
		>
		\epsilon_{\mathrm{tol}}
		\Bigg].
	\end{aligned}
	\]
	The first term converges to zero by
	$P_0(E_N)\to1$. The two rate conditions imply that the second term
	also converges to zero. Hence
	\[
	\mathcal B_N(\widehat\eta)
	=
	o_p(N^{-1/2}),
	\]
	which is Assumption~5.4(ii).
\end{proof}

The first-order term
\[
\dot{\mathcal B}_{N,\eta^\star}
[\widehat\eta-\eta^\star]
\]
must be negligible on the $N^{-1/2}$ scale for the reference sequence
and nuisance-fitting procedure under consideration. Nuisance
convergence in the norm $\|\cdot\|_{\mathcal H_N}$ is not sufficient
by itself. The required first-order control may follow from
orthogonality at the relevant reference sequence, estimating-equation
cancellation, additional influence-function corrections, or
sufficiently fast nuisance convergence. The remainder condition must
be verified at the same $N^{-1/2}$ scale.

\medskip
\noindent\textit{Finite-dimensional working models.}
Suppose that the nuisance functions are indexed by a fixed-dimensional
parameter $\theta\in\Theta\subseteq\mathbb R^d$, where $d$ does not
depend on $N$. Write $\eta=\eta_\theta$ and
$\eta^\star=\eta_{\theta^\star}$, and define
\[
\mathfrak B_N(\theta)
=
\mathcal B_N(\eta_\theta).
\]
By definition, $\mathfrak B_N(\theta^\star)=0$. The
candidate-support, measurability, and local-norm requirements in
Lemma~\ref{lem:oracle-equivalence-sufficient-condition} are assumed
to hold on the parameter neighborhoods considered below.

Suppose that there exists a positive deterministic sequence
$r_N\to0$ such that
\[
P_0
\left\{
\|\widehat\theta-\theta^\star\|
\leq
r_N
\right\}
\longrightarrow
1,
\]
and that, $P_0$-almost surely, $\mathfrak B_N$ is twice continuously
differentiable on an open set containing the parameter ball
\[
\left\{
\theta:
\|\theta-\theta^\star\|
\leq
r_N
\right\}.
\]
On the event in the preceding probability statement, a Taylor
expansion gives
\[
\begin{aligned}
	\mathfrak B_N(\widehat\theta)
	&=
	\left\{
	\nabla_\theta
	\mathfrak B_N(\theta^\star)
	\right\}^{\top}
	(\widehat\theta-\theta^\star)
	\\
	&\quad+
	\frac{1}{2}
	(\widehat\theta-\theta^\star)^\top
	\nabla_\theta^2
	\mathfrak B_N(\widetilde\theta)
	(\widehat\theta-\theta^\star),
\end{aligned}
\]
where $\widetilde\theta$ lies on the line segment joining
$\widehat\theta$ and $\theta^\star$. It is sufficient to verify
\[
\left\{
\nabla_\theta
\mathfrak B_N(\theta^\star)
\right\}^{\top}
(\widehat\theta-\theta^\star)
=
o_p(N^{-1/2})
\]
and
\[
\|\widehat\theta-\theta^\star\|^2
\sup_{\theta:
	\|\theta-\theta^\star\|\leq r_N}
\left\|
\nabla_\theta^2
\mathfrak B_N(\theta)
\right\|_{\mathrm{op}}
=
o_p(N^{-1/2}).
\]
If
\[
\|\widehat\theta-\theta^\star\|
=
O_p(N^{-1/2})
\]
and the displayed Hessian supremum is \(O_p(1)\), then the
second-order term is \(O_p(N^{-1})\). The first-order term must still
be shown to be \(o_p(N^{-1/2})\).

\begin{remark}[Remainders under the doubly robust structure]
	When both nuisance branches are correct and the required
	differentiability conditions hold, an AIPW expansion may have a
	vanishing first-order nuisance term and a second-order remainder
	involving products of outcome-recursion and exposure-mechanism errors.
	At a reference sequence for which only one nuisance branch is correct,
	first-order orthogonality must be checked for the relevant nuisance
	directions and does not follow from the union-model mean identity
	alone.
	
	Suppose that the local nuisance norm admits componentwise restrictions,
	denoted by
	\[
	\|\cdot\|_{m,N}
	\qquad\text{and}\qquad
	\|\cdot\|_{\pi,N},
	\]
	for the outcome-recursion and exposure-mechanism components,
	respectively. If, up to a constant, the absolute remainder is bounded
	by
	\[
	\|\widehat m-m^\star\|_{m,N}
	\|\widehat\pi-\pi^\star\|_{\pi,N}
	+
	\|\widehat m-m^\star\|_{m,N}^2
	+
	\|\widehat\pi-\pi^\star\|_{\pi,N}^2,
	\]
	then the second-order remainder condition holds whenever the
	corresponding product and squared terms are all
	$o_p(N^{-1/2})$. The exact remainder bound depends on the local
	exposure weights, the working-history dimension, and the
	nuisance-fitting method.
\end{remark}

\begin{remark}[Flexible nuisance-function estimation]
	When $\widehat m$ or $\widehat\pi$ is estimated by flexible learning
	methods, verification of the first-order and remainder conditions may
	require additional stability controls, such as sample-splitting or
	cross-fitting schemes that preserve the required dependence controls,
	or empirical-process arguments adapted to fixed-network dependence.
	The main text keeps Assumption~5.4 in
	high-level form to separate the inferential results from any
	particular nuisance-fitting method.
\end{remark}

\subsection{Extension to pre-specified target subsets}
\label{app:subset-target-modification}

Consistent with Section~2.1, let
$\mathcal I_N\subseteq\mathcal V_N$ be a nonempty subset whose
membership is determined by a pre-specified rule based only on the
fixed network $G_N$. Subsets whose membership depends on information
beyond $G_N$, including baseline covariates, longitudinal
measurements, or fitted nuisance quantities, require separate
conditional target definitions and selection assumptions and are not
covered by the modifications below.

Fix a target mixed intervention $(\bar a,\alpha)$. For each $N$, write
$\eta^\star=\eta_N^\star$. The subset target and the corresponding
localized AIPW estimator are
$$
\begin{aligned}
	\Psi_{T,\mathcal I}^{(N)}(\bar a;\alpha)
	&=
	\frac{1}{|\mathcal I_N|}
	\sum_{i\in\mathcal I_N}
	\psi_{T,i}^{(N)}(\bar a;\alpha),
	\\
	\widehat\Psi_{T,\mathcal I,\mathrm{AIPW}}^{(N)}(\bar a;\alpha)
	&=
	\frac{1}{|\mathcal I_N|}
	\sum_{i\in\mathcal I_N}
	\varphi_{T,i}^{(N)}(\bar a;\alpha;\widehat\eta).
\end{aligned}
$$
The unit-level identification, recursive representation, and AIPW
mean identities remain unchanged for units in $\mathcal I_N$. In
particular, under the conditions of
Theorem~4.1 restricted to
$i\in\mathcal I_N$,
$$
\mathbb E_{P_0}
\left[
\varphi_{T,i}^{(N)}(\bar a;\alpha;\eta)
\right]
=
\psi_{T,i}^{(N)}(\bar a;\alpha),
\qquad
i\in\mathcal I_N,
$$
whenever one of the two complete nuisance branches in
Theorem~4.1 holds over the full
longitudinal sequence for every unit in $\mathcal I_N$. Averaging this
unit-level identity over $\mathcal I_N$ gives the subset mean
identity.

For the oracle and feasible inference statements below, assume that
the identification, support, measurability, and integrability
conditions of Theorem~4.1 hold for every
$i\in\mathcal I_N$, and that one of its two complete nuisance branches
holds at $\eta^\star$ over $t=0,\ldots,T$ and
$i\in\mathcal I_N$.

Subset inference uses $|\mathcal I_N|$ as the normalization. Assume
$|\mathcal I_N|\to\infty$ along the fixed-network sequence, and retain
the centered oracle contributions $\xi_i^{(N)}$ defined in
(33). Define the subset oracle
variance scale by
$$
\sigma_{\mathcal I,N}^2
=
\operatorname{Var}_{P_0}
\left(
|\mathcal I_N|^{-1/2}
\sum_{i\in\mathcal I_N}
\xi_i^{(N)}
\right).
$$
The unit-level mean identities above, applied at $\eta=\eta^\star$,
imply the exact oracle decomposition
$$
\frac{1}{|\mathcal I_N|}
\sum_{i\in\mathcal I_N}
\varphi_{T,i}^{(N)}(\bar a;\alpha;\eta^\star)
-
\Psi_{T,\mathcal I}^{(N)}(\bar a;\alpha)
=
\frac{1}{|\mathcal I_N|}
\sum_{i\in\mathcal I_N}
\xi_i^{(N)}.
$$
Suppose that the subset analogue of the nuisance-replacement
condition holds:
$$
\frac{1}{|\mathcal I_N|}
\sum_{i\in\mathcal I_N}
\left[
\varphi_{T,i}^{(N)}(\bar a;\alpha;\widehat\eta)
-
\varphi_{T,i}^{(N)}(\bar a;\alpha;\eta^\star)
\right]
=
o_p(|\mathcal I_N|^{-1/2}).
$$
It follows that
$$
\widehat\Psi_{T,\mathcal I,\mathrm{AIPW}}^{(N)}(\bar a;\alpha)
-
\Psi_{T,\mathcal I}^{(N)}(\bar a;\alpha)
=
\frac{1}{|\mathcal I_N|}
\sum_{i\in\mathcal I_N}
\xi_i^{(N)}
+
o_p(|\mathcal I_N|^{-1/2}).
$$
Assume further that there exist constants
$0<c_{\mathcal I}<C_{\mathcal I}<\infty$ such that
$$
c_{\mathcal I}
\leq
\sigma_{\mathcal I,N}^2
\leq
C_{\mathcal I}
$$
for all sufficiently large $N$, and that the subset oracle central
limit condition holds:
$$
\frac{
	|\mathcal I_N|^{-1/2}
	\sum_{i\in\mathcal I_N}
	\xi_i^{(N)}
}{
	\sigma_{\mathcal I,N}
}
\rightsquigarrow
\mathcal N(0,1),
\qquad
\sigma_{\mathcal I,N}
=
(\sigma_{\mathcal I,N}^2)^{1/2}.
$$
Since $\mathbb E_{P_0}[\xi_i^{(N)}]=0$,
$$
\operatorname{Var}_{P_0}
\left(
\frac{1}{|\mathcal I_N|}
\sum_{i\in\mathcal I_N}
\xi_i^{(N)}
\right)
=
\frac{\sigma_{\mathcal I,N}^2}{|\mathcal I_N|}
\leq
\frac{C_{\mathcal I}}{|\mathcal I_N|}
\longrightarrow0.
$$
Chebyshev's inequality and the feasible expansion therefore give
$$
\widehat\Psi_{T,\mathcal I,\mathrm{AIPW}}^{(N)}(\bar a;\alpha)
-
\Psi_{T,\mathcal I}^{(N)}(\bar a;\alpha)
\xrightarrow{p}0.
$$
The subset oracle central limit condition, the lower variance bound,
and the feasible expansion also give
$$
\frac{
	|\mathcal I_N|^{1/2}
	\left\{
	\widehat\Psi_{T,\mathcal I,\mathrm{AIPW}}^{(N)}(\bar a;\alpha)
	-
	\Psi_{T,\mathcal I}^{(N)}(\bar a;\alpha)
	\right\}
}{
	\sigma_{\mathcal I,N}
}
\rightsquigarrow
\mathcal N(0,1).
$$

Graph-based variance estimation on the subset uses the
sample-centered fitted contributions
$$
\widehat\xi_{\mathcal I,i}
=
\varphi_{T,i}^{(N)}(\bar a;\alpha;\widehat\eta)
-
\widehat\Psi_{T,\mathcal I,\mathrm{AIPW}}^{(N)}(\bar a;\alpha),
\qquad
i\in\mathcal I_N.
$$
The graph-based sandwich estimator of $\sigma_{\mathcal I,N}^2$ is
$$
\widehat\sigma_{\mathcal I,N}^2
=
\frac{1}{|\mathcal I_N|}
\sum_{i\in\mathcal I_N}
\sum_{j\in D_N(i)\cap\mathcal I_N}
\widehat\xi_{\mathcal I,i}\widehat\xi_{\mathcal I,j}.
$$
The pair sums are restricted to units in $\mathcal I_N$, while the
neighborhoods $D_N(i)$ continue to cover covariances of the oracle
contributions under the full observed process. Suppose that the
following subset conditions hold:
\begin{enumerate}[label=(\roman*)]
	\item for every $i,j\in\mathcal I_N$,
	$$
	\operatorname{Cov}_{P_0}
	\left(
	\xi_i^{(N)},\xi_j^{(N)}
	\right)
	\neq0
	\quad\Longrightarrow\quad
	j\in D_N(i);
	$$
	
	\item
	$$
	\frac{1}{|\mathcal I_N|}
	\sum_{i\in\mathcal I_N}
	\sum_{j\in D_N(i)\cap\mathcal I_N}
	\left[
	\xi_i^{(N)}\xi_j^{(N)}
	-
	\mathbb E_{P_0}
	\left\{
	\xi_i^{(N)}\xi_j^{(N)}
	\right\}
	\right]
	=
	o_p(1);
	$$
	
	\item
	$$
	\frac{1}{|\mathcal I_N|}
	\sum_{i\in\mathcal I_N}
	\sum_{j\in D_N(i)\cap\mathcal I_N}
	\left[
	\widehat\xi_{\mathcal I,i}
	\widehat\xi_{\mathcal I,j}
	-
	\xi_i^{(N)}\xi_j^{(N)}
	\right]
	=
	o_p(1).
	$$
\end{enumerate}
Condition (iii) accounts for both nuisance replacement and the
difference between subset sample centering and unit-specific oracle
centering. 
The same quadratic-form decomposition used in the proof of
Theorem~5.3 then gives
$$
\widehat\sigma_{\mathcal I,N}^2
-
\sigma_{\mathcal I,N}^2
\xrightarrow{p}
0.
$$
The lower variance bound gives
$$
\frac{
	\widehat\sigma_{\mathcal I,N}^2
}{
	\sigma_{\mathcal I,N}^2
}
\xrightarrow{p}
1,
\qquad
P_0
\left(
\widehat\sigma_{\mathcal I,N}^2>0
\right)
\longrightarrow
1.
$$
On the event $\widehat\sigma_{\mathcal I,N}^2>0$, define
$$
\widehat\sigma_{\mathcal I,N}
=
(\widehat\sigma_{\mathcal I,N}^2)^{1/2}.
$$
For the convergence statement below, extend
$\widehat\sigma_{\mathcal I,N}$ to the complementary event by setting
$\widehat\sigma_{\mathcal I,N}=\sigma_{\mathcal I,N}$ there. This
extension is asymptotically immaterial because
$P_0(\widehat\sigma_{\mathcal I,N}^2>0)\to1$. Slutsky's theorem then
gives
$$
\frac{
	|\mathcal I_N|^{1/2}
	\left\{
	\widehat\Psi_{T,\mathcal I,\mathrm{AIPW}}^{(N)}(\bar a;\alpha)
	-
	\Psi_{T,\mathcal I}^{(N)}(\bar a;\alpha)
	\right\}
}{
	\widehat\sigma_{\mathcal I,N}
}
\rightsquigarrow
\mathcal N(0,1).
$$

Subset direct and spillover effects are obtained by replacing each
network target mean in (5) and
(6) with the corresponding subset target mean
$\Psi_{T,\mathcal I}^{(N)}$. Let
$\boldsymbol\Psi_{T,\mathcal I}^{(N)}$ and
$\widehat{\boldsymbol\Psi}_{T,\mathcal I}^{(N)}$ denote the resulting
three-dimensional vectors of subset target means and estimators.
Using the target-specific vector contributions defined in
Section~5.3, set
$$
\begin{aligned}
	\widehat{\boldsymbol\Psi}_{T,\mathcal I}^{(N)}
	&=
	\frac{1}{|\mathcal I_N|}
	\sum_{i\in\mathcal I_N}
	\widehat{\boldsymbol\varphi}_i,
	\\
	\widehat{\boldsymbol\xi}_{\mathcal I,i}
	&=
	\widehat{\boldsymbol\varphi}_i
	-
	\widehat{\boldsymbol\Psi}_{T,\mathcal I}^{(N)},
	\\
	\boldsymbol Z_{\mathcal I,N}
	&=
	|\mathcal I_N|^{-1/2}
	\sum_{i\in\mathcal I_N}
	\boldsymbol\xi_i^{(N)},
	\\
	\Sigma_{\Psi,\mathcal I,N}
	&=
	\operatorname{Var}_{P_0}
	\left(
	\boldsymbol Z_{\mathcal I,N}
	\right),
	\\
	\widetilde\Sigma_{\Psi,\mathcal I,N}
	&=
	\frac{1}{|\mathcal I_N|}
	\sum_{i\in\mathcal I_N}
	\sum_{j\in D_N^{\mathrm{vec}}(i)\cap\mathcal I_N}
	\boldsymbol\xi_i^{(N)}
	\boldsymbol\xi_j^{(N)\top},
	\\
	\widehat\Sigma_{\Psi,\mathcal I,N}
	&=
	\frac{1}{|\mathcal I_N|}
	\sum_{i\in\mathcal I_N}
	\sum_{j\in D_N^{\mathrm{vec}}(i)\cap\mathcal I_N}
	\widehat{\boldsymbol\xi}_{\mathcal I,i}
	\widehat{\boldsymbol\xi}_{\mathcal I,j}^{\top}.
\end{aligned}
$$
Define
$$
\boldsymbol\Theta_{T,\mathcal I}^{(N)}
=
C\boldsymbol\Psi_{T,\mathcal I}^{(N)},
\qquad
\widehat{\boldsymbol\Theta}_{T,\mathcal I}^{(N)}
=
C\widehat{\boldsymbol\Psi}_{T,\mathcal I}^{(N)},
$$
and
$$
\Sigma_{\Theta,\mathcal I,N}
=
C\Sigma_{\Psi,\mathcal I,N}C^\top,
\qquad
\widehat\Sigma_{\Theta,\mathcal I,N}
=
C\widehat\Sigma_{\Psi,\mathcal I,N}C^\top.
$$
Under the subset analogue of
Assumption~5.6, the quantities
defined above satisfy
$$
\left\|
\widehat\Sigma_{\Psi,\mathcal I,N}
-
\Sigma_{\Psi,\mathcal I,N}
\right\|_{\mathrm{op}}
=
o_p(1).
$$
The fixed contrast matrix therefore gives
$$
\left\|
\widehat\Sigma_{\Theta,\mathcal I,N}
-
\Sigma_{\Theta,\mathcal I,N}
\right\|_{\mathrm{op}}
=
o_p(1).
$$
Suppose further that, for each component
$\iota\in\{1,2\}$ under consideration, there exists
$c_{\Theta,\mathcal I,\iota}>0$ such that
$$
(\Sigma_{\Theta,\mathcal I,N})_{\iota\iota}
\geq
c_{\Theta,\mathcal I,\iota}
$$
for all sufficiently large $N$. Then
$$
\frac{
	(\widehat\Sigma_{\Theta,\mathcal I,N})_{\iota\iota}
}{
	(\Sigma_{\Theta,\mathcal I,N})_{\iota\iota}
}
\xrightarrow{p}
1,
\qquad
P_0
\left\{
(\widehat\Sigma_{\Theta,\mathcal I,N})_{\iota\iota}>0
\right\}
\longrightarrow1.
$$
Let
$$
\mathcal Q_{\mathcal I,N,\iota}^{+}
=
\left\{
(\widehat\Sigma_{\Theta,\mathcal I,N})_{\iota\iota}>0
\right\}.
$$
On $\mathcal Q_{\mathcal I,N,\iota}^{+}$, define
$$
\widehat\sigma_{\Theta,\mathcal I,N,\iota}
=
\left\{
(\widehat\Sigma_{\Theta,\mathcal I,N})_{\iota\iota}
\right\}^{1/2}.
$$
For the convergence argument, extend this quantity to
$(\mathcal Q_{\mathcal I,N,\iota}^{+})^c$ by setting
$$
\widehat\sigma_{\Theta,\mathcal I,N,\iota}
=
\left\{
(\Sigma_{\Theta,\mathcal I,N})_{\iota\iota}
\right\}^{1/2}
$$
there. The subset Gaussian approximation and Slutsky's theorem then
give
$$
\frac{
	|\mathcal I_N|^{1/2}
	\left(
	\widehat\Theta_{T,\mathcal I,\iota}^{(N)}
	-
	\Theta_{T,\mathcal I,\iota}^{(N)}
	\right)
}{
	\widehat\sigma_{\Theta,\mathcal I,N,\iota}
}
\rightsquigarrow
\mathcal N(0,1).
$$
On $\mathcal Q_{\mathcal I,N,\iota}^{+}$, the extended denominator equals
$\{(\widehat\Sigma_{\Theta,\mathcal I,N})_{\iota\iota}\}^{1/2}$.
Since
$P_0(\mathcal Q_{\mathcal I,N,\iota}^{+})\to1$, this statistic agrees
with the stated studentized statistic with probability tending to
one. Thus, the first and second components yield the corresponding
marginal inference for the subset direct and spillover effects,
respectively.

\section{Supplementary simulation details and results}
\label{app:supplementary-simulations}

This appendix supplements the simulation study in Section~6 of the
main text with theoretical details and additional results for the ring
design, as well as simulations under the torus and sparse stochastic
block model designs.
The alternative-network simulations assess whether the qualitative
patterns from the ring design persist under regular and heterogeneous
network structures and are not intended to isolate the effect of
network topology alone.

\subsection{Ring network design}
\label{app:ring-truncation-sensitivity}

\noindent\textbf{Mean identification and double robustness.}
Fix a focal unit $i$ and a target mixed intervention $(\bar a,\alpha)$,
and write $P^\star=P^{\,i,\bar a,\alpha}$.
The local exposure records the focal treatment and the number of
treated neighbors, whereas the subsequent working history retains
their individual treatment values.
Conditional on the current working history and exposure state, the
distribution of the individual neighboring treatments may differ
between the observed and target mechanisms.
Nevertheless, the structural equations in Section~6.1 of the main
text permit mean identification without invoking Assumption~3.4.

Write $H_{t,i}=H_{t,i}^{\mathrm{sim}}$ throughout.
Under the observed mechanism, treatments are conditionally independent
across units given the complete pre-assignment history, and the
treatment probabilities for the focal unit and its neighbors depend
only on variables contained in $H_{t,i}$.
It follows that
$$
P_0(S_{t,i}=s\mid\mathcal G_{t,i})
=
\pi_{0,t,i}(s\mid H_{t,i}).
$$
The Bernoulli treatment probabilities lie strictly between zero and
one, ensuring positive observed probabilities for all six local
exposure states.
Under the target mechanism, the conditional exposure distribution
$q_{t,i}^{\bar a,\alpha}$ is independent of the working history.

Write $X_{t,i}=(L_{t,i},Y_{t-1,i})$.
By the structural equations and the independence of the innovations,
the conditional distribution of $X_{t+1,i}$ for $t<T$ and the
terminal conditional mean of $Y_{T,i}$, given the complete
pre-assignment history and current treatment vector, depend only on
$(X_{t,i},S_{t,i})$ and are invariant between the observed and
target mechanisms.
Backward induction in the recursion of Section~4.1 therefore gives
$m_{0,t,i}(h,s)$ and $Q_{t,i}^{m_0}(h)$ that depend on $h$ only
through $X_{t,i}$, with
$$
\mathbb E_{P_0}
[R_{t+1,i}^{m_0}\mid\mathcal G_{t,i},S_{t,i}]
=
m_{0,t,i}(H_{t,i},S_{t,i}).
$$
In particular, the linear outcome and covariate evolution equations
and the history-independent target averaging imply that
$Q_{t,i}^{m_0}$ is affine in $X_{t,i}$ at each time and that
$m_{0,t,i}$ has the outcome-side regression form specified in
Section~6.1.
The same recursion evaluates the terminal mean under $P^\star$.
Since the baseline distribution is common to both mechanisms,
$$
\psi_{T,i}^{(N)}(\bar a;\alpha)
=
\mathbb E_{P^\star}[R_{0,i}^{m_0}]
=
\mathbb E_{P_0}[R_{0,i}^{m_0}].
$$

For the weighted representation, write
$W_{t,i}=\bar W_{t,i}^{\bar a,\alpha}(\pi_0)$ and set $W_{-1,i}=1$.
Observed sequential compatibility and full local exposure support
give, for any candidate outcome regression collection $m$ satisfying
the required integrability conditions,
$$
\begin{aligned}
	\mathbb E_{P_0}
	[W_{t,i}m_{t,i}(H_{t,i},S_{t,i})]
	&=
	\mathbb E_{P_0}
	[W_{t-1,i}R_{t,i}^{m}].
\end{aligned}
$$
Combining this identity with recursive mean reduction for $m_0$
yields
$$
\mathbb E_{P_0}[W_{t,i}R_{t+1,i}^{m_0}]
=
\mathbb E_{P_0}[W_{t-1,i}R_{t,i}^{m_0}].
$$
Iterating over $t=T,\ldots,0$, with $R_{T+1,i}^{m_0}=Y_{T,i}$,
gives
$$
\mathbb E_{P_0}[W_{T,i}Y_{T,i}]
=
\mathbb E_{P_0}[R_{0,i}^{m_0}]
=
\psi_{T,i}^{(N)}(\bar a;\alpha).
$$

These representations also yield the population-level double
robustness identities under the baseline ring design.
For a fixed candidate nuisance collection $\eta=(m,\pi)$ satisfying
the support, measurability, and integrability conditions of
Section~4, recursive mean reduction makes the expected weighted
residual augmentation vanish when $m=m_0$.
When $\pi=\pi_0$, the preceding weighted identity gives the
telescoping cancellation of Section~4.2, leaving the terminal
weighted mean.
Consequently, under either nuisance-correctness condition,
$$
\mathbb E_{P_0}
[\varphi_{T,i}^{(N)}(\bar a;\alpha;\eta)]
=
\psi_{T,i}^{(N)}(\bar a;\alpha).
$$
Averaging over $i\in\mathcal V_N$ gives the corresponding identity
for the fixed-network target mean.

\medskip
\noindent\textbf{Additional truncation results.}
The baseline and limited-positivity designs differ only in the
coefficients of the observed treatment-assignment model.
Table~\ref{tab:ring-truncation-assignment} gives the two parameter
settings.
All other components of the ring-network data-generating process are
unchanged from Section~6.1 of the main text.

\begin{table}[htbp]
	\centering
	\caption{Observed treatment-assignment coefficients for the baseline
		and limited-positivity ring designs}
	\label{tab:ring-truncation-assignment}
	\small
	\begin{tabular}{lcccccc}
		\toprule
		Design
		& $\gamma_{00}$
		& $\gamma_{01}$
		& $\gamma_{02}$
		& $\gamma_L$
		& $\gamma_A$
		& $\gamma_Y$ \\
		\midrule
		Baseline
		& 0
		& 0
		& 0
		& 0.20
		& 0.10
		& 0.05 \\
		Limited positivity
		& -1.10
		& -1.00
		& -1.00
		& 0.65
		& 0.45
		& 0.25 \\
		\bottomrule
	\end{tabular}
\end{table}

For the truncation comparison, the None, Mild, and Strong settings use
$\varepsilon=10^{-12}$, $10^{-2}$, and $2\times10^{-2}$,
respectively.
The truncation-and-renormalization rule is applied to the fitted local
exposure probabilities used to construct the estimated cumulative
weights, whereas the numerical floor used during nuisance-model
fitting remains $10^{-12}$ in all three settings.

\begin{table}[htbp]
	\centering
	\caption{Additional localized AIPW results across
		exposure-probability truncation levels under limited positivity
		in E1 and E4}
	\label{tab:ring-limited-positivity-E1E4}
	\small
	\setlength{\tabcolsep}{4.5pt}
	\begin{tabular}{ccccccccc}
		\toprule
		Scenario & $N$ & Truncation & Truth & Bias & SD & SE & RMSE & CP \\
		\midrule
		\multirow{9}{*}{E1}
		& 60  & None   & 5.388 &  0.004 & 1.331 & 0.633 & 1.330 & 0.776 \\
		& 60  & Mild   & 5.388 & -0.009 & 0.933 & 0.564 & 0.933 & 0.770 \\
		& 60  & Strong & 5.388 & -0.001 & 0.855 & 0.518 & 0.854 & 0.766 \\
		& 120 & None   & 5.387 &  0.005 & 1.071 & 0.634 & 1.070 & 0.867 \\
		& 120 & Mild   & 5.387 & -0.008 & 0.877 & 0.559 & 0.877 & 0.859 \\
		& 120 & Strong & 5.387 & -0.008 & 0.746 & 0.484 & 0.745 & 0.851 \\
		& 240 & None   & 5.387 &  0.041 & 1.011 & 0.565 & 1.012 & 0.921 \\
		& 240 & Mild   & 5.387 &  0.026 & 0.677 & 0.458 & 0.677 & 0.917 \\
		& 240 & Strong & 5.387 &  0.020 & 0.527 & 0.390 & 0.527 & 0.903 \\
		\addlinespace[0.2ex]
		\cmidrule(lr){1-9}
		\addlinespace[0.2ex]
		\multirow{9}{*}{E4}
		& 60  & None   & 5.388 & 1.063 & 8.723  & 2.793 & 8.783  & 0.804 \\
		& 60  & Mild   & 5.388 & 0.416 & 3.600  & 2.132 & 3.623  & 0.800 \\
		& 60  & Strong & 5.388 & 0.102 & 2.811  & 1.829 & 2.811  & 0.789 \\
		& 120 & None   & 5.387 & 1.561 & 6.506  & 2.767 & 6.687  & 0.890 \\
		& 120 & Mild   & 5.387 & 0.821 & 3.569  & 2.025 & 3.660  & 0.887 \\
		& 120 & Strong & 5.387 & 0.406 & 2.617  & 1.648 & 2.647  & 0.880 \\
		& 240 & None   & 5.387 & 1.764 & 10.952 & 2.555 & 11.088 & 0.932 \\
		& 240 & Mild   & 5.387 & 0.840 & 3.419  & 1.641 & 3.519  & 0.929 \\
		& 240 & Strong & 5.387 & 0.372 & 1.767  & 1.274 & 1.805  & 0.918 \\
		\bottomrule
	\end{tabular}
\end{table}

Table~\ref{tab:ring-limited-positivity-E1E4} reports the corresponding E1 and E4
results under limited positivity.
Under E1, truncation reduces empirical variability and RMSE while bias
remains small relative to the empirical standard deviations.
Under E4, both nuisance branches are misspecified, so the reductions
in bias and variability are reported as finite-sample patterns without
a double-robustness interpretation.

\subsection{Torus network design}

The torus design provides an alternative regular, bounded-degree
network that replaces the one-dimensional periodic arrangement of the
ring with a two-dimensional periodic lattice, thereby changing the
overlap pattern of local neighborhoods.
The nuisance scenarios follow the E1--E4 definitions in Table~2 of
the main text, so the specification status of the complete outcome-
and treatment-side nuisance branches is unchanged within each
scenario.

Tables~\ref{tab:torus-mean-gcomp-aipw}--%
\ref{tab:torus-spillover-gcomp-aipw} summarize fitted nuisance-model
performance for the mean target, direct effect, and spillover effect.
Under E1 and E2, localized $\operatorname{g}$-computation and AIPW
both have small bias, and empirical variability generally decreases
with $N$. Under E3, AIPW has small bias when the complete
treatment-side nuisance branch is correctly specified, whereas localized
$\operatorname{g}$-computation retains substantial mean-target bias.
The misspecified outcome model excludes current own treatment,
treated-neighbor exposure, and their interaction, making the localized
$\operatorname{g}$-computation estimates of the direct and spillover
effects identically zero. Under E4, neither complete
nuisance branch is correctly specified, and the sustained AIPW bias
seen for the mean target and direct effect is interpreted as a
finite-sample pattern rather than evidence of robustness. Overall, the
torus results retain the main separation between the
outcome-regression benchmark and the AIPW correction under an
alternative regular network geometry.

\begin{table}[!ht]
	\centering
	\caption{Mean-target performance with fitted nuisance models under the torus design}
	\label{tab:torus-mean-gcomp-aipw}
	\scriptsize
	\resizebox{\textwidth}{!}{
		\begin{tabular}{ccccccccccccc}
			\toprule
			& & & \multicolumn{5}{c}{$\operatorname{g}$-computation} & \multicolumn{5}{c}{AIPW} \\
			\cmidrule(lr){4-8}\cmidrule(lr){9-13}
			Scenario & $N$ & Truth
			& Bias & SD & SE & RMSE & CP
			& Bias & SD & SE & RMSE & CP \\
			\midrule
			E1 & 60  & 4.451 & -0.028 & 0.355 & 0.286 & 0.355 & 0.833 & -0.027 & 0.516 & 0.393 & 0.516 & 0.818 \\
			E1 & 120 & 4.450 & -0.010 & 0.251 & 0.220 & 0.251 & 0.896 &  0.007 & 0.346 & 0.307 & 0.346 & 0.888 \\
			E1 & 240 & 4.450 & -0.003 & 0.172 & 0.164 & 0.172 & 0.930 & -0.014 & 0.250 & 0.230 & 0.251 & 0.914 \\
			\addlinespace
			E2 & 60  & 4.451 & -0.028 & 0.355 & 0.286 & 0.355 & 0.833 & -0.029 & 0.580 & 0.417 & 0.581 & 0.831 \\
			E2 & 120 & 4.450 & -0.010 & 0.251 & 0.220 & 0.251 & 0.896 &  0.004 & 0.338 & 0.316 & 0.338 & 0.898 \\
			E2 & 240 & 4.450 & -0.003 & 0.172 & 0.164 & 0.172 & 0.930 & -0.013 & 0.246 & 0.238 & 0.246 & 0.929 \\
			\addlinespace
			E3 & 60  & 4.451 & -1.309 & 0.403 & 0.332 & 1.370 & 0.067 & -0.073 & 0.635 & 0.583 & 0.639 & 0.879 \\
			E3 & 120 & 4.450 & -1.299 & 0.287 & 0.260 & 1.330 & 0.004 & -0.019 & 0.418 & 0.446 & 0.418 & 0.940 \\
			E3 & 240 & 4.450 & -1.298 & 0.204 & 0.192 & 1.314 & 0.000 & -0.023 & 0.297 & 0.324 & 0.298 & 0.962 \\
			\addlinespace
			E4 & 60  & 4.451 & -1.309 & 0.403 & 0.332 & 1.370 & 0.067 &  0.331 & 0.851 & 0.702 & 0.913 & 0.890 \\
			E4 & 120 & 4.450 & -1.299 & 0.287 & 0.260 & 1.330 & 0.004 &  0.378 & 0.448 & 0.525 & 0.586 & 0.917 \\
			E4 & 240 & 4.450 & -1.298 & 0.204 & 0.192 & 1.314 & 0.000 &  0.390 & 0.323 & 0.388 & 0.507 & 0.899 \\
			\bottomrule
		\end{tabular}
	}
\end{table}

\begin{table}[!ht]
	\centering
	\caption{Direct-effect performance with fitted nuisance models under the torus design}
	\label{tab:torus-direct-gcomp-aipw}
	\scriptsize
	\resizebox{\textwidth}{!}{
		\begin{tabular}{ccccccccccccc}
			\toprule
			& & & \multicolumn{5}{c}{$\operatorname{g}$-computation} & \multicolumn{5}{c}{AIPW} \\
			\cmidrule(lr){4-8}\cmidrule(lr){9-13}
			Scenario & $N$ & Truth
			& Bias &  SD &  SE & RMSE & CP
			& Bias &  SD &  SE & RMSE & CP \\
			\midrule
			E1 & 60  & 2.965 & -0.028 & 0.498 & 0.401 & 0.499 & 0.838 & -0.023 & 0.844 & 0.616 & 0.844 & 0.825 \\
			E1 & 120 & 2.966 & -0.005 & 0.343 & 0.300 & 0.343 & 0.882 &  0.028 & 0.563 & 0.472 & 0.563 & 0.888 \\
			E1 & 240 & 2.964 &  0.002 & 0.239 & 0.221 & 0.239 & 0.917 & -0.006 & 0.382 & 0.349 & 0.382 & 0.911 \\
			\addlinespace
			E2 & 60  & 2.965 & -0.028 & 0.498 & 0.401 & 0.499 & 0.838 & -0.019 & 0.840 & 0.663 & 0.840 & 0.857 \\
			E2 & 120 & 2.966 & -0.005 & 0.343 & 0.300 & 0.343 & 0.882 &  0.007 & 0.534 & 0.502 & 0.534 & 0.905 \\
			E2 & 240 & 2.964 &  0.002 & 0.239 & 0.221 & 0.239 & 0.917 & -0.008 & 0.372 & 0.373 & 0.372 & 0.934 \\
			\addlinespace
			E3 & 60  & 2.965 & -2.965 & 0.000 & 0.000 & 2.965 & 0.000 & -0.100 & 1.212 & 0.937 & 1.215 & 0.882 \\
			E3 & 120 & 2.966 & -2.966 & 0.000 & 0.000 & 2.966 & 0.000 & -0.021 & 0.709 & 0.661 & 0.709 & 0.929 \\
			E3 & 240 & 2.964 & -2.964 & 0.000 & 0.000 & 2.964 & 0.000 & -0.012 & 0.454 & 0.466 & 0.454 & 0.938 \\
			\addlinespace
			E4 & 60  & 2.965 & -2.965 & 0.000 & 0.000 & 2.965 & 0.000 &  0.871 & 1.331 & 1.089 & 1.590 & 0.842 \\
			E4 & 120 & 2.966 & -2.966 & 0.000 & 0.000 & 2.966 & 0.000 &  0.967 & 0.825 & 0.794 & 1.271 & 0.781 \\
			E4 & 240 & 2.964 & -2.964 & 0.000 & 0.000 & 2.964 & 0.000 &  1.002 & 0.551 & 0.567 & 1.143 & 0.579 \\
			\bottomrule
		\end{tabular}
	}
\end{table}

\begin{table}[!ht]
	\centering
	\caption{Spillover-effect performance with fitted nuisance models under the torus design}
	\label{tab:torus-spillover-gcomp-aipw}
	\scriptsize
	\resizebox{\textwidth}{!}{
		\begin{tabular}{ccccccccccccc}
			\toprule
			& & & \multicolumn{5}{c}{$\operatorname{g}$-computation} & \multicolumn{5}{c}{AIPW} \\
			\cmidrule(lr){4-8}\cmidrule(lr){9-13}
			Scenario & $N$ & Truth
			& Bias &  SD &  SE & RMSE & CP
			& Bias &  SD &  SE & RMSE & CP \\
			\midrule
			E1 & 60  & 0.928 & -0.014 & 0.343 & 0.256 & 0.343 & 0.783 & -0.060 & 0.889 & 0.517 & 0.890 & 0.804 \\
			E1 & 120 & 0.929 & -0.005 & 0.223 & 0.194 & 0.223 & 0.878 &  0.030 & 0.727 & 0.464 & 0.728 & 0.878 \\
			E1 & 240 & 0.928 & -0.004 & 0.154 & 0.144 & 0.154 & 0.912 & -0.019 & 0.639 & 0.418 & 0.639 & 0.921 \\
			\addlinespace
			E2 & 60  & 0.928 & -0.014 & 0.343 & 0.256 & 0.343 & 0.783 & -0.037 & 1.615 & 0.713 & 1.615 & 0.832 \\
			E2 & 120 & 0.929 & -0.005 & 0.223 & 0.194 & 0.223 & 0.878 & -0.004 & 1.052 & 0.631 & 1.052 & 0.897 \\
			E2 & 240 & 0.928 & -0.004 & 0.154 & 0.144 & 0.154 & 0.912 & -0.005 & 0.856 & 0.567 & 0.856 & 0.942 \\
			\addlinespace
			E3 & 60  & 0.928 & -0.928 & 0.000 & 0.000 & 0.928 & 0.000 & -0.114 & 1.268 & 0.789 & 1.273 & 0.884 \\
			E3 & 120 & 0.929 & -0.929 & 0.000 & 0.000 & 0.929 & 0.000 & -0.003 & 1.434 & 0.712 & 1.433 & 0.939 \\
			E3 & 240 & 0.928 & -0.928 & 0.000 & 0.000 & 0.928 & 0.000 & -0.076 & 0.761 & 0.563 & 0.764 & 0.942 \\
			\addlinespace
			E4 & 60  & 0.928 & -0.928 & 0.000 & 0.000 & 0.928 & 0.000 &  0.033 & 1.835 & 1.069 & 1.834 & 0.906 \\
			E4 & 120 & 0.929 & -0.929 & 0.000 & 0.000 & 0.929 & 0.000 &  0.046 & 1.503 & 0.941 & 1.503 & 0.947 \\
			E4 & 240 & 0.928 & -0.928 & 0.000 & 0.000 & 0.928 & 0.000 &  0.076 & 1.026 & 0.772 & 1.028 & 0.967 \\
			\bottomrule
		\end{tabular}
	}
\end{table}

\clearpage
\subsection{Sparse stochastic block model design}

The sparse stochastic block model design extends the regular ring and
torus designs to a sparse network with community structure, degree
heterogeneity, and heterogeneous neighborhood composition.
The outcome- and treatment-side working models,
including their misspecified versions, are adapted to this design.
The results therefore assess sensitivity to network structure and
nuisance specification jointly rather than to topology alone.

Tables~\ref{tab:sbm-mean-gcomp-aipw}--%
\ref{tab:sbm-spillover-gcomp-aipw} summarize fitted nuisance-model
performance for the mean target, direct effect, and spillover effect.
Under E1 and E2, both estimators have small bias, while
uncertainty calibration remains target and sample-size dependent. 
The localized $\operatorname{g}$-computation benchmark does not use
the treatment-side working model, so its results are identical within
the E1--E2 pair and within the E3--E4 pair.
Under E3, localized $\operatorname{g}$-computation retains
noticeable bias, especially for the direct and spillover effects.
AIPW has small mean-target bias, and its direct- and
spillover-effect biases diminish with $N$, consistent with double
robustness under correct specification of the complete treatment-side
nuisance branch. Under E4, neither complete nuisance branch is correctly
specified, so the small AIPW biases observed in this design are
finite-sample patterns rather than evidence of robustness. 
The sparse SBM results therefore retain the main qualitative
separation between the outcome-regression benchmark and AIPW in a
heterogeneous network setting with design-specific nuisance models,
while uncertainty patterns vary across estimands and network designs.

\begin{table}[!ht]
	\centering
	\caption{Mean-target performance with fitted nuisance models under the sparse SBM design}
	\label{tab:sbm-mean-gcomp-aipw}
	\scriptsize
	\resizebox{\textwidth}{!}{
		\begin{tabular}{ccccccccccccc}
			\toprule
			& & & \multicolumn{5}{c}{$\operatorname{g}$-computation} & \multicolumn{5}{c}{AIPW} \\
			\cmidrule(lr){4-8}\cmidrule(lr){9-13}
			Scenario & $N$ & Truth
			& Bias & SD & SE & RMSE & CP
			& Bias & SD & SE & RMSE & CP \\
			\midrule
			E1 & 60  & 8.810 & -0.027 & 0.380 & 0.744 & 0.381 & 0.997 & -0.010 & 0.591 & 0.798 & 0.591 & 0.983 \\
			E1 & 120 & 8.588 & -0.009 & 0.270 & 0.449 & 0.270 & 0.999 & -0.020 & 0.443 & 0.521 & 0.443 & 0.976 \\
			E1 & 240 & 8.287 & -0.007 & 0.174 & 0.392 & 0.174 & 1.000 & -0.014 & 0.346 & 0.442 & 0.346 & 0.997 \\
			\addlinespace
			E2 & 60  & 8.810 & -0.027 & 0.380 & 0.744 & 0.381 & 0.997 & -0.010 & 0.586 & 0.799 & 0.585 & 0.986 \\
			E2 & 120 & 8.588 & -0.009 & 0.270 & 0.449 & 0.270 & 0.999 & -0.017 & 0.441 & 0.524 & 0.441 & 0.978 \\
			E2 & 240 & 8.287 & -0.007 & 0.174 & 0.392 & 0.174 & 1.000 & -0.012 & 0.340 & 0.446 & 0.340 & 0.997 \\
			\addlinespace
			E3 & 60  & 8.810 &  0.099 & 0.398 & 0.739 & 0.410 & 0.995 &  0.004 & 0.617 & 0.795 & 0.616 & 0.981 \\
			E3 & 120 & 8.588 &  0.105 & 0.278 & 0.454 & 0.297 & 0.994 & -0.012 & 0.468 & 0.532 & 0.468 & 0.978 \\
			E3 & 240 & 8.287 &  0.110 & 0.180 & 0.398 & 0.211 & 1.000 & -0.009 & 0.375 & 0.449 & 0.375 & 0.996 \\
			\addlinespace
			E4 & 60  & 8.810 &  0.099 & 0.398 & 0.739 & 0.410 & 0.995 & 0.000 & 0.616 & 0.799 & 0.616 & 0.983 \\
			E4 & 120 & 8.588 &  0.105 & 0.278 & 0.454 & 0.297 & 0.994 & -0.015 & 0.468 & 0.536 & 0.468 & 0.979 \\
			E4 & 240 & 8.287 &  0.110 & 0.180 & 0.398 & 0.211 & 1.000 & -0.012 & 0.362 & 0.455 & 0.362 & 0.996 \\
			\bottomrule
		\end{tabular}
	}
\end{table}

\begin{table}[!ht]
	\centering
	\caption{Direct-effect performance with fitted nuisance models under the sparse SBM design}
	\label{tab:sbm-direct-gcomp-aipw}
	\scriptsize
	\resizebox{\textwidth}{!}{
		\begin{tabular}{ccccccccccccc}
			\toprule
			& & & \multicolumn{5}{c}{$\operatorname{g}$-computation} & \multicolumn{5}{c}{AIPW} \\
			\cmidrule(lr){4-8}\cmidrule(lr){9-13}
			Scenario & $N$ & Truth
			& Bias & SD & SE & RMSE & CP
			& Bias & SD & SE & RMSE & CP \\
			\midrule
			E1 & 60  & 4.643 & -0.007 & 0.534 & 0.478 & 0.534 & 0.837 &  0.030 & 0.958 & 0.632 & 0.958 & 0.787 \\
			E1 & 120 & 4.558 &  0.003 & 0.371 & 0.343 & 0.371 & 0.891 & -0.021 & 0.702 & 0.552 & 0.702 & 0.858 \\
			E1 & 240 & 4.441 & -0.004 & 0.235 & 0.269 & 0.235 & 0.963 & -0.009 & 0.539 & 0.433 & 0.538 & 0.927 \\
			\addlinespace
			E2 & 60  & 4.643 & -0.007 & 0.534 & 0.478 & 0.534 & 0.837 &  0.028 & 1.009 & 0.651 & 1.009 & 0.789 \\
			E2 & 120 & 4.558 &  0.003 & 0.371 & 0.343 & 0.371 & 0.891 & -0.022 & 0.739 & 0.578 & 0.739 & 0.865 \\
			E2 & 240 & 4.441 & -0.004 & 0.235 & 0.269 & 0.235 & 0.963 & -0.001 & 0.550 & 0.463 & 0.549 & 0.930 \\
			\addlinespace
			E3 & 60  & 4.643 &  0.315 & 0.564 & 0.479 & 0.646 & 0.786 &  0.120 & 1.033 & 0.664 & 1.039 & 0.738 \\
			E3 & 120 & 4.558 &  0.293 & 0.385 & 0.355 & 0.484 & 0.816 &  0.018 & 0.889 & 0.613 & 0.889 & 0.843 \\
			E3 & 240 & 4.441 &  0.262 & 0.246 & 0.283 & 0.360 & 0.865 &  0.003 & 0.625 & 0.474 & 0.625 & 0.931 \\
			\addlinespace
			E4 & 60  & 4.643 &  0.315 & 0.564 & 0.479 & 0.646 & 0.786 &  0.099 & 1.140 & 0.700 & 1.144 & 0.740 \\
			E4 & 120 & 4.558 &  0.293 & 0.385 & 0.355 & 0.484 & 0.816 & -0.009 & 1.108 & 0.652 & 1.108 & 0.843 \\
			E4 & 240 & 4.441 &  0.262 & 0.246 & 0.283 & 0.360 & 0.865 & -0.003 & 0.613 & 0.509 & 0.612 & 0.937 \\
			\bottomrule
		\end{tabular}
	}
\end{table}

\begin{table}[!ht]
	\centering
	\caption{Spillover-effect performance with fitted nuisance models under the sparse SBM design}
	\label{tab:sbm-spillover-gcomp-aipw}
	\scriptsize
	\resizebox{\textwidth}{!}{
		\begin{tabular}{ccccccccccccc}
			\toprule
			& & & \multicolumn{5}{c}{$\operatorname{g}$-computation} & \multicolumn{5}{c}{AIPW} \\
			\cmidrule(lr){4-8}\cmidrule(lr){9-13}
			Scenario & $N$ & Truth
			& Bias & SD & SE & RMSE & CP
			& Bias & SD & SE & RMSE & CP \\
			\midrule
			E1 & 60  & 2.907 &  0.002 & 0.332 & 0.374 & 0.332 & 0.914 & -0.033 & 1.212 & 0.584 & 1.212 & 0.869 \\
			E1 & 120 & 2.808 & -0.007 & 0.212 & 0.244 & 0.212 & 0.941 &  0.014 & 0.916 & 0.522 & 0.916 & 0.907 \\
			E1 & 240 & 2.672 &  0.000 & 0.143 & 0.206 & 0.143 & 0.983 & -0.008 & 1.140 & 0.521 & 1.140 & 0.954 \\
			\addlinespace
			E2 & 60  & 2.907 &  0.002 & 0.332 & 0.374 & 0.332 & 0.914 & -0.005 & 1.390 & 0.619 & 1.390 & 0.869 \\
			E2 & 120 & 2.808 & -0.007 & 0.212 & 0.244 & 0.212 & 0.941 &  0.032 & 1.124 & 0.579 & 1.124 & 0.900 \\
			E2 & 240 & 2.672 &  0.000 & 0.143 & 0.206 & 0.143 & 0.983 & -0.020 & 1.323 & 0.582 & 1.322 & 0.954 \\
			\addlinespace
			E3 & 60  & 2.907 & -0.406 & 0.303 & 0.331 & 0.507 & 0.698 & -0.180 & 1.375 & 0.587 & 1.386 & 0.807 \\
			E3 & 120 & 2.808 & -0.399 & 0.198 & 0.219 & 0.446 & 0.546 & -0.070 & 1.041 & 0.556 & 1.043 & 0.851 \\
			E3 & 240 & 2.672 & -0.376 & 0.130 & 0.184 & 0.398 & 0.465 & -0.042 & 1.315 & 0.543 & 1.315 & 0.903 \\
			\addlinespace
			E4 & 60  & 2.907 & -0.406 & 0.303 & 0.331 & 0.507 & 0.698 & -0.124 & 1.637 & 0.629 & 1.641 & 0.808 \\
			E4 & 120 & 2.808 & -0.399 & 0.198 & 0.219 & 0.446 & 0.546 & -0.018 & 1.232 & 0.617 & 1.232 & 0.847 \\
			E4 & 240 & 2.672 & -0.376 & 0.130 & 0.184 & 0.398 & 0.465 & -0.020 & 1.490 & 0.607 & 1.489 & 0.912 \\
			\bottomrule
		\end{tabular}
	}
\end{table}